\documentclass[11pt,letterpaper]{article}

\usepackage[hmargin=1.01in,top=1.04in,bottom=1.08in,includefoot,footskip=27pt]{geometry}
\usepackage{times}
\usepackage[protrusion=false]{microtype}

\usepackage{amsmath,amssymb,amsthm,mathtools}

\usepackage{xcolor,graphicx,tikz}
\definecolor{emailblue}{HTML}{154A77}
\DeclareFontFamily{U}{ncmbbr}{}
\DeclareFontShape{U}{ncmbbr}{m}{n}{<->mathalpha-ncmbb-regular}{}
\DeclareMathAlphabet{\mathbbm}{U}{ncmbbr}{m}{n}

\usepackage{natbib}
\usepackage[hidelinks]{hyperref}
\usepackage{cleveref}
\hypersetup{
  pdftitle={Sharp false discovery rate bounds for the Benjamini--Hochberg procedure under conditional independence},
  pdfauthor={Zonghan Li, Zhiheng Zhang}
}
\newtheorem{theorem}{Theorem}

\newtheorem{lemma}[theorem]{Lemma}

\theoremstyle{definition}
\newtheorem{definition}{Definition}
\newtheorem{example}[definition]{Example}
\newtheorem{assumption}{Assumption}

\theoremstyle{plain}
\newtheorem{proposition}{Proposition}
\newtheorem{corollary}{Corollary}

\theoremstyle{remark}

\newcommand{\D}{\mathcal{D}}

\newcommand{\E}{\mathbb{E}}

\def\pr{\mathbb{P}}

\DeclareMathOperator{\Var}{Var}

\newcommand{\1}{\mathbf 1}
\newcommand{\cD}{\mathcal D}
\newcommand{\cR}{\mathcal R}

\newcommand{\vertiii}[1]{{\left\vert\kern-0.25ex\left\vert\kern-0.25ex\left\vert #1 
    \right\vert\kern-0.25ex\right\vert\kern-0.25ex\right\vert}}

\title{Sharp false discovery rate bounds for the Benjamini--Hochberg procedure under conditional independence}

\newcommand{\email}[1]{\href{mailto:#1}{\textcolor{emailblue}{\textnormal{#1}}}}
\author{%
  \large Zonghan Li\textsuperscript{1}\qquad
  Zhiheng Zhang\textsuperscript{2,3}\thanks{%
    Zhiheng Zhang (corresponding author), \email{zhangzhiheng@mail.shufe.edu.cn}.\quad
    Zonghan Li, \email{lizongha24@mails.tsinghua.edu.cn}.}\\[7pt]
  \textsuperscript{1}\,Institute for Interdisciplinary Information Sciences,
  Tsinghua University, Beijing 100084, China\\[2pt]
  \textsuperscript{2}\,School of Statistics and Data Science,
  Shanghai University of Finance and Economics,\\
  Shanghai 200433, P.R. China\\[2pt]
  \textsuperscript{3}\,Institute of Big Data Research,
  Shanghai University of Finance and Economics,\\
  Shanghai 200433, P.R. China%
}
\date{}

\makeatletter
\renewcommand{\@maketitle}{%
  \begin{center}
    \let\footnote\thanks
    {\LARGE\@title\par}
    \vspace{1.25em}
    {\small\begin{tabular}{@{}c@{}}\@author\end{tabular}\par}
  \end{center}
  \vspace{.5em}}
\makeatother

\begin{document}
\maketitle
\begin{abstract}
Many multiple testing problems involve a common source of randomness, 
such as a shared calibration sample or a latent Gaussian factor.
Even when the $p$-values are independent conditional on this common 
source of randomness, the Benjamini--Hochberg (BH) procedure can fail 
to control the false discovery rate (FDR) at its nominal level.
How large can the FDR be under such dependence? We consider $m$ hypotheses, of which $m_0$ are true nulls.
Each null $p$-value is marginally uniform on $[0,1]$.
Given a shared random element, all $p$-values are independent and
the null $p$-values are identically distributed.
For any fixed $m$, $m_0$ and nominal level $q\in(0,1)$, we determine 
the largest possible FDR of BH over all joint distributions satisfying 
these conditions and construct distributions attaining this maximum.
We obtain exact solutions when $m_0=1$, $m_0=2$ or $m_0=m$, and 
provide a numerical method with a guaranteed approximation error 
for general $m_0$. For $2\leq m_0\leq m$, the maximum strictly exceeds $qm_0/m$, 
the FDR under independence, but remains strictly below 
$(qm_0/m)\sum_{k=1}^m 1/k$, the classical harmonic upper bound under 
arbitrary dependence.
Moreover, the number of false null hypotheses determines how closely 
the maximum approaches this harmonic bound.
For fixed $2\le m_0\le m$, as $q\downarrow 0$, the gap is of order
$q^2$ if $m-m_0\geq m_0-2$ and of order $q$ otherwise.
\end{abstract}

\section{Introduction}

A laboratory screens independent observations for outliers by comparing
each with the same reference sample. For each observation, the null
hypothesis is that it comes from the target population. The laboratory
flags an observation as an outlier if the Benjamini--Hochberg (BH)
procedure \citep{benjamini1995controlling} rejects its null hypothesis.
Its false discovery rate
(FDR) is the expected fraction of false alarms among the reported
outliers, with this fraction set to zero if none are reported.
If every null $p$-value is uniform on $[0,1]$, \emph{how large can the
FDR be when BH is run at level $0.05$?}

Changing the reference sample can change all the ranks at once.
The same dependence can arise when several treatments share a control
or several test statistics share a random factor. In each setting,
the $p$-values can be independent given the shared information.
Yet that information can affect both the probability that a null
$p$-value is small and the cutoff the other tests determine for it.

Consider two true null hypotheses with $p$-values $p_1,p_2$.
At level $q=0.05$, BH rejects the first hypothesis exactly when
\[
 p_1\le
 \begin{cases}
   0.025 & \text{if }p_2>0.05,\\
   0.05  & \text{if }p_2\le 0.05.
 \end{cases}
\]
Write $L=[0,0.025]$, $A=(0.025,0.05]$ and $U=(0.05,1]$.
When $p_1\in A$, the first hypothesis is rejected if and only if
$p_2\le0.05$. Marginal uniformity fixes $\pr(p_1\in A)=0.025$ but
leaves $\pr(p_2\le0.05\mid p_1\in A)$ undetermined.

Since both nulls are true, the FDR is the probability of at least one
rejection. This occurs if either $p$-value lies in $L$ or both lie in $A$.
Adding $\pr(p_1\in L)$ and $\pr(p_2\in L)$ counts the event that both
lie in $L$ twice and omits the event that both lie in $A$. Hence
\[
 \mathrm{FDR}
 =0.05+\pr(p_1\in A,\,p_2\in A)-\pr(p_1\in L,\,p_2\in L).
\]
Under independence, the last two probabilities are both $0.025^2$.

Now choose a random set $S$ equal to $A$ with probability $1/40$ and
to $[0,1]\setminus A$ with probability $39/40$. Given $S$, draw $p_1$
and $p_2$ independently and uniformly on $S$. Each set is chosen with
probability equal to its length, so each $p$-value is still uniform
on $[0,1]$. But whenever $p_1\in A$, we must have $S=A$ and hence
$p_2\in A$. The first hypothesis is therefore rejected every time
$p_1\in A$, compared with only $5\%$ of those times under independence.
As \Cref{fig:two-bh} shows,
\[
 \pr(p_1\in A,\,p_2\in A)=\frac{1}{40},\qquad
 \pr(p_1\in L,\,p_2\in L)
 =\frac{39}{40}\left(\frac{1}{39}\right)^2=\frac{1}{1560}.
\]
The FDR rises to $29/390\simeq 0.07436$. We show that this is the
largest possible FDR for two conditionally i.i.d.\ $p$-values with
uniform marginals at this level (\Cref{Corollary::m=2}). Under arbitrary
dependence the maximum is $0.075$ \citep{Hommel1983}. How far above the nominal level can the FDR rise with more than two test?

\begin{figure}[t]
\centering
\begingroup
\definecolor{bhink}{HTML}{19384B}
\definecolor{bhlow}{HTML}{C8E4EB}
\definecolor{bhmid}{HTML}{19677B}
\definecolor{bhoff}{HTML}{F0F2F4}
\begin{tikzpicture}[x=1cm,y=1cm,font=\small,text=bhink]
\newcommand{\bhpanel}[5]{%
  \begin{scope}[shift={(#1,0)}]
  \node[font=\small\bfseries] at (0,0.75) {#2};
  \foreach \a [count=\i from 0] in {L,A,U}{
    \node at ({1.20*(\i-1)},0.23) {$\a$};
    \node at (-2.08,{-0.33-0.57*\i}) {$\a$};
  }
  \foreach \v [count=\i from 0] in {#3}{
    \pgfmathtruncatemacro{\rr}{floor(\i/3)}
    \pgfmathtruncatemacro{\cc}{mod(\i,3)}
    \def\cellfill{bhoff}\def\cellink{bhink}
    \ifnum\rr=0 \def\cellfill{bhlow}\fi
    \ifnum\cc=0 \def\cellfill{bhlow}\fi
    \ifnum\i=4 \def\cellfill{bhmid}\def\cellink{white}\fi
    \node[fill=\cellfill,text=\cellink,minimum width=1.16cm,
      minimum height=0.53cm,inner sep=0pt]
      at ({1.20*(\cc-1)},{-0.33-0.57*\rr}) {$\v$};
  }
  \node at (0,-2.18) {$\mathrm{FDR}=#4=#5$};
  \end{scope}}
\bhpanel{0}{Independent draws}{1,1,38,1,1,38,38,38,1444}{80/1600}{0.05}
\bhpanel{6.35}{Draws from a shared set}{1,0,38,0,39,0,38,0,1444}{116/1560}{29/390}
\end{tikzpicture}
\caption{BH at level $0.05$ with two true nulls. Rows give the interval
containing $p_1$ and columns the interval containing $p_2$, where
$L=[0,0.025]$, $A=(0.025,0.05]$ and $U=(0.05,1]$. Divide the entries
by $1600$ on the left and $1560$ on the right to obtain joint
probabilities. The blue cells give all outcomes with at least one
rejection. In the right panel, whenever $p_1\in A$, the pair lies in
the dark blue cell and BH rejects both hypotheses.}
\label{fig:two-bh}
\endgroup
\end{figure}

For $m$ hypotheses, write $[m]=\{1,\ldots,m\}$ and let
$\mathcal H_0\subseteq[m]$ be the fixed set of true nulls.
Write $m_0=|\mathcal H_0|$. The FDR is zero if $m_0=0$, so we take
$1\le m_0\le m$.
We call $p_i$ a null $p$-value if $i\in\mathcal H_0$ and a nonnull
$p$-value otherwise. Order the $p$-values as
$p_{(1)}\le\cdots\le p_{(m)}$. At level $q\in(0,1)$, BH sets
\[
 \hat k=\max\bigl(\{0\}\cup\{k\in[m]:p_{(k)}\le qk/m\}\bigr)
 \quad\text{and rejects}\quad
 \mathcal R=\{i\in[m]:p_i\le q\hat k/m\}.
\]
The false discovery proportion and its expectation are
\[
 \mathrm{FDP}=\frac{|\mathcal R\cap\mathcal H_0|}{|\mathcal R|\vee1},
 \qquad \mathrm{FDR}=\E[\mathrm{FDP}].
\]

For fixed $m,m_0,q$, let $B_{m,m_0}(q)$ be the largest FDR under
the following conditions. Let $\D$ denote the $\sigma$-field generated
by the shared information. Given $\D$, all $p$-values are independent
and the null $p$-values have the same distribution. Each null $p$-value
is marginally uniform on $[0,1]$. The nonnull distributions may differ
and may depend arbitrarily on $\D$.

When the null $p$-values are i.i.d.\ $\mathrm{Unif}(0,1)$ and
independent of the vector of nonnull $p$-values, BH has
$\mathrm{FDR}=qm_0/m$
\citep{benjamini1995controlling,ferreira2006benjamini}.
For marginally valid nulls, meaning $\pr(p_i\le t)\le t$ for every
$i\in\mathcal H_0$ and $t\in[0,1]$, \citet{benjamini2001control}
proved that
\[
 \mathrm{FDR}\le \frac{qm_0}{m}H_m,\qquad
 H_m=\sum_{k=1}^m\frac{1}{k},
\]
under arbitrary dependence. For fixed $m,m_0$, \citet{guo2008control}
constructed distributions attaining this harmonic bound for all
sufficiently small $q$. For some $m_0<m$, \citet{su2018linking}
obtained a smaller bound at larger levels.

Does BH still control the FDR at $qm_0/m$ when the tests share data? For ordinary split
conformal ranks based on independent test observations and continuous
scores, \citet{bates2023testing} established positive regression
dependence on the subset of true nulls (PRDS). Under this condition,
for each true null $i$ and each event preserved by increasing any
$p$-value, the conditional probability of the event given $p_i=t$ has
a version that is nondecreasing in $t$. PRDS and marginal validity imply
$\mathrm{FDR}\le qm_0/m$ \citep{benjamini2001control}. Weighting the
ranks to account for a change in the covariate distribution can
invalidate PRDS \citep{jin2026model}. For weighted ranks,
\citet{lim2026almost} gives examples with $\mathrm{FDR}>q$ and bounds
the excess in terms of the calibration sample size and the weights.
A single Gaussian factor can also yield $\mathrm{FDR}>q$ for two-sided
tests \citep{dobriban2026gaussian}. If the number of tests can grow
while the number of factors stays fixed, the worst FDR in Gaussian
factor models can be of order $q\sqrt{\log(1/q)}$ as $q\downarrow0$
\citep{lei2026gaussian,wei2026uniform}.

Under the global null ($m_0=m$), the FDR equals the probability that
$p_{(k)}\le qk/m$ for some $k\in[m]$. This is the rejection probability
of the Simes test \citep{Simes1986}. \citet{FinnerRotersStrassburger2017}
study this probability under exchangeability, including mixtures of
i.i.d.\ distributions. For specific dependence models,
\citet{finner2007dependency} derive limiting FDRs and
\citet{bodnar2014false} study finite-sample control under Archimedean
copulas. We seek a bound that holds for every joint distribution
satisfying our conditions at the given $m,m_0,q$. A particular testing
model may impose additional restrictions and have a smaller maximum.

With both true and false nulls, a single nonnull $p$-value can change
the FDP in either direction. Suppose all $p$-values except one null
$p_i$ exceed $q$. Change one nonnull $p$-value to zero. If
$q/m<p_i\le 2q/m$, BH now rejects the null and the nonnull together,
raising the FDP from $0$ to $1/2$. If $p_i\le q/m$, BH already rejected
the null, so adding the nonnull lowers the FDP from $1$ to $1/2$.
For a nonnull $j$, the chance of setting $p_j$ to zero can depend on
$\D$. Once $\D$ is given, learning which interval contains $p_i$ cannot
change that chance, since
$\pr(p_j=0\mid\D,p_i)=\pr(p_j=0\mid\D)$.

\paragraph{Main results.}
We characterize the largest possible FDR of BH $B_{m,m_0}$ for every fixed
$m,m_0,q$ and construct joint distributions attaining it
(\Cref{sec:sharp}). In particular, we obtain exact solutions in
three cases: $m_0=1$, $m_0=2$ and $m_0=m$ (\Cref{sec:exact}).
The first two cases allow an arbitrary number of nonnulls.
The third gives the largest possible rejection probability of
the Simes test when the $p$-values are conditionally i.i.d.\
with uniform marginals.

How much does conditional independence restrict the FDR?
With only one true null, the harmonic bound remains attainable,
so $B_{m,1}(q)=qH_m/m$. As soon as there are at least two
true nulls, in \Cref{sec:comparation}, we show that
\[
 \frac{qm_0}{m}<B_{m,m_0}(q)
 <\min\left\{\frac{qm_0}{m}H_m,1\right\}
 \qquad\text{for every }q\in(0,1).
\]
Thus conditional independence rules out the worst-case FDR
allowed by the harmonic bound, but still allows the FDR to
exceed its value under independence. In particular, under the
global null, BH can fail to control the FDR at its nominal
level for every $m\ge2$ and every $q\in(0,1)$.

Perhaps more surprisingly, the number of nonnulls determines
how closely the maximum FDR approaches the harmonic bound.
For fixed $2\le m_0\le m$, we show that, as $q\downarrow0$,
\[
 \frac{qm_0}{m}H_m-B_{m,m_0}(q)
 =
 \begin{cases}
   \Theta(q^2) & \text{if } m-m_0\ge m_0-2,\\
   \Theta(q)   & \text{if } m-m_0<m_0-2.
 \end{cases}
\]
For example, with $3$ true nulls and no nonnulls, the gap
is of the same order as the harmonic bound itself. Adding
just one nonnull reduces the gap from order $q$ to order
$q^2$, making the harmonic bound asymptotically sharp.
Thus, even when conditional independence substantially
improves upon the harmonic bound under the global null,
much of this improvement can disappear when some
hypotheses are false.

Our results also have implications for choosing the BH level
when $m_0$ is unknown. Under arbitrary dependence, the
Benjamini--Yekutieli correction runs BH at level $\alpha/H_m$
to guarantee $\mathrm{FDR}\le\alpha$. Under our assumptions,
we show that this level can be increased for every $m\ge3$,
while retaining the guarantee for every $m_0$ and every
$\alpha\in(0,1)$. For example, with $3$ tests, the largest
such constant multiple of $\alpha$ is $24\alpha/41$, compared
with $\alpha/H_3=6\alpha/11$ under arbitrary dependence.
\subsection{Conditional independence in three testing problems}
\label{sec:examples}

In \Cref{fig:two-bh}, $\D=\sigma(S)$. Each $p$-value lies in $A$
with probability $1/40$, yet its probability of lying in $A$ given $S$
is either zero or one. We now state our assumptions and verify them
when the tests share a calibration sample, a Gaussian factor or a
control outcome.

\begin{assumption}[Conditional independence and exact null calibration]
\label{assump::conditionally independent}
Given $\D$, the $p$-values $p_1,\ldots,p_m$ are mutually independent,
and the null $p$-values are identically distributed with common
conditional distribution function
\[
 G_{\D}(t):=\pr(p_i\le t\mid\D),
 \qquad i\in\mathcal H_0,\quad 0\le t\le 1.
\]
Every null $p$-value is marginally uniform on $[0,1]$, so
\[
 \E[G_{\D}(t)]=\pr(p_i\le t)=t,
 \qquad i\in\mathcal H_0,\quad 0\le t\le 1.
\]
The conditional distributions of the nonnull $p$-values may depend
arbitrarily on $\D$ and need not be identical. We impose no restriction
on their marginal distributions.
\end{assumption}

The requirement of a common conditional null distribution is essential.
If we could choose $\D$ freely and required only conditional independence,
we could take $\D=\sigma(p_1,\ldots,p_m)$ for any joint law. Each
$p$-value would then be constant given $\D$, so the $p$-values would
be conditionally independent. Two distinct null $p$-values would have
conditional distributions concentrated at different points.
Under the global null,
\Cref{assump::conditionally independent} holds exactly for joint laws
with uniform marginals that can occur as the first $m$ terms of an
infinite exchangeable sequence, that is, one whose law is unchanged
by any finite permutation \citep[Theorem~1.1]{mai2020infinite}.

For two true nulls and no nonnulls, we can see directly which features
of $G_{\D}$ determine the FDR. Given $\D$, BH rejects both hypotheses
with probability $G_{\D}(q)^2$. It rejects exactly one if one $p$-value
is at most $q/2$ and the other exceeds $q$. By conditional independence
and $\E[G_{\D}(q/2)]=q/2$,
\begin{equation}
\label{eq::twotestequation}
\begin{aligned}
 \mathrm{FDR}
 &=\E\bigl[G_{\D}(q)^2+2G_{\D}(q/2)\{1-G_{\D}(q)\}\bigr]\\
 &=q+\E\bigl[G_{\D}(q)\{G_{\D}(q)-2G_{\D}(q/2)\}\bigr].
\end{aligned}
\end{equation}
Here $G_{\D}(q)=\pr(p_2\le q\mid\D)$ is the conditional probability
that the first test uses the larger cutoff $q$. The other factor is
\[
 G_{\D}(q)-2G_{\D}(q/2)
 =\pr(q/2<p_1\le q\mid\D)-\pr(p_1\le q/2\mid\D).
\]
The two intervals have equal marginal probability $q/2$, so the
difference has mean zero. Thus $\mathrm{FDR}>q$ exactly when this
difference has positive covariance with $G_{\D}(q)$. For related
examples, see \citet[Example~3]{samuel1996simes} and
\citet{xiong2022samuel}.

\paragraph{Weighted conformal ranks.}
In outlier detection, a laboratory compares each new observation
with the same reference sample \citep{bates2023testing}.
If the covariate distribution differs between the reference and
target populations, weighted conformal ranks adjust for this shift
\citep{jin2026model,lim2026almost}.
Let $P$ and $Q$ denote the reference and target distributions.
For $Z_i=(X_i,Y_i)\in\mathcal X\times\mathcal Y$ with covariates $X_i$, we use
$Z_1,\ldots,Z_n$ for calibration and test $H_j:Z_{n+j}\sim Q$,
$j\in[m]$.

\begin{assumption}
\label{assump::covariate shift}
All observations are independent, with $Z_i\sim P$ for $i\in[n]$
and $Z_{n+j}\sim Q$ for $j\in\mathcal H_0$.
We assume $Q\ll P$ and $(dQ/dP)(x,y)=w(x)$ for a measurable
$w:\mathcal X\to[0,\infty)$.
\end{assumption}

Fix a measurable score $V:\mathcal X\times\mathcal Y\to\mathbb R$,
with smaller scores indicating more unusual observations.
Write $V_i=V(Z_i)$ and $w_i=w(X_i)$. Independently of the data,
draw $U_1,\ldots,U_m$ i.i.d.\ from $\mathrm{Unif}(0,1)$ and set
\begin{equation}
\label{eq::weighted p-value}
 p_j=\frac{\sum_{i=1}^n w_i\mathbbm{1}\{V_i<V_{n+j}\}
       +U_j\bigl(w_{n+j}+\sum_{i=1}^n w_i\mathbbm{1}\{V_i=V_{n+j}\}\bigr)}
       {\sum_{i=1}^n w_i+w_{n+j}},\qquad j\in[m].
\end{equation}
Set $p_j=1$ if the denominator vanishes.
Given $\D=\sigma(Z_1,\ldots,Z_n)$, each $p_j$ is the same function
of its own pair $(Z_{n+j},U_j)$. The pairs are independent across tests
and identically distributed across the true nulls. In the unordered pool of the
calibration observations and one null test observation,
each observation is the test point with probability proportional to
its weight \citep{tibshirani2019conformal}. The randomization in
\eqref{eq::weighted p-value} spreads each score's probability uniformly
over an interval of the same length, giving
\begin{equation}
\label{eq::marginal validity}
 \pr(p_j\le t)=t,\qquad j\in\mathcal H_0,\quad 0\le t\le1.
\end{equation}

\begin{example}
\label{ex:weighted}
Take $n=1$ and $m=m_0=2$. On $\{A,B,C\}$, let $P_X$ be uniform,
$Q_X=(1,2,20)/23$ and $(V(A,y),V(B,y),V(C,y))=(2,1,0)$.
Let $Y\mid X$ have the same law under $P$ and $Q$.
At $q=9/10$, \Cref{sec:weightedcalc} gives
$\mathrm{FDR}=q+7/31740>q$.
\end{example}

\paragraph{Two-sided Gaussian tests.}
Two-sided tests are natural when effects can have either sign.
Whether BH controls the FDR for every correlation structure among
two-sided Gaussian tests was a long-standing open question
\citep{dobriban2026gaussian}.
Let $Z,\varepsilon_1,\ldots,\varepsilon_m$ be independent standard
normal variables and write $\bar\Phi(x)=\pr(Z\ge x)$. For
$\mu_i\in\mathbb R$ and $|a_i|<1$, test $H_i:\mu_i=0$ using
\[
 T_i=\mu_i+a_iZ+\sqrt{1-a_i^2}\,\varepsilon_i,
 \qquad p_i=2\bar\Phi(|T_i|).
\]
Each null statistic is marginally standard normal, so its $p$-value
is uniform. Given $\D=\sigma(Z)$, the statistics are independent.
If all nulls share the same coefficient $a$, their conditional
distributions are all $N(aZ,1-a^2)$.

\begin{example}
In the model of \citet[Equation~1]{dobriban2026gaussian},
$m=167r$, $m_0=163r$ and all nulls have $a=3/10$.
For all sufficiently large integers $r$, the FDR at $q=0.05$
exceeds $0.0548$.
\end{example}

\paragraph{One-sided comparisons with a common control.}
Multi-arm trials often compare several treatments with the same
control. The FDR measures the expected fraction of selected treatments
that offer no improvement \citep{wason2021controlling}.
Let $X_0$ be the control outcome and $X_1,X_2$ the treatment outcomes,
with larger values indicating better outcomes. Suppose
$X_j=\theta_j+\varepsilon_j$ for $j=0,1,2$, where the errors are
i.i.d.\ with a known continuous distribution. Following
\citet[Section~4]{finner1998asymptotic}, write
$\bar F(x)=\pr(\varepsilon_1-\varepsilon_0\ge x)$ and test
\[
 H_i:\theta_i\le\theta_0
 \qquad\text{using}\qquad
 p_i=\bar F(X_i-X_0),\qquad i=1,2.
\]
Under $H_i$, we have $X_i-X_0\le\varepsilon_i-\varepsilon_0$,
so $p_i\ge\bar F(\varepsilon_i-\varepsilon_0)$. The latter is
uniform on $[0,1]$. Thus $p_i$ is marginally valid throughout
the null and exactly uniform at $\theta_i=\theta_0$.

Why does it suffice to consider $\theta_1=\theta_2=\theta_0$
under the global null? When both nulls are true, every rejection
is false, so
\[
 \mathrm{FDR}=\pr(\mathcal R\ne\varnothing)
 =\pr\bigl(\min(p_1,p_2)\le q/2
          \ \text{or}\ \max(p_1,p_2)\le q\bigr).
\]
Fix $\theta_0$ and hold the three errors fixed. Increasing either
$\theta_i$ to $\theta_0$ can only decrease $p_i$ and leaves the
other $p$-value unchanged. Hence every outcome that leads to a
rejection still does so at the boundary. Taking probabilities gives
\[
 \sup_{\theta_1,\theta_2\le\theta_0}\mathrm{FDR}
 =\left.\mathrm{FDR}\right|_{\theta_1=\theta_2=\theta_0}.
\]
At this boundary, given $\D=\sigma(X_0)$, the two $p$-values
are the same function of independent, identically distributed
treatment errors. Together with marginal uniformity, this verifies
\Cref{assump::conditionally independent}.

\begin{example}
Suppose $\theta_1=\theta_2=\theta_0$ and the errors have a Pareto
distribution with $\pr(\varepsilon_j\ge x)=x^{-\beta}$ for
$x\ge1$ and $\beta>0$. Then $\mathrm{FDR}>q$ for every
$0<q\le1/2$.

To see this, fix $q$ in this range and, for $t\in\{q/2,q\}$,
let $x_t$ solve $\bar F(x_t)=t$. The error difference has a
symmetric distribution with positive density on $\mathbb R$,
so $x_{q/2}>x_q\ge0$. Given $\varepsilon_0=s\ge1$, write
\[
 g_t(s)=\pr(p_i\le t\mid\varepsilon_0=s)
       =\pr(\varepsilon_i\ge s+x_t)=(s+x_t)^{-\beta}.
\]
Let $d(s)=g_q(s)-2g_{q/2}(s)$. Marginal uniformity gives
$\E[d(\varepsilon_0)]=q-2(q/2)=0$, while
$
 \frac{d(s)}{g_q(s)}
 =1-2\left(\frac{s+x_q}{s+x_{q/2}}\right)^{\beta}
$
is continuous and strictly decreasing in $s$. Since $g_q(s)>0$,
$d$ must change sign exactly once, from positive to negative,
at some $s_*>1$. As $g_q$ is also strictly decreasing,
$g_q(s)-g_q(s_*)$ and $d(s)$ have the same sign for $s\ne s_*$.
Thus \eqref{eq::twotestequation} gives
\[
 \mathrm{FDR}-q
 =\E\bigl[g_q(\varepsilon_0)d(\varepsilon_0)\bigr]
 =\E\bigl[\{g_q(\varepsilon_0)-g_q(s_*)\}d(\varepsilon_0)\bigr]>0,
\]
where the last inequality uses $\pr(\varepsilon_0=s_*)=0$.
\end{example}

In all three examples, $\mathrm{FDR}>q$ even though, for distinct
true nulls $
 \operatorname{Cov}(\mathbbm{1}\{p_i\le t\},\mathbbm{1}\{p_j\le t\})
 =\Var(G_{\D}(t))\ge0.$
How large can the FDR be? The bound $B_{m,m_0}(q)$ in
\Cref{sec:sharp} applies to all three settings without specifying the
distribution of the shared quantity. For instance, in the common-control
example with Pareto errors, the boundary argument and
\Cref{Corollary::m=2} give, at $q=0.05$ and for every $\beta>0$,
\[
 0.05<
 \sup_{\theta_1,\theta_2\le\theta_0}\mathrm{FDR}
 =\left.\mathrm{FDR}\right|_{\theta_1=\theta_2=\theta_0}
 \le B_{2,2}(0.05)=\frac{29}{390}.
\]
 
In all three examples, $\mathrm{FDR}>q$ even though, for distinct
true nulls $i,j$ and any fixed $t$,
\[
 \operatorname{Cov}(\mathbbm{1}\{p_i\le t\},\mathbbm{1}\{p_j\le t\})
 =\Var(G_{\D}(t))\ge0.
\]
How large can the FDR be? The bound $B_{m,m_0}(q)$ in
\Cref{sec:sharp} applies to all three settings without specifying the
distribution of the shared quantity. For instance, in the common-control
example with Pareto errors, the boundary argument and
\Cref{Corollary::m=2} give, at $q=0.05$ and for every $\beta>0$,
\[
 0.05<
 \sup_{\theta_1,\theta_2\le\theta_0}\mathrm{FDR}
 =\left.\mathrm{FDR}\right|_{\theta_1=\theta_2=\theta_0}
 \le B_{2,2}(0.05)=\frac{29}{390}.
\]
\section{The BH threshold under conditional independence}
\label{sec:threshold}

In \Cref{fig:two-bh}, $p_2$ determines whether BH compares $p_1$ with $q/2$ or $q$. For $m$ tests, we can find the corresponding cutoff for a null $i$ by running BH once with $p_i$ set to zero. This calculation also tells us what fraction of the rejections a false rejection of $i$ would represent.

Write $\D=\sigma(Z)$ for the information shared by the tests, where
$Z$ may be unobserved. Keep $\mathcal H_0$ and $q\in(0,1)$ fixed.
For a null $i$, replace $p_i$ by zero and leave every other coordinate
unchanged.
$$
p^{(i\to0)}=(p_1,\ldots,p_{i-1},0,p_{i+1},\ldots,p_m).
$$

Write $BH(p^{(i\to0)};q)$ for the rejection set obtained from this vector at level $q$. Let $K_i=|BH(p^{(i\to0)};q)|$. The zero guarantees $K_i\geq 1$. Lowering $p_i$ cannot decrease the number of rejections, so $|\mathcal{R}|\leq K_i$. If $p_i\leq qK_i/m$, restoring $p_i$ leaves at least $K_i$ values at or below $qK_i/m$. Thus, BH still rejects $K_i$ hypotheses, including $i$. If $p_i>qK_i/m$, then $p_i>q|\mathcal{R}|/m,$ and BH cannot reject $i$. Hence
$$i\in\mathcal{R}\Leftrightarrow p_i\leq qK_i/m,\,\,\frac{\mathbbm{1}\{i\in\mathcal{R}\}}{|\mathcal{R}|\vee 1}=\frac{\mathbbm{1}\{p_i\leq qK_i/m\}}{K_i}.$$

If $p_i$ uniform and independent of other $p$-values, its expected contribution to the FDP given $K_i=k$ is $(qk/m)/k=q/m.$ Define its excess expected contribution over $q/m$ by
\begin{equation}
\label{def::defence}
D_i=\E\left[\frac{\1\{p_i\le \frac{qK_i}{m}\}}{K_i}\right]-\frac{q}{m}.
\end{equation}

Under conditional independence, $K_i$ and $p_i$ are independent given
$\D$. With a common conditional null law, each choice of $i$ leaves
$m_0-1$ identically distributed nulls and the same nonnulls. The
conditional distribution of $K_i$ therefore does not depend on which
null was replaced. Write
\[
 h_k(\D)=\pr(K_i=k\mid\D),\qquad k=1,\ldots,m.
\]
To distinguish the effect of choosing a cutoff from a possible error
in calibration, temporarily allow nonuniform null marginals and write
\[
 \mu_k=\pr(p_i\le qk/m)-qk/m.
\]
The first equality below holds for any joint law. The second uses
conditional independence and a common conditional null law.

\begin{proposition}
\label{prop::decomposition of FDR}
\begin{equation}
\begin{aligned}
\label{eq::cov decomposition}
    \text{FDR}&=q\frac{m_0}{m}+\sum_{i\in \mathcal{H}_0}D_i=q\frac{m_0}{m}+\sum_{i\in \mathcal{H}_0}(M_i+C_i) .
\end{aligned}
\end{equation}
Here $M_i$ and $C_i$ are the following weighted sums of marginal errors and covariances:
$$M_i=\sum^m_{k=1} \frac{\pr(K_i=k)}{k}\mu_{k}, C_i=\sum_{k=1}^m
\frac{1}{k}
\text{Cov}\left(
h_{k}(\cD),
G_{\cD}(\frac{qk}{m})-\frac{qk}{m}
\right).$$
\end{proposition}

The term $M_i$ measures calibration at fixed cutoffs. For a marginally
valid null, $\pr(p_i\le t)\le t$ for every $t$, so each $\mu_k\le0$
and $M_i\le0$. In that case $D_i>0$ requires $C_i>0$. Under
\Cref{assump::conditionally independent}, every $\mu_k$ vanishes
and $D_i=C_i$. For uniform marginals, \citet[Theorem~1]{sun2026noise}
derives a covariance identity that also allows the conditional null
laws to differ.

With two true nulls and no nonnulls, the other $p$-value alone decides
between $K_i=1$ and $K_i=2$. In fact, $h_2(\D)=G_{\D}(q)$ and
$h_1(\D)=1-G_{\D}(q)$. Substitution recovers
\eqref{eq::twotestequation}. Maximizing the resulting expression
subject to marginal calibration yields the following sharp bound.
\begingroup
\medmuskip=3mu plus 2mu minus 3mu
\thickmuskip=4mu plus 4mu minus 3mu
\begin{corollary}
\label{Corollary::m=2}
Under \Cref{assump::conditionally independent}, if $m=m_0=2$, then
$
\mathrm{FDR}=q+\Var(G_{\D}(q))-2\operatorname{Cov}(G_{\D}(q/2),G_{\D}(q)).
$
Consequently,
\begin{equation}
\label{eq:ifandonlyif m=2}
\text{FDR}>q
\iff
\text{Cov}(G_{\cD}(q/2),G_{\cD}(q))
<
\frac{1}{2}\Var(G_{\cD}(q)).    
\end{equation}

The supremum under \Cref{assump::conditionally independent} is
\[
\sup \operatorname{FDR}
=
\frac{q(3-2q)}{2-q}.
\]
The supremum is attained.
\end{corollary}
\endgroup

For $m>2$, the events $\{K_i=k\}$ all depend on the same $m-1$ other $p$-values. How large can the FDR be when all $m$ cutoffs are taken into account?

\section{Sharp bounds for general \texorpdfstring{$m$ and $\mathcal H_0$}{numbers of tests and true nulls}}

We now fix $q\in(0,1)$ and $\mathcal{H}_0\subseteq[m]$, and write $m_0=|\mathcal{H}_0|$. We impose  \Cref{assump::conditionally independent} throughout this section. Recall that given $\mathcal{D}$, all null $p$-values have a common conditional CDF $G_\D$, with $\E[G_{\D}(t)]=t$ for every $t\in[0,1]$. The nonnull conditional distributions remain unrestricted.

Our aim is to determine the largest possible FDR under these assumptions. The bound below is sharp over the full class in \Cref{assump::conditionally independent}. If $m_0=0$, the FDR is zero. We therefore assume $1\leq m_0\leq m$ below.

\subsection{The sharp bound and its attainment}
\label{sec:sharp}

The identity in \Cref{prop::decomposition of FDR} gives
$$\text{FDR}=m_0\E [\sum_{k=1}^m\frac{G_{\D}(qk/m)}{k}h_k(\D)].$$
For the nulls, we need only the conditional CDF at the BH critical values. To record these values, write 
$$\Delta_m=\{\mathbf{x}=(x_1,\cdots,x_m):0\leq x_1\leq \cdots\leq x_m\leq 1\}, x_0=0,x_{m+1}=1.$$
The corresponding BH intervals are
$$I_1=[0,q/m],\quad I_{\ell}=((\ell-1)q/m,\ell q/m](2\leq \ell \leq m),\quad I_{m+1}=(q,1].$$

For a given model, the corresponding random vector is 
$$\mathbf{X}=(G_{\D}(q/m),\cdots, G_{\D}(q)),X_0=0,X_{m+1}=1.$$
It satisfies $\mathbf X\in\Delta_m$ almost surely, $\E X_k=qk/m$ and
$\pr(p_i\in I_\ell\mid\D)=X_\ell-X_{\ell-1}$ for $i\in\mathcal H_0$.
For each $\mathbf x\in\Delta_m$ fix nonnull counts $\mathbf b$ with
$$b_\ell=\#\{i\notin \mathcal{H}_0:p_i\in I_\ell\},
\qquad \ell=1,\ldots,m+1,\qquad \sum_{\ell=1}^{m+1} b_\ell=m-m_0.$$
Let $h_k(\mathbf x,\mathbf b)$ be the probability of $K_i=k$ when the other $m_0-1$ nulls independently fall in interval $I_\ell$ with probability $x_\ell-x_{\ell-1}$ and the nonnull counts are $\mathbf b$. Define
\begin{equation}
\label{eq::definition of Phi}
    \Phi_{\mathbf{b}}(\mathbf{x})=m_0\sum_{k=1}^m\frac{x_k}{k}h_k(\mathbf{x},\mathbf{b}),\quad\quad \Phi(\mathbf{x})=\max_{\substack{\mathbf{b}\in \mathbb{Z}_{\ge0}^{m+1},\\\sum_{\ell} b_{\ell}=m-m_0 }} \Phi_{\mathbf{b}}(\mathbf{x}).
\end{equation}

\begin{theorem}
\label{thm::Sharp bound for general m m0}
    Define 
    \begin{equation}
     \label{eq::Sharp bound}
        \begin{aligned}
            B_{m,m_0}(q)&=\max_{\substack{\lambda_1,\cdots,\lambda _{m+1}\geq 0,\\\mathbf{x}^{(1)},\cdots,\mathbf{x}^{(m+1)}\in\Delta_m}}\sum_{s=1}^{m+1}\lambda_s\Phi(\mathbf{x}^{(s)}).\\
            &\textit{subject to}\quad \sum_{s=1}^{m+1}\lambda_s=1, \,\,\sum_{s=1}^{m+1}\lambda_sx^{(s)}_{k}=\frac{qk}{m}(k=1,\cdots,m).       \end{aligned}
    \end{equation}
Under \Cref{assump::conditionally independent},
$$\text{FDR}\leq B_{m,m_0}(q).$$
For integers $1\le m_0\le m$ and $0<q<1$, equality is attained with at most $m+1$ values of $Z$. In this model the null $p$-values are marginally uniform and the nonnull $p$-values are deterministic given $Z$.

Equivalently,
\begin{equation}
\begin{aligned}
\label{eq::dual problem}
    B_{m,m_0}(q)&=\min_{a_0,\cdots,a_m\in\mathbb{R}}\{a_0+\sum_{k=1}^m a_k\frac{qk}{m}\},\\
    &\textit{subject to}\,\,a_0+\sum_{k=1}^ma_kx_k\geq \Phi_{\mathbf{b}}(\mathbf{x}) \textit{ for every }\mathbf{x}\in \Delta_m \textit{ and every admissible } \mathbf{b}. 
\end{aligned}
\end{equation}

The minimum is also attained.
\end{theorem}

\Cref{thm::Sharp bound for general m m0} gives a finite-dimensional expression for the largest possible FDR. To verify a proposed closed form of the upper bound: find an affine upper bound in \Cref{eq::dual problem}, then exhibit conditional CDF vectors satisfying the mean constraints $\E[G_{\D}(qk/m)]=\frac{qk}{m}$ at which the affine bound is exact. This is the same argument used in the proof of \Cref{Corollary::m=2}, \eqref{eq:affine-majorant}, now with all $m$ BH thresholds and arbitrary $m_0$.

For an integer \(N\ge1\), we approximate \(B_{m,m_0}(q)\) by restricting the conditional CDF vector to
\[
\Delta_{m,N}
=
\left\{
\mathbf{x}=(x_1,\cdots,x_m)\in\Delta_m:
x_k\in\left\{0,\frac1N,\ldots,1\right\}
\text{ for }k=1,\ldots,m
\right\}.
\]
This gives the linear program
\begin{equation}
\label{eq::BNmm0}
\begin{aligned}
B^{(N)}_{m,m_0}(q)
&=
\max_{\{\lambda_{\mathbf{x}}\ge0:\,\mathbf{x}\in\Delta_{m,N}\}}
\sum_{\mathbf{x}\in\Delta_{m,N}}
\lambda_{\mathbf{x}}\Phi(\mathbf{x})\\
\text{subject to}\quad
&
\sum_{\mathbf{x}\in\Delta_{m,N}}\lambda_{\mathbf{x}}=1,
\sum_{\mathbf{x}\in\Delta_{m,N}}\lambda_{\mathbf{x}}x_k
=\frac{qk}{m},
\qquad k=1,\ldots,m.
\end{aligned}
\end{equation}
For fixed \(N\), every \(x_k\) and \(\Phi(\mathbf{x})\) in this problem is a fixed number; only the weights \(\lambda_{\mathbf{x}}\) are optimized. Hence the objective and constraints are linear in the unknown weights.

The number of allowed vectors is $|\Delta_{m,N}|=\binom{N+m}{m}.$ Indeed, recalling \(x_0=0\) and \(x_{m+1}=1\), each vector corresponds uniquely to
\[
\bigl(N(x_1-x_0),\ldots,N(x_{m+1}-x_m)\bigr)
\in\mathbb Z_{\ge0}^{m+1},
\qquad
\sum_{\ell=1}^{m+1}N(x_\ell-x_{\ell-1})=N.
\]
Conversely, any \(m+1\) nonnegative integers in a specified order with a sum of \(N\) determine one vector in \(\Delta_{m,N}\), which gives the stated count $\binom{N+m}{m}$.
The constraints can be satisfied for every \(q\in(0,1)\) and every \(N\ge1\). To see this, set
\[
\lambda_{\mathbf{0}}=1-q,\qquad
\lambda_{(\underbrace{0,\ldots,0}_{j-1},
          \underbrace{1,\ldots,1}_{m-j+1})}
=\frac qm,
\qquad j=1,\ldots,m,
\]
and set all other weights to zero. All the displayed vectors belong to \(\Delta_{m,N}\), and
\[
\sum_{\mathbf{x}\in\Delta_{m,N}}\lambda_{\mathbf{x}}
=1-q+m\frac qm=1,
\sum_{\mathbf{x}\in\Delta_{m,N}}\lambda_{\mathbf{x}}x_k
=\sum_{j=1}^{k}\frac qm=\frac{qk}{m},
\qquad k=1,\ldots,m.
\]

The following theorem bounds the error of this discretization.

\begin{theorem}
\label{prop:BNmm0}
    Write $B=B_{m,m_0}(q)$ and $B_N=B^{(N)}_{m,m_0}(q)$. For every integer $N\ge1$,
    \[
    0\le B-B_N\le\min\left\{\frac{m_0(m+1)}{4N},
                          \frac{m_0(m_0-1)(m+1)}{8N^2}\right\}.
    \]
    For $N\ge m_0$ we also have
    \[
    B_N\le B\le B_N/\rho_{N,m_0},\qquad
    \rho_{N,m_0}=\prod_{j=0}^{m_0-1}(1-j/N).
    \]

    The value $B^{(N)}_{m,m_0}(q)$ is itself attained by a model satisfying \Cref{assump::conditionally independent}.
\end{theorem}
For fixed $m,m_0$, the relative bound gives an additive error of order at most $q/N$ as $N$ grows, since $B_N\le (qm_0/m)H_m$.

\subsection{Exact solutions for one or two true nulls and the global null}
\label{sec:exact}
\Cref{thm::Sharp bound for general m m0} expresses \(B_{m,m_0}(q)\) as a finite-dimensional maximum. We now evaluate this maximum when \(m_0=1\), \(m_0=2\), or \(m_0=m\), extending the result for \(m=m_0=2\) in \Cref{Corollary::m=2}.

When $m_0=1$, conditioning on the entire vector of $p$-values makes every coordinate deterministic. Thus the one-null case agrees with the unrestricted bound of \citet[Theorem~5.1]{guo2008control}.

\begin{corollary}
\label{Corollary::m01}
If $m_0=1$ and $m\geq 1$, then
$$B_{m,1}(q)=\frac{q}{m}\sum_{k=1}^m\frac{1}{k}=\frac{qm_0}{m}\sum_{k=1}^m\frac{1}{k}.$$
This value is attained under \Cref{assump::conditionally independent} with $m+1$ values of $Z$.
\end{corollary}

For $m=2$, \Cref{Corollary::m=2,Corollary::m01} give $B_{2,1}(q)=3q/4$ and $B_{2,2}(q)=q(3-2q)/(2-q)$. Hence
$$B_{2,1}(q)-\tfrac12 B_{2,2}(q)=\frac{q^2}{4(2-q)}>0.$$
Thus $B_{m,m_0}(q)$ need not equal $(m_0/m)B_{m,m}(q)$. The global null alone does not determine the largest FDR when $m_0<m$.

When $m_0=2$, the optimization in \Cref{thm::Sharp bound for general m m0} reduces to minimizing a function of one variable.
\begin{theorem}
\label{thm::m02}
    If $m_0=2$ and $m\geq 2$, then
    \begin{equation}
    \label{eq::exact bound for m02}
        B_{m,2}(q)=\min_{0\leq v\leq 1}\{\frac{q}{m}(3-2v+v^2+\sum_{k=3}^m\max\{\frac{2}{k},v^2\})+(1-q)v^2\},
    \end{equation}

    where the sum is zero when $m=2$. The function being minimized is strictly convex and has a unique minimizer in $(0,1)$. The value in \eqref{eq::exact bound for m02} is attained under \Cref{assump::conditionally independent}. If 
  \begin{equation}
  \label{eq::condition for m02}
      q\leq \frac{m}{m-1+\sqrt{m/2}},
  \end{equation}
    then the minimizer is 
    $v=\frac{q}{m-(m-1)q},$
    and $$B_{m,2}(q)=\frac{2q}{m}\sum_{k=1}^m\frac{1}{k}-\frac{q^2}{m\{m-(m-1)q\}}.$$
Condition \eqref{eq::condition for m02} holds for every $m\geq 2$ whenever $q\leq 8/9$.
\end{theorem}

When $m_0=m$, every BH rejection is a false discovery, so
\begin{equation}
\label{eq::FDR simes test}
     \mathrm{FDR}
 =
 \mathbb P(\mathcal R\neq\varnothing)
 =
 \mathbb P\left(
   p_{(k)}\le \frac{qk}{m}
   \text{ for some }k\in\{1,\ldots,m\}
 \right).
\end{equation}

The event on the right is the rejection event of the Simes test
\citep{Simes1986}. For $p$-values with exactly $\operatorname{Unif}(0,1)$ marginals,
this probability equals $q$ when they are mutually independent
\citep{Simes1986}, and is at most $q$ under suitable positive
dependence conditions \citep{Sarkar1998}.
Under arbitrary dependence, the sharp upper bound is
$\min\{q\sum_{k=1}^m k^{-1},1\}$ \citep{Hommel1983}.
\citet{FinnerRotersStrassburger2017} study the Simes inequality for
exchangeable $p$-values and show that exchangeability alone does not
ensure control.
Under \Cref{assump::conditionally independent} and \eqref{eq::FDR simes test}, the next theorem determines the exact maximum
$B_{m,m}(q)$ of this rejection probability for every fixed finite 
$m\ge2$ and $q\in(0,1)$, and constructs a model with $m$ conditioning 
states attaining it. 
Thus $B_{m,m}(q)$ is also the tight upper bound on the type~I
error of the Simes test that holds uniformly over this class of
conditionally i.i.d.\ distributions with exactly uniform marginals. 

To express this bound, suppose that, given $\mathcal D$, each null
$p$-value has a probability $s$ of lying in $I_k$ and a probability
$1-s$ of lying in $I_{m+1}=(q,1]$.
BH then makes a rejection if and only if at least $k$ of the $m$
values lie in $I_k$.
Its conditional FDR is therefore
\[
 F_k(s)
 =
 \mathbb P\{\operatorname{Bin}(m,s)\ge k\}
 =
 \sum_{j=k}^{m}\binom{m}{j}s^j(1-s)^{m-j},
 \qquad k=1,\ldots,m.
\]
The next result expresses the sharp bound using these conditional laws.

\begin{theorem}
\label{thm::exact bound for all null}
    Let $m_0=m\geq 2$. For $0<c<1$ and $k<m$, let $s_k(c)$ be the unique solution in $((k-1)/(m-1),1)$ of 
  \begin{equation}
  \label{eq::solutionofsk}
      F_k(s_k(c))-s_k(c)F_k'(s_k(c))=c,\,\,s_m(c)=1.
  \end{equation}
There is a unique $c\in(0,1)$ satisfying 
\begin{equation}
\label{eq::condtionofthesolutionofc}
    \frac{q}{m}\sum_{k=1}^m\frac{1}{s_k(c)}=1.
\end{equation}
For this value of $c$,
\begin{equation}
\label{eq:bound Bmm}
    B_{m,m}(q)=\frac{q}{m}\sum_{k=1}^m\frac{F_k(s_k(c))}{s_k(c)}.
\end{equation}
  Equality is attained by a model with exactly $m$ states of $Z$. State $k$ has probability $q/(ms_k(c))$. Given that state, the null $p$-values are independent: each is uniform on $I_k$ with probability $s_k(c)$ and uniform on $I_{m+1}$ with probability $1-s_k(c)$. Every null $p$-value is exactly $\text{Unif(0,1)}$ marginally.
\end{theorem}

For each fixed $c$ and $k<m$, as in the proof of \Cref{thm::exact bound for all null}, \eqref{eq::solutionofsk} specifies a unique solution in the interval $((k-1)/(m-1),1)$. Moreover, since $\frac{q}{m}\sum_{k=1}^m\frac{1}{s_k(c)}$ is continuous and strictly decreasing in $c$, \eqref{eq::condtionofthesolutionofc} selects exactly one value of $c$, which determines $B_{m,m}(q)$ in \eqref{eq:bound Bmm}. For $m=2$, $s_1(c)=\sqrt{c}=q/(2-q)$ and the formula again agrees with \Cref{Corollary::m=2}. For $m=3$, the binomial probabilities are 
$F_1(s)=3s-3s^2+s^3,\,\,F_2(s)=3s^2-2s^3,\,\,F_3(s)=s^3.$
Writing $a=s_1(c)$ and $b=s_2(c)$,  \eqref{eq::solutionofsk} and \eqref{eq::condtionofthesolutionofc} become
$$3a^2-2a^3=4b^3-3b^2=c,\frac{q}{3}(\frac{1}{a}+\frac{1}{b}+1)=1,0<a<1,\frac{3}{4}<b<1.$$

Substitution in \eqref{eq:bound Bmm} gives
$$B_{3,3}(q)=\frac{q}{3}(4-3a+a^2+3b-2b^2).$$

As $q\downarrow 0$, the probability constraint forces $a\downarrow 0$, since $1/b<4/3$. Consequently, $c \downarrow0$ and $b \downarrow 3/4$. It follows that 
$$\lim_{q\downarrow0}\frac{B_{3,3}(q)}{q}=\frac{1}{3}(4+3\cdot\frac{3}{4}-2\cdot\frac{9}{16})=\frac{41}{24}<1+\frac{1}{2}+\frac{1}{3}.$$

\subsection{Comparison with the harmonic bound}
\label{sec:comparation}

Write $c=q/m$ and $H_m=\sum_{k=1}^m k^{-1}$. We compare $B_{m,m_0}(q)$ with the independence benchmark $m_0c$ and the harmonic bound $m_0cH_m$.

\begin{proposition}
\label{prop:Bmm0}
    For fixed $m$ and $1\leq m_0 \leq m$, the function $B_{m,m_0}(q)$ is concave on $(0,1)$ and extends continuously to $B_{m,m_0}(0)=0$. Moreover,
    $$\frac{B_{m,m_0}(q_1)}{q_1}\geq \frac{B_{m,m_0}(q_2)}{q_2},\quad 0<q_1<q_2<1.$$
If $2\leq m_0\leq m$, then, for every $q\in(0,1)$,

\begin{equation}
\label{eq:area of Bmm0}
    m_0c<B_{m,m_0}(q)\le
    \min\left\{m_0cH_m-\big[m_0c-1+(1-c)^{m_0}\big],\,1-(1-q)^{m_0}\right\}
    <\min\{m_0cH_m,1\}.
\end{equation}

For every $0<\epsilon<\min\{\frac{q}{m},1-\frac{qm_0}{m}\},$ there is a model satisfying \Cref{assump::conditionally independent}, with two values of $Z$, each of probability $\frac{1}{2}$, and all non-null $p$-values equal to one, such that 
\begin{equation}
\label{eq::constuction of lower bound fdr}
    \text{FDR}\geq \frac{qm_0}{m}+\binom{m_0}{2}(\frac{q}{m})^{m_0-2}\epsilon^2.
\end{equation}
\end{proposition}

For $m_0=1$, \Cref{Corollary::m01} gives 
$$B_{m,1}(q)=\frac{q}{m}\sum_{k=1}^m\frac{1}{k}>\frac{q}{m}(m\geq 2).$$

Thus conditional independence alone does not give the independence bound $qm_0/m$ when $m\ge2$. For $m_0<m$, an FDR above this benchmark may still be below $q$.

For $m_0\ge2$ the gap from the harmonic bound is strictly positive at every fixed $q\in(0,1)$. Its order as $q$ decreases depends on the number of nonnulls.
\begin{proposition}
    \label{prop:upper bound order q}
    Fix $2\le m_0\le m$. As $q\downarrow0$,
    \[
    \frac{qm_0}{m}H_m-B_{m,m_0}(q)=
    \begin{cases}
       \Theta(q^2),&m\ge2m_0-2,\\
       \Theta(q),&m<2m_0-2.
    \end{cases}
    \]
    Consequently $\lim_{q\downarrow0} B_{m,m_0}(q)/q=(m_0/m)H_m$ if and only if $m\ge 2m_0-2$.
\end{proposition}

When $m_0$ is unknown, the BY correction runs BH at level $\alpha/H_m$
to control the FDR at level $\alpha$ under arbitrary dependence.
Can conditional independence yield a less conservative correction?
By \Cref{thm::Sharp bound for general m m0}, the smallest constant $C_m$ such that
$\mathrm{FDR}\le C_m q$ for every $m_0$ and $q\in(0,1)$ under \Cref{assump::conditionally independent} is
\[
C_m=\max_{1\le h\le m}\sup_{0<q<1}\frac{B_{m,h}(q)}{q}
=\max_{1\le h\le m}\lim_{q\downarrow0}\frac{B_{m,h}(q)}{q},
\]
where the second equality follows from \Cref{prop:Bmm0}.
For $h<m$, the harmonic bound gives a limit of at most $(h/m)H_m<H_m$.
For $h=m$ and $m\ge3$, \Cref{prop:upper bound order q} gives
$qH_m-B_{m,m}(q)=\Theta(q)$, so the limit is again strictly below $H_m$.
Thus, for $m\ge3$, running BH at level $\alpha/C_m>\alpha/H_m$
controls the FDR at level $\alpha$, strictly improving upon the BY correction.

\section{When does BH recover its usual FDR guarantee?}
\label{sec:BH recoveracy}
\subsection{Nonpositivity of \texorpdfstring{$D_i$}{the excess contribution} under PRDS and marginal validity}

The PRDS argument of \citet{benjamini2001control} bounds each null contribution separately. The following result gives $D_i\le0$ without conditional independence. Summing over the nulls yields $\mathrm{FDR}\le qm_0/m$.
\begin{theorem}
\label{thm::Di-nonpositive-under-prds}
Fix \(i\in\mathcal H_0\), and let $P=(p_1,\ldots,p_m)$
be the vector of \(p\)-values. Let \(K_i\) denote the number of
rejections made by the BH procedure after replacing the \(i\)-th
coordinate \(p_i\) by zero. Define $D_i$ as in \eqref{def::defence}. Assume the following conditions.

\begin{enumerate}
\item The null \(p\)-value \(p_i\) is marginally valid:
\[
\mathbb P(p_i\le t)\le t,
\qquad t\in[0,1].
\]

\item The vector \(P\) satisfies PRDS with respect to coordinate
\(i\) in the pointwise sense: for every coordinate-wise increasing
measurable set \(A\subseteq[0,1]^m\), there exists a version of
\[
t\longmapsto \mathbb P(P\in A\mid p_i=t)
\]
that is non-decreasing.
\end{enumerate}

Then
\[
D_i\le 0.
\]
\end{theorem}

\subsection{Asymptotic disappearance of the finite-sample defect}

Throughout this subsection, we fix the number of tests $m$ and let the calibration sample size $n$ tend to infinity.  We test the null hypotheses:
\[
    H_j: Z_{n+j}\sim Q, \qquad j\in[m],
\]
and write $\mathcal H_0=\{j\in[m]:H_j\text{ is true}\}$ and
$m_0=|\mathcal H_0|$.

Let $Z_i\stackrel{\mathrm{i.i.d.}}{\sim}P$, $i=1,\ldots,n$, be the
calibration observations. For each calibration sample size \(n\), let
\[
\mathcal D_n:=\sigma(Z_1,\ldots,Z_n)
\]
denote the \(\sigma\)-field generated by the corresponding calibration
sample. Thus, \(\mathcal D_n\) is the \(n\)-indexed counterpart of the
calibration \(\sigma\)-field \(\mathcal D\) used in the preceding
finite-sample analysis.

Conformal weighted p-values are defined in \Cref{eq::weighted p-value}, where tie-breaking variables $U_1,\ldots,U_m$ are i.i.d.
$\mathrm{Unif}(0,1)$ and independent of all observations. Throughout,
$V:\mathcal Z\to\mathbb R$ is a fixed deterministic measurable function.

For simplicity, in this section, we denote  $V_i=V(Z_i)$ and $W_j=w(X_{n+j})$.  Define
\begin{align}
 \widehat F_n(v,u,w_0)
 &=\frac{\sum_{r=1}^n w(X_r)\mathbf 1\{V_r<v\}
 +\left(w_0+\sum_{r=1}^n w(X_r)\mathbf 1\{V_r=v\}\right)u}
 {\sum_{r=1}^n w(X_r)+w_0},                           \\
 F(v,u)
 &=Q\{V(Z)<v\}+uQ\{V(Z)=v\}.            
\end{align}
As in \eqref{eq::weighted p-value}, set $\widehat F_n=1$ if its denominator is zero. The weighted conformal $p$-value and its counterpart under $Q$ are
\[
 p_{j,n}=\widehat F_n(V(Z_{n+j}),U_j,W_j),
 \qquad
 p_j^\infty=F(V(Z_{n+j}),U_j).
\]
For each null coordinate $j\in\mathcal H_0$, define
\[
 S_{j,n}(t)=\mathbb P(p_{j,n}\le t\mid\mathcal D_n).
\]

\citet{jin2026model} established asymptotic FDR control for weighted
conformal selection. For the fixed set of nulls in
\Cref{assump::covariate shift}, the limiting FDR can be evaluated exactly.
\begin{theorem}
\label{thm::defect-vanishing}
Suppose that \Cref{assump::covariate shift} holds and that $m$ and $\mathcal H_0$ are fixed.
Run BH at level $q\in(0,1)$ on $(p_{1,n},\ldots,p_{m,n})$.
For $j\in\mathcal H_0$, let
$K_{j,n}$ be the number of rejections after replacing $p_{j,n}$ by zero and
$D_{j,n}=\mathbb E\left[
 \frac{\mathbf 1\{p_{j,n}\le qK_{j,n}/m\}}{K_{j,n}}\right]-\frac qm.$
Assume further that
$$
\frac{dQ}{dP}(z)=w(X(z)),\qquad 0\le w(X(z))\le M<\infty, \qquad \mathbb E_P[w(X)]=1.
$$
Then
\[
 D_{j,n}\to0\quad(j\in\mathcal H_0),
 \qquad
 \operatorname{FDR}_n\longrightarrow q\frac{m_0}{m}\le q.
\] 
\end{theorem}

By \eqref{eq::marginal validity}, $\E[S_{j,n}(t)]=t$ for every $n$. As $n$ grows, $S_{j,n}(t)$ itself converges to $t$ in $L^{1}$ at each BH cutoff(\Cref{thm:S-determinization}), so the covariance term in \eqref{eq::cov decomposition} vanishes.

\section{A numerical comparison with four tests}
\label{sec:fourtests}

How close can a fixed distribution come to the maximum as the level
varies? We use the two sets from the introduction for all seven levels
in \Cref{fig:fourtests}. Write $h=m_0$ and $A=(0.025,0.05]$. Select
$S=A$ with probability $1/40$ and $S=[0,1]\setminus A$ otherwise.
Given $S$, draw the $h$ null $p$-values independently and uniformly on
$S$ and set the $4-h$ nonnull $p$-values to zero. Since each set is
selected with probability equal to its length, every null marginal
is uniform. For each $h$ only the critical values change with $q$.

Let $\mathcal F_h(q)$ denote the FDR in this model and let $N_j$ count the null $p$-values in $I_j$. Given $S$, the five null
counts $(N_1,\ldots,N_5)$ are multinomial with $h$ trials and cell
probabilities $|I_j\cap S|/|S|$, where $|\cdot|$ denotes length. We
enumerate the count vectors and average over the two sets. In particular,
\[
 R=|\mathcal{R}|=\max\biggl(\{0\}\cup
 \biggl\{k\in[4]:4-h+\sum_{j=1}^k N_j\ge k\biggr\}\biggr),
 \qquad
 \mathcal F_h(q)=\E\biggl[\frac{R-(4-h)}{R\vee1}\biggr].
\]
The computation uses rational probabilities throughout.

For comparison let $L_h(q)=B_{4,h}(q)$ for $h=1,2,4$ and let
$L_3(q)=B^{(128)}_{4,3}(q)$. By \Cref{Corollary::m01} and \Cref{thm::m02},
\[
 L_1(q)=\frac{25q}{48},\qquad
 L_2(q)=\frac{25q}{24}-\frac{q^2}{4(4-3q)}.
\]
For $h=4$ we set $s_4=1$ and solve \eqref{eq::solutionofsk} for $k<4$ on the increasing branches
of $F_k(s)-sF_k'(s)$, then solve \eqref{eq::condtionofthesolutionofc}
for $c$. Bisection with rational endpoints brackets $L_4(q)$ to within
$10^{-12}$ at each level. For $h=3$, \Cref{prop:BNmm0} gives
\[
 0\le B_{4,3}(q)-L_3(q)\le\frac{15}{4\cdot128^2}<0.000229.
\]
At $q=0.05$, for example, $L_3(q)=3225863/41943040$, so that
$0.0769105<B_{4,3}(q)<0.0771395$.

\begin{figure}[!t]
\centering
\begingroup
\small
\setlength{\tabcolsep}{0.55pt}
\setlength{\fboxsep}{0pt}
\newcommand{\bhcell}[3]{\colorbox[HTML]{#1}{\makebox[0.122\linewidth]{%
\rule[-6.0pt]{0pt}{19.6pt}\textcolor{#2}{#3}}}}
\begin{tabular}{@{}r@{\hspace{7pt}}*{7}{c}@{}}
\multicolumn{8}{@{}l}{(a) Fixed distribution, $\mathcal F_h(q)/q$}\\[2pt]
$h\,\backslash\,q$ & 0.010 & 0.025 & 0.050 & 0.075 & 0.100 & 0.150 & 0.200\\[2pt]
1 & \bhcell{E0EEF3}{black}{0.250} &
\bhcell{E0EEF3}{black}{0.250} &
\bhcell{E0EEF3}{black}{0.250} &
\bhcell{E0EEF3}{black}{0.250} &
\bhcell{E0EEF3}{black}{0.250} &
\bhcell{E0EEF3}{black}{0.250} &
\bhcell{E0EEF3}{black}{0.250}\\[1pt]
2 & \bhcell{CBE4EB}{black}{0.500} &
\bhcell{CBE4EB}{black}{0.500} &
\bhcell{BEDDE5}{black}{0.581} &
\bhcell{D0E6ED}{black}{0.447} &
\bhcell{CEE6EC}{black}{0.462} &
\bhcell{CDE5EC}{black}{0.476} &
\bhcell{CCE5EC}{black}{0.483}\\[1pt]
3 & \bhcell{A2D0D8}{black}{0.750} &
\bhcell{A2D0D8}{black}{0.750} &
\bhcell{69ADB9}{black}{1.112} &
\bhcell{A3D0D8}{black}{0.745} &
\bhcell{BFDEE5}{black}{0.575} &
\bhcell{B4D9E0}{black}{0.640} &
\bhcell{AFD6DE}{black}{0.672}\\[1pt]
4 & \bhcell{79BBC4}{black}{1.000} &
\bhcell{79BBC4}{black}{1.000} &
\bhcell{307D92}{white}{1.499} &
\bhcell{4C95A5}{black}{1.308} &
\bhcell{5AA1AF}{black}{1.213} &
\bhcell{94C8D1}{black}{0.836} &
\bhcell{ADD5DD}{black}{0.684}\\[8pt]
\multicolumn{8}{@{}l}{(b) Maximum over the model class (grid maximum for $h=3$), $L_h(q)/q$}\\[2pt]
$h\,\backslash\,q$ & 0.010 & 0.025 & 0.050 & 0.075 & 0.100 & 0.150 & 0.200\\[2pt]
1 & \bhcell{C8E2E9}{black}{0.521} &
\bhcell{C8E2E9}{black}{0.521} &
\bhcell{C8E2E9}{black}{0.521} &
\bhcell{C8E2E9}{black}{0.521} &
\bhcell{C8E2E9}{black}{0.521} &
\bhcell{C8E2E9}{black}{0.521} &
\bhcell{C8E2E9}{black}{0.521}\\[1pt]
2 & \bhcell{73B6C0}{black}{1.041} &
\bhcell{73B6C0}{black}{1.040} &
\bhcell{73B6C0}{black}{1.038} &
\bhcell{74B6C0}{black}{1.037} &
\bhcell{74B7C0}{black}{1.035} &
\bhcell{74B7C1}{black}{1.031} &
\bhcell{75B8C1}{black}{1.027}\\[1pt]
3 & \bhcell{2C768C}{white}{1.555} &
\bhcell{2D768D}{white}{1.550} &
\bhcell{2D788E}{white}{1.538} &
\bhcell{2E7A8F}{white}{1.526} &
\bhcell{2F7B90}{white}{1.514} &
\bhcell{327E93}{white}{1.489} &
\bhcell{368296}{white}{1.462}\\[1pt]
4 & \bhcell{194E6C}{white}{1.854} &
\bhcell{194F6C}{white}{1.849} &
\bhcell{1A506D}{white}{1.839} &
\bhcell{1A526F}{white}{1.828} &
\bhcell{1B5370}{white}{1.817} &
\bhcell{1D5672}{white}{1.794} &
\bhcell{1E5975}{white}{1.769}\\[8pt]
\multicolumn{8}{@{}l}{(c) Difference, $\{L_h(q)-\mathcal F_h(q)\}/q$}\\[2pt]
$h\,\backslash\,q$ & 0.010 & 0.025 & 0.050 & 0.075 & 0.100 & 0.150 & 0.200\\[2pt]
1 & \bhcell{DFEEF2}{black}{0.271} &
\bhcell{DFEEF2}{black}{0.271} &
\bhcell{DFEEF2}{black}{0.271} &
\bhcell{DFEEF2}{black}{0.271} &
\bhcell{DFEEF2}{black}{0.271} &
\bhcell{DFEEF2}{black}{0.271} &
\bhcell{DFEEF2}{black}{0.271}\\[1pt]
2 & \bhcell{C4E1E8}{black}{0.541} &
\bhcell{C4E1E8}{black}{0.540} &
\bhcell{CFE6EC}{black}{0.457} &
\bhcell{BCDDE4}{black}{0.589} &
\bhcell{BFDEE5}{black}{0.573} &
\bhcell{C2DFE7}{black}{0.555} &
\bhcell{C4E0E8}{black}{0.544}\\[1pt]
3 & \bhcell{99CBD3}{black}{0.805} &
\bhcell{9ACBD4}{black}{0.800} &
\bhcell{D1E7ED}{black}{0.426} &
\bhcell{9DCDD5}{black}{0.782} &
\bhcell{83C0C9}{black}{0.938} &
\bhcell{92C7D0}{black}{0.848} &
\bhcell{9BCCD4}{black}{0.790}\\[1pt]
4 & \bhcell{91C7CF}{black}{0.854} &
\bhcell{92C7D0}{black}{0.849} &
\bhcell{D9EBF0}{black}{0.339} &
\bhcell{C8E2E9}{black}{0.520} &
\bhcell{BADBE3}{black}{0.605} &
\bhcell{80BEC7}{black}{0.958} &
\bhcell{6DB1BC}{black}{1.084}\\[1pt]
\end{tabular}
\endgroup
\caption{BH with four tests. Darker shading denotes larger values on
a common scale. In (a), values above one indicate failure of control
at level $q$. In (b) and (c), the row $h=3$ uses the grid optimum.
The error in either normalized row is at most $15/(4\cdot128^2q)$
before rounding. Each entry is rounded separately.}
\label{fig:fourtests}
\end{figure}

The grid calculation can be verified from five support points per
column. Let $v_j(r)$ have its first $j-1$ coordinates zero and its
remaining coordinates $r/128$. Each column uses $v_3(128)$ and
$v_4(128)$, together with the three points below. A pair $(j,r)$
represents $v_j(r)$.
\[
\begin{array}{c|ccccccc}
q &0.010&0.025&0.050&0.075&0.100&0.150&0.200\\ \hline
 & (1,0)&(1,1)&(1,2)&(1,4)&(1,5)&(1,8)&(1,11)\\
 & (1,1)&(1,2)&(1,3)&(2,6)&(1,6)&(2,14)&(1,12)\\
 & (2,1)&(2,3)&(2,4)&(2,7)&(2,10)&(2,15)&(2,20)
\end{array}
\]
Solving the five equalities in \eqref{eq::BNmm0} on each support gives
nonnegative weights. We interpolated $\Phi$ at these points by an
affine function and checked, in integer arithmetic after clearing
denominators, that it dominates $\Phi_{\mathbf b}$ for each of the
five positions of the nonnull and all $\binom{132}{4}=12{,}082{,}785$
grid points. The affine bound at $(q/4,q/2,3q/4,q)$ thus equals the FDR of the
corresponding mixture.

For $0<q\le0.025$, $\mathcal F_h(q)=hq/4$. Indeed, given $S=A$ no null is rejected.
Given $S=A^c$, the conditional null probabilities at the
critical values are those of independent uniforms at level $40q/39$.
At $q=0.05$ all four hypotheses are rejected whenever $S=A$.
For $h=3$, given $S=A^c$, the number $J$ of nulls at or below
$0.025$ is binomial with parameters $3$ and $1/39$. The other nulls exceed $0.05$. The nonnull zero
ensures that all $J$ are rejected. Hence
\[
 \mathcal F_3(0.05)=\frac1{40}\frac34+\frac{39}{40}\E\frac{J}{J+1}
 =\frac{6767}{121680}\simeq0.05561.
\]
At the same level $\mathcal F_4(0.05)=4447/59319\simeq0.07497$, compared with
$B_{4,4}(0.05)\simeq0.09194$. As $q$ increases from $0.05$ to $0.10$,
$\mathcal F_3(q)/q$ falls from $1.112$ to $0.575$, whereas $L_3(q)/q$ changes
from $1.538$ to $1.514$. At the first level the interval $A$ falls above the second
critical value, while at the second it lies entirely below or at that
value. The second BH cutoff, $q/2$, moves from the lower endpoint of $A$ to its upper endpoint. The change in the fixed model is therefore much larger than
the change in the worst case.

Why can the FDR exceed $q$ for $h=2$ in panel $(b)$ but never in panel $(a)$? With two nonnull zeros, a false rejection requires at least three rejections. Each null therefore contributes at most $\mathbbm{1}\{p_i\leq q\}/3$ to the FDP, so $\mathcal{F}_2(q)\leq 2q/3$, whereas $B_{4,2}(0.05)\approx 0.05192>0.05.$

\clearpage
\section{Proofs}
\label{sec:proofs}

We first calculate the weighted-rank example and establish the
leave-one-out identity. The two-test proof then introduces the affine
upper bound used in the general optimization. The remaining proofs
treat the grid approximation, the exact solutions, the harmonic
comparison and the two guarantees in \Cref{sec:BH recoveracy}.

\subsection{Calculation for \texorpdfstring{Example~\ref{ex:weighted}}{Example \ref*{ex:weighted}}}
\label{sec:weightedcalc}
The density ratio $w(x)=Q_X(x)/P_X(x)$ is proportional to
$(r_A,r_B,r_C)=(1,2,20)$. The common factor cancels in
\eqref{eq::weighted p-value}. Write $v_a$ for the score at $a$.
Given $X_1=a$ and $X_{1+j}=b$, the rank is
\[
 p_j=\frac{r_a\mathbf1\{v_a<v_b\}+
 (r_b+r_a\mathbf1\{v_a=v_b\})U_j}{r_a+r_b}.
\]
Since $U_j$ is uniform, writing $[z]_0^1=\min\{1,\max\{0,z\}\}$ gives
\begin{equation}
\label{eq::F_ab}
F_{a,b}(t):=\pr(p_j\leq t|X_1=a,X_{1+j}=b)=
\begin{cases}
\left[\dfrac{t(r_a+r_b)}{r_b}\right]_0^1,
& v_a>v_b, \\[8pt]
t,
& v_a=v_b, \\[8pt]
\left[\dfrac{t(r_a+r_b)-r_a}{r_b}\right]_0^1,
& v_a<v_b.
\end{cases}\end{equation}

The diagonal terms satisfy $F_{a,a}(t)=t$. For $v_a>v_b$,
the two conditional uniforms for $(a,b)$ and $(b,a)$ occupy adjacent
intervals of lengths $r_b/(r_a+r_b)$ and $r_a/(r_a+r_b)$. Thus
\[
 r_b F_{a,b}(t)+r_a F_{b,a}(t)=(r_a+r_b)t.
\]
As $P_X(a)Q_X(b)=r_b/69$, summation over the three unordered
pairs and the three diagonal terms gives $\pr(p_j\le t)=t$.
Conditionally on $X_1=a$, the two ranks are independent with CDF
\[
 G_a(t)=\frac{F_{a,A}(t)+2F_{a,B}(t)+20F_{a,C}(t)}{23}.
\]
At the two critical values \eqref{eq::F_ab} gives

\begin{equation}
\label{table::G}
    \begin{array}{c|cc}
a & G_a(q/2) & G_a(q) \\
\hline
A & \frac{45}{92} & \frac{109}{115} \\
B & \frac{54}{115} & \frac{223}{230} \\
C & \frac{9}{23} & \frac{18}{23}
\end{array}
\end{equation}

Let $x_a=G_a(q/2)$ and $y_a=G_a(q)$. There is a rejection if at least
one rank lies in $[0,q/2]$ or both lie in $(q/2,q]$. These events
are disjoint. Since both nulls are true,
\[
 \mathrm{FDR}=\frac13\sum_{a\in\{A,B,C\}}
 \{1-(1-x_a)^2+(y_a-x_a)^2\}
 =\frac{28573}{31740}.
\]

\subsection{Proof of \texorpdfstring{\Cref{prop::decomposition of FDR}}{Proposition \ref*{prop::decomposition of FDR}}}
Write $R=|\mathcal R|$. Recall that $$\text{FDR}=\E[\sum_{i\in \mathcal{H}_0}\frac{\mathbbm{1}\{i\in \mathcal{R}\}}{|\mathcal{R}|\vee 1}],$$
where $\mathcal{R}$ is obtained by the BH-procedure applied to $\{p_j\}_{j=1}^{m}.$
Then we can show that
$$ \frac{\1\{i\in\cR\}}{|\cR|\vee1}= \frac{\1\{p_i\le \frac{q K_i}{m}\}}{K_i}.$$
Since $K_i\ge 1$, the denominator on the right does not vanish.
The proof proceeds in two directions.
\begin{enumerate}
    \item Assume $i\in\cR.$ Since the original BH rejects $|\cR|$ hypotheses in total, $p_i\le \frac{q|\cR|}{m}.$ Now decrease $p_i$ from its original value to zero.
Decreasing a p-value cannot reduce the BH rejection count, so $K_i\ge |\cR|.$ Then, 
\begin{equation}
\label{eq::FDR decomposition 1}
p_i \le \frac{q|\cR|}{m}\le \frac{qK_i}{m}.
\end{equation} The BH on the zeroed vector rejects $K_i$ hypotheses, which means at least $K_i$ p-values in the zeroed vector do not exceed $qK_i/m$. One of these p-values is the $i$-th coordinate, which was set to zero.
Restoring it from zero to its original value $p_i$, by \eqref{eq::FDR decomposition 1}, the original p-value vector still has at least $K_i$ coordinates not exceeding $\frac{q K_i}{m}$. By the BH definition, $|\cR|\ge K_i.$ Therefore, $|\cR|=K_i.$

In summary, $i\in\cR\Longrightarrow p_i\le\frac{qK_i}{m}\,\,\text{and}\,\, R=K_i.$
\item Conversely, assume $p_i\le \frac{qK_i}{m}.$ The BH on the zeroed vector rejects $K_i$ hypotheses.
Therefore, in the zeroed p-value vector, at least $K_i$ coordinates do not exceed $\frac{qK_i}{m}.$ Restore the $i$-th coordinate from zero to $p_i$. Since $p_i\le \frac{qK_i}{m}$ by assumption, there remain at least $K_i$ coordinates not exceeding $\frac{qK_i}{m}$ in the original vector. So the original BH rejects at least $K_i$ hypotheses: $|\cR| \ge K_i.$ On the other hand, decreasing $p_i$ to zero cannot reduce the rejection count, so $K_i\ge |\cR|.$ Then, $R=K_i.$
Therefore,
$
p_i\le \frac{qK_i}{m}
\Longrightarrow
i\in\cR
\,\,\text{and}\,\,
R=K_i.
$
\end{enumerate} 

As discussed above, $\{i\in\cR\}$ coincides with the event $\{p_i\le \frac{qK_i}{m}\},$ and on this event $|\cR|=K_i$.

Therefore
\[
\frac{\1\{i\in\cR\}}{|\cR|\vee1}
=
\frac{\1\{p_i\le \frac{qK_i}{m}\}}{K_i}.
\]

The identity is proved.
Back to the FDR, as discussed above,
$$
\text{FDR}
=
\sum_{i\in\mathcal H_0}
\E\left[\frac{\1\{p_i\le \frac{qK_i}{m}\}}{K_i}\right]= \sum_{i\in\mathcal H_0}\left(\frac qm+D_i\right)
=
q\frac{m_0}{m}+\sum_{i\in\mathcal H_0}D_i.
$$
where the second equation holds by the definition of $D_i$.

Since $K_i\in\{1,\ldots,m\}$, for every sample point we have$\1\{p_i\le \frac{qK_i}{m}\}=\sum_{k=1}^m\1\{p_i\le \frac{qk}{m}\}\1\{K_i=k\}.$

Moreover, on the event $\{K_i=k\}$, $\frac{1}{K_i}=\frac{1}{k}.$ Hence pointwise
$$
\frac{\1\{p_i\le \frac{qK_i}{m}\}}{K_i}
=
\sum_{k=1}^m
\frac{1}{k}
\1\{p_i\le \frac{qk}{m}\}
\1\{K_i=k\}.
$$

Taking expectations on both sides, 
$$
\begin{aligned}
\E\left[
\frac{\1\{p_i\le \frac{qK_i}{m}\}}{K_i}
\right]&=
\sum_{k=1}^m
\frac{1}{k}
\E\left[
\1\{p_i\le \frac{qk}{m}\}
\1\{K_i=k\}
\right]=
\sum_{k=1}^m \frac{1}{k}\E\left[
\E\left[
\1\{p_i\le \frac{qk}{m}\}
\1\{K_i=k\}
\mid\cD
\right]
\right],
\end{aligned}
$$
the second equation holds through the tower property.

Since $p_i$ is replaced by zero, $K_i$ is measurable with respect to $\sigma(p_j:j\ne i)$. Conditional independence therefore gives
\begin{equation}
    \label{eq:conditional indepence}
    p_i\perp K_i\mid\cD.
\end{equation}
It follows that the product inside the conditional expectation factors as follows.
\[
\begin{aligned}
\E\left[
\1\{p_i\le \frac{qk}{m}\}
\1\{K_i=k\}
\mid\cD
\right]=
\E\left[
\1\{p_i\le \frac{qk}{m}\}
\mid\cD
\right]
\E\left[
\1\{K_i=k\}\mid\cD
\right]=G_{\D}(\frac{qk}{m})h_{k}(\cD),
\end{aligned}
\]
where the last equation holds with the definition.

Substituting back into the original equation:
$
\begin{aligned}
&\E\left[
\frac{\1\{p_i\le \frac{qK_i}{m}\}}{K_i}
\right]=
\sum_{k=1}^m
\frac{1}{k}
\E\left[
h_{k}(\cD)
\,G_{\D}(\frac{qk}{m})
\right].
\end{aligned}
$

Also by the definition of $h_{k}(\mathcal{D})$, $\sum_{k=1}^m h_{k}(\cD)=1$,
$
\sum_{k=1}^m
\frac{1}{k}
\E[h_{k}(\cD)\,\frac{qk}{m}]=
\frac{q}{m}
\E\left[
\sum_{k=1}^m h_{k}(\cD)
\right]=
\frac{q}{m}.
$
By the definition of $D_i$, subtracting the equation gives,
\[
\begin{aligned}
D_i
&=
\sum_{k=1}^m
\frac{1}{k}
\E\left[
h_{k}(\cD)
\,G_{\D}(\frac{qk}{m})
\right]-\frac{q}{m}=
\sum_{k=1}^m
\frac{1}{k}
\E\left[
h_{k}(\cD)
\bigl(G_{\D}(\frac{qk}{m})-\frac{qk}{m}\bigr)
\right].
\end{aligned}
\]

For each $k$, use the identity $\E[XY]=\E[X]\E[Y]+\text{Cov}(X,Y).$ Set
$
X=h_{k}(\cD),
$
and
$Y=G_{\D}(\frac{qk}{m})-\frac{qk}{m}.$

Then
\[
\begin{aligned}
\E\left[
h_{k}(\cD)
\bigl(G_{\D}(\frac{qk}{m})-\frac{qk}{m}\bigr)
\right]&=
\E[h_{k}(\cD)]
\,\E[G_{\D}(\frac{qk}{m})-\frac{qk}{m}]+
\text{Cov}\left(
h_{k}(\cD),
G_{\D}(\frac{qk}{m})-\frac{qk}{m}
\right).
\end{aligned}
\]

In the first term,$\E[h_{k}(\cD)]=\E[\pr(K_i=k\mid\cD)]=\pr(K_i=k).$ The second mean is
$
\E[G_{\D}(\frac{qk}{m})-\frac{qk}{m}]
=\E\left[
\Pr(p_i\le qk/m\mid\cD)
\right]-\frac{qk}{m}=
\mu_{k},
$
the second equation holds through the tower property.

Therefore
\[
\E\left[
h_{k}(\cD)
\bigl(G_{\D}(\frac{qk}{m})-\frac{qk}{m}\bigr)
\right]=
\pr(K_i=k)\,\mu_{k}+
\text{Cov}\left(
h_{k}(\cD),
G_{\D}(\frac{qk}{m})-\frac{qk}{m}
\right).
\]

Multiplying by $1/k$ and summing over $k$ gives
$
D_i=M_i+C_i.
$ The proof is complete.

\subsection{Proof of \texorpdfstring{\Cref{Corollary::m=2}}{Corollary \ref*{Corollary::m=2}}}

When $m=2$, the BH critical values are
$t_1=\frac{q}{2}, t_2=q.$ By the tower property and marginal uniformity, $\E[G_{\cD}(q/2)]=\E[\pr(p_i\le q/2\mid\cD)]=
\pr(p_i\le q/2)=\frac{q}{2}.$
and similarly
$\E[G_{\cD}(q)]=\pr(p_i\le q)= q.$
Therefore, marginal exactness holds at both BH critical values $M_i=0.$ Now, we turn to handle the explicit computation of $K_i$ when $m=2$. Without loss of generality, take $i=1$. After zeroing $p_1$, the p-value vector is $(0,p_2)$.
Sorted, this remains $0\le p_2$.

The first BH critical line is $t_1=q/2$.
Since $0\le q/2$, BH rejects at least one hypothesis. The second BH critical line is $t_2=q$. Therefore:
\begin{itemize}
\item If $p_2\le q$, then the second ordered p-value satisfies
$p_{(2)}=p_2\le q=t_2,$
so BH rejects both hypotheses:
$K_1=2;$
\item If $p_2>q$, the second critical line is not satisfied; only the zeroed coordinate is rejected:
$K_1=1.$
\end{itemize}

Hence, the events coincide:
$
\{K_1=2\}=\{p_2\le q\},
\{K_1=1\}=\{p_2>q\}.
$

Given $\cD$,
\[
\begin{aligned}
h_{2}(\cD)
&:=
\pr(K_1=2\mid\cD)=
\pr(p_2\le q\mid\cD)=
G_{\cD}(q)
\end{aligned}
\]
Similarly,
$h_{1}(\cD)=1-G_{\cD}(q).$

In the all-null case ($|\mathcal{H}_0|=2$), for simplicity, we denote $G_{\cD}(q/2):=X_\D, G_{\cD}(q):=Y_\D.$ By the general defect decomposition in \Cref{prop::decomposition of FDR},
$$
\begin{aligned}
D_1
&=
\text{Cov}\left(
h_{1}(\cD),
G_{\cD}(q/2)-q/2
\right)+
\frac{1}{2}
\text{Cov}\left(
h_{2}(\cD),
G_{\cD}(q)-q
\right),
\end{aligned}
$$
where the marginal term $M_1=0$.

Substituting $h_{1},h_{2}$
and
$G_{\cD}(q/2), G_{\cD}(q)$
we obtain
$$
\begin{aligned}
D_1
&=
\text{Cov}\left(
1-Y_{\cD},
X_{\cD}-q/2
\right)+\frac{1}{2}
\text{Cov}\left(
Y_{\cD},
Y_{\cD}-q
\right).
\end{aligned}
$$
Compute the first term:
$
\text{Cov}\left(
1-Y_{\cD},
X_{\cD}-q/2
\right)=-
\text{Cov}\left(
Y_{\cD},
X_{\cD}-q/2
\right)=-
\text{Cov}(X_{\cD},Y_{\cD}).
$
The equation holds since a constant has zero covariance with any random variable and subtracting a constant does not change covariance.
The covariance in the second term is
\[
\begin{aligned}
\text{Cov}\left(
Y_{\cD},
Y_{\cD}-q
\right)
=
\text{Cov}(Y_{\cD},Y_{\cD})
-
\text{Cov}(Y_{\cD},q)=
\Var(Y_{\cD})-0=
\Var(Y_{\cD}).
\end{aligned}
\]

Substituting together, we can achieve that
$D_1=\frac{1}{2}\Var(Y_{\cD})-\text{Cov}(X_{\cD},Y_{\cD}).$
By exchange symmetry, $D_2=D_1.$ In the all-null case,
$$
\text{FDR}=q+D_1+D_2=q+2D_1=q+\operatorname{Var}(Y_{\D})-2\operatorname{Cov}(X_{\D},Y_{\D}).
$$
Using $\mathbb E[X_\D]=\frac q2,\mathbb E[Y_\D]=q,$
we can rewrite
\begin{align*}
\operatorname{FDR}
&=
q+\operatorname{Var}(Y_\D)
-2\operatorname{Cov}(X_\D,Y_\D)\\
&=
q+(\mathbb E[Y_\D^2]-\mathbb E[Y_\D]^2)
-2(\mathbb E[X_\D Y_\D]
-\mathbb E[X_\D]\mathbb E[Y_\D])\\
&=
q+\mathbb E[Y_\D^2]-q^2
-2\mathbb E[X_\D Y_\D]
+2\left(\frac q2\right)q\\
&=
q+\mathbb E[Y_\D^2]-2\mathbb E[X_\D Y_\D].
\end{align*}
Since \(q=2\mathbb E[X_\D]\), it follows that
\[
\operatorname{FDR}
=
2\mathbb E[X_\D]+\mathbb E[Y_\D^2]-2\mathbb E[X_\D Y_\D]
=
\mathbb E\!\left[2X_\D+Y_\D^2-2X_\D Y_\D\right].
\]

Then, we set $0<a<1$. We claim that, for every
$0\leq x\leq y\leq 1$,
\begin{equation}
\label{eq:affine-majorant}
2x+y^2-2xy
\leq
a^2+(1-a)^2x+(1-a^2)y.
\end{equation}

To prove this inequality, define the difference between the right-hand
side and the left-hand side by
\[
L_a(x,y)
:=
a^2+(1-a)^2x+(1-a^2)y
-\left(2x+y^2-2xy\right).
\]
For each fixed $y$, the function $x\mapsto L_a(x,y)$ is affine.
Since the admissible interval for $x$ is $[0,y]$, its minimum over that
interval must occur at one of the endpoints $x=0$ or $x=y$.

For completeness, it is sufficient to check the two
endpoints \(x=0\) and \(x=y\), since For each fixed \(y\), we may write
\begin{align*}
L_a(x,y)
&=
a^2+(1-a)^2x+(1-a^2)y
-\left(2x+y^2-2xy\right)\\
&=
\left[a^2+(1-a^2)y-y^2\right]
+
x\left[(1-a)^2-2+2y\right].
\end{align*}
Thus, as a function of \(x\), \(L_a(x,y)\) is linear up to an additive
constant, i.e., it is affine.

If the coefficient of \(x\) is positive, then \(L_a(x,y)\) is
increasing in \(x\), and hence its minimum over \(x\in[0,y]\) is attained
at \(x=0\). If the coefficient is negative, then it is decreasing in
\(x\), and its minimum is attained at \(x=y\). If the coefficient is
zero, then it is constant in \(x\). Therefore,
\[
\min_{0\leq x\leq y}L_a(x,y)
=
\min\left\{L_a(0,y),L_a(y,y)\right\}.
\]
Consequently, it suffices to verify that both endpoint values are
nonnegative.

At $x=0$, we have
\begin{align*}
L_a(0,y)=
a^2+(1-a^2)y-y^2=
(1-y)(a^2+y)\geq 0,
\end{align*}
because $0\leq y\leq 1$.

At $x=y$, we have
\begin{align*}
L_a(y,y)
&=
a^2+(1-a)^2y+(1-a^2)y
-\left(2y-y^2\right)
\\
&=
a^2-2ay+y^2
=
(y-a)^2\geq 0.
\end{align*}
It follows that $L_a(x,y)\geq0$ for every $0\leq x\leq y\leq1$,
which proves \eqref{eq:affine-majorant}.

Applying \eqref{eq:affine-majorant} to $(X_\D,Y_\D)$ and taking expectations,
we obtain
\begin{align}
\operatorname{FDR}
&=
\mathbb E\!\left[2X_\D+Y_\D^2-2X_\D Y_\D\right]
\nonumber\leq
a^2
+(1-a)^2\mathbb E[X_\D]
+(1-a^2)\mathbb E[Y_\D]
\nonumber\\
&=
a^2
+\frac q2(1-a)^2
+q(1-a^2).
\label{eq:expected-majorant}
\end{align}

We set $a:=\frac{q}{2-q}.$
Since $0<q<1$, we have $0<a<1$, which gives
$1-a=1-\frac{q}{2-q}=\frac{2(1-q)}{2-q}$
and
$ 1-a^2=1-\frac{q^2}{(2-q)^2}=\frac{4(1-q)}{(2-q)^2}.$
Therefore, the right-hand side of \eqref{eq:expected-majorant} equals
\begin{align*}
a^2+\frac q2(1-a)^2+q(1-a^2)
&=
\frac{q^2}{(2-q)^2}
+
\frac q2
\frac{4(1-q)^2}{(2-q)^2}
+
q\frac{4(1-q)}{(2-q)^2}
\\
&=
\frac{
q^2+2q(1-q)^2+4q(1-q)
}{
(2-q)^2
}
\\
&=
\frac{
q(3-2q)(2-q)
}{
(2-q)^2
}
=
\frac{q(3-2q)}{2-q}.
\end{align*}
Hence
\begin{equation}
\label{eq:FDR-upper-bound}
\operatorname{FDR}
\leq
\frac{q(3-2q)}{2-q}.
\end{equation}

Equality is attained by the two-point distribution
\begin{equation}
\label{eq:extremal-XY}
(X_\D,Y_\D)
=
\begin{cases}
(0,1),
&\text{with probability } q/2,\\[0.5ex]
(a,a),
&\text{with probability } 1-q/2,
\end{cases}
\qquad
a=\frac{q}{2-q}.
\end{equation}
This distribution satisfies the required moment constraints. Indeed,
\begin{align*}
\mathbb E[X_\D]
&=
\left(1-\frac q2\right)a=
\frac{2-q}{2}\frac{q}{2-q}=
\frac q2,\quad
\mathbb E[Y_\D]=
\frac q2
+
\left(1-\frac q2\right)a
=
\frac q2+\frac q2=
q.
\end{align*}
Also, both support points satisfy $0\leq X_\D\leq Y_\D\leq1$.

The affine bound \eqref{eq:affine-majorant} is exact at both support
points. At $(x,y)=(0,1)$, $L_a(0,1)=0,$
while at $(x,y)=(a,a)$, $L_a(a,a)=(a-a)^2=0.$
Consequently, equality holds in \eqref{eq:FDR-upper-bound}.

\begin{proposition}[Realizability by exact uniform marginals]
\label{prop:extremizer-realizable}
The extremal distribution in \eqref{eq:extremal-XY} can be realized by
conditionally i.i.d. $p$-values whose unconditional marginal distribution
is exactly $\operatorname{Unif}(0,1)$.
\end{proposition}

\begin{proof}
Let $\mathcal D=\sigma(Z)$, where $Z$ takes two values,
$d_1$ and $d_2$, with
\[
\mathbb P(Z=d_1)=\frac q2,
\qquad
\mathbb P(Z=d_2)=1-\frac q2.
\]

Conditionally on $Z=d_1$, let each $p$-value be uniformly
distributed on $(q/2,q]$. Its conditional density is
\[
f_1(t)
=
\frac{2}{q}\,
\mathbf 1\left\{\frac q2<t\leq q\right\}.
\]
Therefore,
\[
G_{d_1}(q/2)=0,
\qquad
G_{d_1}(q)=1.
\]

Conditionally on $Z=d_2$, let each $p$-value have density
\[
f_2(t)
=
\frac{1}{1-q/2}\,
\mathbf 1\left\{
t\in[0,q/2]\cup(q,1]
\right\}.
\]
The total length of its support is
$\frac q2+(1-q)=1-\frac q2,$
so $f_2$ integrates to one. Moreover,
$
G_{d_2}(q/2)
=
\frac{q/2}{1-q/2}
=
\frac{q}{2-q}
=
a,
$
and, because there is no conditional mass in $(q/2,q]$,
$
G_{d_2}(q)=a.
$
Thus
\[
\bigl(G_{\mathcal D}(q/2),G_{\mathcal D}(q)\bigr)
=
\begin{cases}
(0,1),
&Z=d_1,\\
(a,a),
&Z=d_2,
\end{cases}
\]
which is exactly the extremal distribution
\eqref{eq:extremal-XY}.

It remains to verify the unconditional marginal distribution. The
unconditional density of each $p$-value is
\[
f(t)
=
\frac q2 f_1(t)
+
\left(1-\frac q2\right)f_2(t).
\]
For $t\in(q/2,q]$, $f(t)=\frac q2\frac{2}{q}=1;$ For $t\in[0,q/2]\cup(q,1]$,
$f(t)=\left(1-\frac q2\right)\frac{1}{1-q/2}=1.$
Hence
\[
f(t)=1
\qquad\text{for Lebesgue-almost every }t\in[0,1],
\]
and therefore
\[
p_i\sim\operatorname{Unif}(0,1)
\]
marginally. Drawing $p_1,p_2$ independently conditional on
$\mathcal D$ gives the required conditionally i.i.d. construction.
\end{proof}

For Example~\ref{ex:weighted}, substitution of \eqref{table::G} gives
\[
 \Var(Y_\D)=\frac{553}{79350},\qquad
 \operatorname{Cov}(X_\D,Y_\D)=\frac{357}{105800},\qquad
 D_1=D_2=\frac{7}{63480}.
\]
Thus $q+D_1+D_2$ agrees with the direct calculation.

\subsection{Proof of \texorpdfstring{\Cref{thm::Sharp bound for general m m0}}{Theorem \ref*{thm::Sharp bound for general m m0}}}

We first give the polynomial formula. For fixed $\mathbf{b}$ and $i\in \mathcal{H}_0$, let $\mathbf{c}=(c_1,\cdots,c_{m+1})$ count the other $m_0-1$ null $p$-values $\{p_{\ell}\}_{\ell \in \mathcal{H}_0,\ell\neq i}$ in the BH intervals, and define 
\begin{equation}
\label{eq::BH count for c,b}
    K(\mathbf{c},\mathbf{b})=\max\{k\in[m]:1+\sum_{\ell=1}^k(c_{\ell}+b_\ell)\geq k\}.
\end{equation}

We verify that $K(\mathbf c,\mathbf b)=K_i=\left|\text{BH}\left(p^{(i\to0)};q\right)\right|.$ Let
$
p^{(i\to0)}_{(1)}
\le\cdots\le
p^{(i\to0)}_{(m)}
$
be the ordered $p$-values after replacing $p_i$ by zero.
By the definition of the BH procedure,
\begin{equation*}
K_i
=
\max\left\{
k\in[m]:
p^{(i\to0)}_{(k)}\le\frac{qk}{m}
\right\}.
\end{equation*}

The set is nonempty because $p^{(i\to0)}_{(1)}=0$.

For each $k\in[m]$, the order-statistic condition is
equivalent to having at least $k$ values at or below the
corresponding threshold:
\[
p^{(i\to0)}_{(k)}\le\frac{qk}{m}
\quad\Longleftrightarrow\quad
\sum_{j=1}^{m}
\mathbf 1\left\{
p_j^{(i\to0)}\le\frac{qk}{m}
\right\}\ge k.
\]
Since $I_1,\ldots,I_k$ are disjoint and their union is
$[0,qk/m]$, we have
\begin{equation}
\label{eq::another definition of Ki}
\begin{aligned}
\sum_{j=1}^{m}
\mathbf 1\left\{
p_j^{(i\to0)}\le\frac{qk}{m}
\right\}
&=
1+
\sum_{j\ne i}
\mathbf 1\left\{p_j\le\frac{qk}{m}\right\}=
1+
\sum_{\ell=1}^{k}
\sum_{j\ne i}\mathbf 1\{p_j\in I_\ell\}=
1+\sum_{\ell=1}^{k}(c_\ell+b_\ell).
\end{aligned}
\end{equation}
Here the initial $1$ accounts for the null $p$-value
replaced by zero, while $c_\ell$ and $b_\ell$ count
the remaining null and nonnull values in $I_\ell$,
respectively. Consequently,
$
K_i
=
\max\left\{
k\in[m]:
1+\sum_{\ell=1}^{k}(c_\ell+b_\ell)\ge k
\right\}=K(\mathbf c,\mathbf b).
$
This identity holds for every realization of the
$p$-values and does not require a distributional assumption.

Let $\mathbf C$ and $\mathbf B$ be the random counts corresponding to $\mathbf c$ and $\mathbf b$. Given $\D$, the $m_0-1$ remaining nulls are independent of $\mathbf B$ and have common interval probabilities $X_\ell-X_{\ell-1}$. Thus
\begin{equation}
\label{eq::Multinomial of count}
\mathcal L(\mathbf C\mid\D,\mathbf B)=\mathcal L(\mathbf C\mid\mathbf X,\mathbf B)
=\operatorname{Multinomial}(m_0-1;X_1-X_0,\ldots,X_{m+1}-X_m).
\end{equation}

Indeed the conditional probabilities given $(\D,\mathbf B)$ depend only on $\mathbf X$, so the tower property gives the same probabilities given $(\mathbf X,\mathbf B)$. For $\mathbf c\in\mathbb Z_{\ge0}^{m+1}$ with $\sum_\ell c_\ell=m_0-1$, the probability at $\mathbf x$ is

$$P_{\mathbf x}(\mathbf c)=\frac{(m_0-1)!}{\prod_{\ell=1}^{m+1}c_\ell!}
\prod_{\ell=1}^{m+1}(x_\ell-x_{\ell-1})^{c_\ell}.$$

By \eqref{eq::BH count for c,b}, $K_i=K(\mathbf C,\mathbf B)$.

Consequently, for each admissible $\mathbf b$,
\begin{equation}
\label{eq::hkxb}
\begin{aligned}
h_k(\mathbf x,\mathbf b)&=\sum_{\mathbf c}\mathbbm{1}\{K(\mathbf c,\mathbf b)=k\}P_{\mathbf x}(\mathbf c)\\
    &=\sum_{\substack{\mathbf{c}\in\mathbb{Z}_{\ge 0}^{m+1}\\ \sum_{\ell} c_{\ell}=m_0-1\\ K(\mathbf{c},\mathbf{b})=k}}
    \frac{(m_0-1)!}{\prod_{\ell=1}^{m+1} c_{\ell}!}
    \prod_{\ell=1}^{m+1} \left(x_{\ell}-x_{\ell-1}\right)^{c_{\ell}}.
\end{aligned}
\end{equation}

We use $0^0=1$. When $m_0=1$, the only count vector is
$\mathbf c=\mathbf0$, so the same formula applies.
For every fixed $\mathbf b$, the preceding formulas define
polynomials on $\Delta_m$ with
$\deg_{\mathbf x}h_k(\mathbf x,\mathbf b)\le m_0-1,\deg_{\mathbf x}\Phi_{\mathbf b}(\mathbf x)\le m_0.$
Since there are finitely many admissible $\mathbf b$,
\[
\left|\Phi(\mathbf x')-\Phi(\mathbf x)\right|
\le
\max_{\mathbf b}
\left|\Phi_{\mathbf b}(\mathbf x')
      -\Phi_{\mathbf b}(\mathbf x)\right|
\longrightarrow0
\qquad(\mathbf x'\to\mathbf x).
\]
Thus $\Phi$ is continuous on $\Delta_m$. 

Now we give a proof of \Cref{thm::Sharp bound for general m m0}. For any model satisfying \Cref{assump::conditionally independent}, set
\[
\mathbf X=
\bigl(G_{\mathcal D}(q/m),\ldots,G_{\mathcal D}(q)\bigr),
\qquad
B_\ell=\sum_{j\notin\mathcal H_0}\mathbf1\{p_j\in I_\ell\},
\quad
\mathbf B=(B_1,\ldots,B_{m+1}).
\]
Then,
$\mathbf X\in\Delta_m,\mathbb E[X_k]=\mathbb E[G_{\mathcal D}(qk/m)]=\frac{qk}{m}, k=1,\ldots,m.$
From the proof of \Cref{prop::decomposition of FDR}, conditional independence gives
\begin{equation}
\label{def::PhiB}
    \mathbb E\left[
\frac{|\mathcal R\cap\mathcal H_0|}{|\mathcal R|\vee1}
\,\middle|\,
\mathcal D,\mathbf B
\right]=m_0\sum_{k=1}^{m}\frac{G_{\D}(qk/m)}{k}\pr(K_i=k|\D,\mathbf B)
=\Phi_{\mathbf B}(\mathbf X).
\end{equation}

Taking conditional expectations once more,
\[
\begin{aligned}
\mathbb E\left[
\frac{|\mathcal R\cap\mathcal H_0|}{|\mathcal R|\vee1}
\,\middle|\,\mathcal D\right]
=
\sum_{\mathbf b}
\mathbb P(\mathbf B=\mathbf b\mid\mathcal D)
\Phi_{\mathbf b}(\mathbf X)\le
\Phi(\mathbf X)
\sum_{\mathbf b}\mathbb P(\mathbf B=\mathbf b\mid\mathcal D)
=\Phi(\mathbf X).
\end{aligned}
\]
Consequently,
\[
\operatorname{FDR}\le\mathbb E[\Phi(\mathbf X)].
\]

To reduce this optimization to finitely many states, consider the compact graph $\{(\mathbf x,\Phi(\mathbf x)):\mathbf x\in\Delta_m\}\subset\mathbb{R}^{m+1}$
\[
\mathcal C
=\operatorname{conv}
\{(\mathbf x,\Phi(\mathbf x)):\mathbf x\in\Delta_m\},
C(\mathbf x)=\max\{y:(\mathbf x,y)\in\mathcal C\}.
\]
Since $\Delta_m$ is compact and $\Phi$ continuous, the graph is compact. Its convex hull $\mathcal C$ is therefore
compact.
Since $\mathcal C$ is closed and convex,
\[
(\mathbf X,\Phi(\mathbf X))\in\mathcal C\quad\text{a.s.}
\quad\Longrightarrow\quad
\left(\frac qm,\ldots,q,\mathbb E[\Phi(\mathbf X)]\right)
=\mathbb E[(\mathbf X,\Phi(\mathbf X))]\in\mathcal C.
\]
It follows that
\[
\mathbb E[\Phi(\mathbf X)]\le C(\frac{q}{m},\ldots,q).
\]
We consider the point $(\frac{q}{m},\cdots,q,C(\frac{q}{m},\cdots,q))\in \mathcal{C}$. By Carath\'{e}odory's theorem \citet[Proposition 1.2.1(b)]{bertsekas2009convex}, there $\exists L\le m+2$, $\{(\mathbf x^{(s)},\lambda_s):s\in[L],\lambda_s>0,\mathbf x^{(s)}:=(x_1^{(s)},\cdots,x_{m}^{(s)})\in\Delta_m\},$ such that
\[
\begin{gathered}
\sum_{s=1}^{L}\lambda_s=1,\,\,
\sum_{s=1}^{L}\lambda_s x_k^{(s)}=\frac{qk}{m}
(k=1,\ldots,m),\,\,C(\frac{q}{m},\ldots,q)
=\sum_{s=1}^{L}\lambda_s\Phi(\mathbf x^{(s)}).
\end{gathered}
\]

If $L=m+2$, consider the $m+1$ homogeneous equations
\[
\sum_{s=1}^{m+2}\eta_s=0,
\qquad
\sum_{s=1}^{m+2}\eta_s\mathbf x^{(s)}=\mathbf0
\]
in $m+2$ unknowns. They admit a nonzero solution $\boldsymbol\eta$.
For
$
|t|<\min_{s:\eta_s\ne0}\frac{\lambda_s}{|\eta_s|},
$
the perturbed weights satisfy
\[
\lambda_s+t\eta_s>0,
\qquad
\sum_s(\lambda_s+t\eta_s)=1,
\qquad
\sum_s(\lambda_s+t\eta_s)x_k^{(s)}=\frac{qk}{m}.
\]
So that $(\frac{q}{m},\cdots,q,\sum^{m+2}_{s=1}(\lambda_s+t\eta_s)\Phi(\mathbf{x}^{(s)}))\in \mathcal{C}$. By maximality of $C(q/m,\ldots,q)$,
\[
\begin{aligned}
C(q/m,\ldots,q)
&\ge\sum_s(\lambda_s+t\eta_s)\Phi(\mathbf x^{(s)})=C(q/m,\ldots,q)
  +t\sum_s\eta_s\Phi(\mathbf x^{(s)}).
\end{aligned}
\]
This holds for both signs of $t$, so
\begin{equation}
\label{eq::zero partten}
    \sum_s\eta_s\Phi(\mathbf x^{(s)})=0.
\end{equation}

Since $\boldsymbol\eta\ne\mathbf0$ and $\sum_s\eta_s=0$,
there is at least one negative $\eta_s$, so that
$
t_*=
\min_{s:\eta_s<0}\frac{\lambda_s}{-\eta_s}>0.
$
Then $\lambda_s+t_*\eta_s\ge0$ for all $s$. Choose $s_*\in\arg\min_{s:\eta_s<0}\lambda_s/(-\eta_s)$. Thus
\begin{equation}
\label{eq::zero weight}\lambda_{s_*}+t_*\eta_{s_*}=\min_s(\lambda_s+t_*\eta_s)=0.
\end{equation}  Also, $\sum_s(\lambda_s+t_*\eta_s)=1,\sum_s(\lambda_s+t_*\eta_s)x_k^{(s)}=\frac{qk}{m},$ combine with \eqref{eq::zero partten},
\begin{equation}
\label{eq::form max value C}\sum_s(\lambda_s+t_*\eta_s)\Phi(\mathbf x^{(s)})
=C(q/m,\ldots,q).
\end{equation}
At least one weight vanishes. Let
\[
\{j_1<\cdots<j_R\}
=\{s\in[m+2]:\lambda_s+t_*\eta_s>0\}.
\]
The preceding identities give $1\le R\le m+1$.
Discard the zero-weight terms and relabel the remaining pairs
\begin{equation}
\label{eq::feasible solution}
\bigl(\lambda_{j_a}+t_*\eta_{j_a},
      \mathbf x^{(j_a)}\bigr), a=1,\cdots,R \to (\lambda_s,\mathbf x^{(s)}),s=1,\cdots,R.
\end{equation}
If $L\le m+1$ take $R=L$ and keep the original weights. In either case, adding zero weights if necessary gives a feasible solution of \eqref{eq::Sharp bound}. Hence $C(q/m,\ldots,q)
\le B_{m,m_0}(q)$. On the other hand, every
feasible solution $(\lambda'_s,\mathbf x'^{(s)})_{s=1}^{m+1}$ gives a point
$(q/m,\ldots,q,\sum_{s=1}^{m+1}\lambda'_s\Phi(\mathbf x'^{(s)}))\in\mathcal C$.
Hence $ B_{m,m_0}(q)\le C(q/m,\ldots,q).$
Consequently
\[
\operatorname{FDR}
\le\mathbb E[\Phi(\mathbf X)]
\le C(q/m,\ldots,q)
=B_{m,m_0}(q).
\]

For attainment, we construct a model with $R$ conditioning
states and feasible solution $\{(\lambda_s,\mathbf x^{(s)}),s=1,\ldots,R\}$ obtained above. Let $S$ index these states, with
\[
\mathbb P(S=s)=\lambda_s,\qquad s=1,\ldots,R.
\]
Set $Z=S$ and $\mathcal D=\sigma(S)$. This construction concerns the full class in \Cref{assump::conditionally independent}.
Given $S=s$, draw the null $p$-values independently with
common density, also $x^{s}_{0}=0,s\in[R]$,
\begin{equation}
\label{eq::density construction}
    f_s(t)
=\sum_{\ell=1}^{m}
\frac{m(x_\ell^{(s)}-x_{\ell-1}^{(s)})}{q}
\mathbf1\{t\in I_\ell\}
+\frac{1-x_m^{(s)}}{1-q}
\mathbf1\{t\in I_{m+1}\}.
\end{equation}

Indeed, $f_s\ge0$ and
\[
\begin{aligned}
\int_0^1 f_s(t)\,dt
&=\sum_{\ell=1}^{m}
  (x_\ell^{(s)}-x_{\ell-1}^{(s)})+1-x_m^{(s)}=1,\\
\int_0^{qk/m}f_s(t)\,dt
&=\sum_{\ell=1}^{k}
  (x_\ell^{(s)}-x_{\ell-1}^{(s)})=x_k^{(s)}.
\end{aligned}
\]
The construction of the feasible solution give
\[
\sum_s\lambda_s(x_\ell^{(s)}-x_{\ell-1}^{(s)})
=\frac{q\ell}{m}-\frac{q(\ell-1)}m=\frac qm,
\qquad
\sum_s\lambda_s(1-x_m^{(s)})=1-q.
\]
Thus, for almost every $t\in[0,1]$,
\[
\sum_s\lambda_s f_s(t)
=\sum_{\ell=1}^{m}\mathbf1\{t\in I_\ell\}
 +\mathbf1\{t\in I_{m+1}\}=1,
\]
and, for every $i\in\mathcal H_0$ and $t\in[0,1]$,
$\mathbb P(p_i\le t)
=\sum_s\lambda_s\int_0^t f_s(u)\,du=t.$

For each state $s$, choose
\[
\mathbf b^{(s)}\in
\arg\max_{\mathbf b}\Phi_{\mathbf b}(\mathbf x^{(s)}).
\]
Fix $b_\ell^{(s)}$ nonnull values at $\ell q/m$ for
$\ell\le m$, and $b_{m+1}^{(s)}$ nonnull values at one.
All $p$-values are then independent given $S$, and the nulls
have the same conditional density $f_s$.
The constructed model satisfies \Cref{assump::conditionally independent}, with
\[
\mathbb E\left[
\frac{|\mathcal R\cap\mathcal H_0|}{|\mathcal R|\vee1}
\,\middle|\,S=s\right]
=\Phi_{\mathbf b^{(s)}}(\mathbf x^{(s)})
=\Phi(\mathbf x^{(s)}).
\]
By the optimality of the chosen mixture,
\[
\operatorname{FDR}
=\sum_{s=1}^{R}\lambda_s\Phi(\mathbf x^{(s)})
=B_{m,m_0}(q).
\]

Finally, we prove the dual equality. Convexity of
$\mathcal C$ implies that, for $\mathbf x,\mathbf y\in\Delta_m$
and $\theta\in[0,1]$,
\[
\bigl(\theta\mathbf x+(1-\theta)\mathbf y,
      \theta C(\mathbf x)+(1-\theta)C(\mathbf y)\bigr)
\in\mathcal C,
\]
therefore,
\[
C\bigl(\theta\mathbf x+(1-\theta)\mathbf y\bigr)
\ge\theta C(\mathbf x)+(1-\theta)C(\mathbf y).
\]
As $\Phi\le C$ and every concave majorant of $\Phi$ dominates every mixture at its barycenter, $C$ is the least concave majorant of $\Phi$.
Since $C$ is finite and concave on $\Delta_m$, apply the supporting-hyperplane theorem
\cite[Proposition~5.4.1]{bertsekas2009convex}
to $-C$, extended by $+\infty$ outside $\Delta_m$. $\operatorname{int}(\Delta_m)=\{\mathbf{x}:0<x_1<\cdots<x_m<1\}.$
As $(q/m,\ldots,q)\in\operatorname{int}(\Delta_m)$,
there exist $a_1,\ldots,a_m\in\mathbb R$ such that
\[
C(\mathbf x)
\le C(q/m,\ldots,q)
+\sum_{k=1}^{m}a_k\left(x_k-\frac{qk}{m}\right),
\qquad \mathbf x\in\Delta_m.
\]
Set
$
a_0=C(q/m,\ldots,q)
-\sum_{k=1}^{m}a_k\frac{qk}{m}.
$
Then
\begin{equation}
\label{eq::hyperplane}
    C(\mathbf x)\le a_0+\sum_{k=1}^{m}a_kx_k,
\qquad \mathbf x\in\Delta_m,
\end{equation}

with equality at $\mathbf x=(q/m,\ldots,q)$.

For any $\mathbf x\in\Delta_m$ and $0<t<1$, put
\[
\mathbf x_t=(1-t)(q/m,\ldots,q)+t\mathbf x
\in\operatorname{int}(\Delta_m).
\]
Concavity and \eqref{eq::hyperplane} give
\[
\begin{aligned}
(1-t)C(q/m,\ldots,q)+tC(\mathbf x)
&\le C(\mathbf x_t)\le(1-t)C(q/m,\ldots,q)
  +t\left(a_0+\sum_{k=1}^{m}a_kx_k\right).
\end{aligned}
\]
Cancelling the common term and dividing by $t$ yields
\[
\Phi_{\mathbf b}(\mathbf x)
\le\Phi(\mathbf x)
\le C(\mathbf x)
\le a_0+\sum_{k=1}^{m}a_kx_k,
\qquad \mathbf x\in\Delta_m.
\]
These coefficients are dual feasible and satisfy
\[
a_0+\sum_{k=1}^{m}a_k\frac{qk}{m}
=C(q/m,\ldots,q)=B_{m,m_0}(q).
\]
Conversely, any dual-feasible coefficients $(\tilde{a}_0,\cdots,\tilde{a}_m)$ satisfy, for the
attaining mixture constructed above,
\[
\begin{aligned}
\tilde{a}_0+\sum_{k=1}^{m}\tilde{a}_k\frac{qk}{m}
&=\sum_s\lambda_s
  \left(\tilde{a}_0+\sum_{k=1}^{m}\tilde{a}_kx_k^{(s)}\right)\\
&\ge\sum_s\lambda_s\Phi(\mathbf x^{(s)})
=B_{m,m_0}(q).
\end{aligned}
\]
This proves the dual equality and the attainment of its minimum.
\qed
\subsection{Proof of \texorpdfstring{\Cref{prop:BNmm0}}{Theorem \ref*{prop:BNmm0}}}

\begin{proof}

The following lemma realizes vectors of conditional probabilities with the prescribed means.

\begin{lemma}
\label{lemma::xtoCDF}
For every $\mathbf{x}\in \Delta_m$, there is a CDF $G_{\mathbf{x}}$ on $[0,1]$ whose density is constant on each $I_1,\cdots, I_{m+1}$ and such that 
$$G_{\mathbf{x}}(qk/m)=x_k,\,\,\,\,k=1\cdots,m.$$

Conversely, the vector of these threshold values belongs to $\Delta_m$ for every CDF on $[0,1]$.

Let $\mathbf{X}=(X_1,\cdots,X_m)$ have any prescribed distribution satisfying 
$\mathbf{X}\in \Delta_m \,a.s.\,\, \E[X_k]=\frac{qk}{m},k=1,\cdots,m.$ On an extension of its probability space, one can retain this same $\mathbf{X}$ and construct null p-values with a version of their conditional CDF satisfying 
$$\D_{\mathbf{X}}=\sigma(\mathbf{X}),G_{\D_{\mathbf X}}=G_{\mathbf{X}},(G_{\D_{\mathbf X}}(q/m),\cdots,G_{\D_{\mathbf X}}(q))=\mathbf{X},a.s.$$

Together with any non-null p-values chosen as measurable function of $\mathbf{X}$ taking value in $[0,1]$, these p-values satisfy \Cref{assump::conditionally independent}.
\end{lemma}

Let $\{\lambda_{\mathbf y}:\mathbf y\in\Delta_{m,N}\}$ be any
feasible weights in \eqref{eq::BNmm0}, and define a random vector $\mathbf X$ by
$\mathbb P(\mathbf X=\mathbf y)=\lambda_{\mathbf y}, \mathbf y\in\Delta_{m,N}.$ Then $\mathbf X\in\Delta_{m,N}\subseteq\Delta_m$ almost surely,
and the constraints in \eqref{eq::BNmm0} give
\[
\mathbb E[X_k]
=
\sum_{\mathbf y\in\Delta_{m,N}}\lambda_{\mathbf y}y_k
=
\frac{qk}{m},
\qquad k=1,\ldots,m.
\]
By Lemma~\ref{lemma::xtoCDF}, this $\mathbf X$ can be realized as
the conditional null CDF vector under \Cref{assump::conditionally independent}.
The proof of \Cref{thm::Sharp bound for general m m0} therefore yields
\[
\sum_{\mathbf y\in\Delta_{m,N}}\lambda_{\mathbf y}\Phi(\mathbf y)
=
\mathbb E[\Phi(\mathbf X)]
\le B_{m,m_0}(q).
\]
Taking the maximum over the feasible weights in \eqref{eq::BNmm0} proves
$$B_{m,m_0}^{(N)}(q)\le B_{m,m_0}(q).$$

We next bound the change in $\Phi$ when the null interval probabilities $\{x_\ell-x_{\ell-1}\}^{m+1}_{\ell=1}$
change. Fix $\mathbf x,\mathbf x'\in\Delta_m$ and write
$z_\ell=x_\ell-x_{\ell-1},z'_\ell=x'_\ell-x'_{\ell-1},\sum_{\ell=1}^{m+1}z_\ell
=\sum_{\ell=1}^{m+1}z'_\ell=1.
$ Fix the nonnull interval counts $\mathbf b$. For
$\boldsymbol\ell=(\ell_1,\ldots,\ell_{m_0})
\in\{1,\ldots,m+1\}^{m_0}$, let
$\operatorname{FDP}(\boldsymbol\ell,\mathbf b)$ be the FDP when the
$i$th null p-value belongs to $I_{\ell_i}$. The BH rejection count and
the number of rejected nulls are determined by these interval indices
and $\mathbf b$. Thus, from \eqref{def::PhiB}
\[
0\le \operatorname{FDP}(\boldsymbol\ell,\mathbf b)\le1,
\qquad
\Phi_{\mathbf b}(\mathbf x)
=\sum_{\boldsymbol\ell}
  \operatorname{FDP}(\boldsymbol\ell,\mathbf b)
  \prod_{i=1}^{m_0}z_{\ell_i},
\]
where the labels are independent with probabilities $z_1,\ldots,z_{m+1}$.
The telescoping identity
\[
\prod_{i=1}^{m_0}z_{\ell_i}
-\prod_{i=1}^{m_0}z'_{\ell_i}
=
\sum_{i=1}^{m_0}
(z_{\ell_i}-z'_{\ell_i})
\prod_{j<i}z'_{\ell_j}
\prod_{j>i}z_{\ell_j}
\]
implies
\[
\begin{aligned}
\sum_{\boldsymbol\ell}
\left|\prod_{i=1}^{m_0}z_{\ell_i}
      -\prod_{i=1}^{m_0}z'_{\ell_i}\right|
&\le
\sum_{i=1}^{m_0}\sum_{\boldsymbol\ell}
|z_{\ell_i}-z'_{\ell_i}|
\prod_{j<i}z'_{\ell_j}
\prod_{j>i}z_{\ell_j}=\sum_{i=1}^{m_0}\sum_{\ell_1=1}^{m+1}\cdots\sum_{\ell_{m_0}=1}^{m+1}|z_{\ell_i}-z'_{\ell_i}|
\prod_{j<i}z'_{\ell_j}
\prod_{j>i}z_{\ell_j}\\
&=\sum_{i=1}^{m_0}(\sum_{\ell_i=1}^{m+1}|z_{\ell_i}-z'_{\ell_i}|)\prod_{j<i}(\sum_{\ell_j=1}^{m+1}z'_{\ell_j})\prod_{j>i}(\sum_{\ell_j=1}^{m+1}z_{\ell_j})\overset{(a)}{=}\sum_{i=1}^{m_0}(\sum_{\ell_i=1}^{m+1}|z_{\ell_i}-z'_{\ell_i}|)\prod_{j<i}1\prod_{j>i}1
\\&=
\sum_{i=1}^{m_0}\sum_{\ell=1}^{m+1}|z_\ell-z'_\ell|
=
m_0\sum_{\ell=1}^{m+1}|z_\ell-z'_\ell|,
\end{aligned}
\]
where equation (a) uses $\sum_\ell z_\ell=\sum_\ell z'_\ell=1$.
Also,
\[
\sum_{\boldsymbol\ell}
\left(\prod_{i=1}^{m_0}z_{\ell_i}
      -\prod_{i=1}^{m_0}z'_{\ell_i}\right)=1-1=0.
\]
Subtracting $1/2$ from the FDP inside the sum therefore gives
\[
\begin{aligned}
|\Phi_{\mathbf b}(\mathbf x)-\Phi_{\mathbf b}(\mathbf x')|&=\left|
\sum_{\boldsymbol\ell}
\operatorname{FDP}(\boldsymbol\ell,\mathbf b)
\left(\prod_{i=1}^{m_0}z_{\ell_i}
      -\prod_{i=1}^{m_0}z'_{\ell_i}\right)
\right|
\\ &=
\left|
\sum_{\boldsymbol\ell}
\left(\operatorname{FDP}(\boldsymbol\ell,\mathbf b)-\frac12\right)
\left(\prod_{i=1}^{m_0}z_{\ell_i}
      -\prod_{i=1}^{m_0}z'_{\ell_i}\right)
\right|\\
&\le
\frac12\sum_{\boldsymbol\ell}
\left|\prod_{i=1}^{m_0}z_{\ell_i}
      -\prod_{i=1}^{m_0}z'_{\ell_i}\right|\le \frac{m_0}{2}\sum_{\ell=1}^{m+1}|z_\ell-z'_\ell|
\end{aligned}
\]
Since $\Phi(\mathbf x)=\max_{\mathbf b}\Phi_{\mathbf b}(\mathbf x)$,
\begin{equation}
\label{eq::bound for x xpim}
    |\Phi(\mathbf x)-\Phi(\mathbf x')|
\le
\max_{\mathbf b}
|\Phi_{\mathbf b}(\mathbf x)-\Phi_{\mathbf b}(\mathbf x')|
\le \frac{m_0}{2}\sum_{\ell=1}^{m+1}|z_\ell-z'_\ell|.
\end{equation}

For a fixed $\mathbf x\in\Delta_m$, take $U\sim\operatorname{Unif}[0,1)$
and use the same $U$ in all coordinates:
\[
x'_k=\frac{\lfloor Nx_k+U\rfloor}{N},
\qquad k=0,\ldots,m+1.
\]
Then $x'_0=0,x'_{m+1}=1,x'_k\le x'_{k+1}, Nx'_k\in\mathbb Z,$ so $\mathbf x'=(x'_1,\ldots,x'_m)\in\Delta_{m,N}$.
For every real value $a$,
$
\lfloor a+U\rfloor
=
\lfloor a\rfloor+
\mathbf 1\{U\ge 1-(a-\lfloor a\rfloor)\},
\mathbb E[\lfloor a+U\rfloor]
=
\lfloor a\rfloor+(a-\lfloor a\rfloor)=a.
$ It follows that
\[
\mathbb E[x'_k]=x_k,
\qquad
\mathbb E[z'_\ell]
=\mathbb E[x'_\ell-x'_{\ell-1}]
=z_\ell.
\]

To compute the rounding error, put
$\theta_\ell=Nz_\ell-\lfloor Nz_\ell\rfloor\in[0,1)$.
Since
\[
\lfloor a+b\rfloor-\lfloor a\rfloor
=\lfloor b+a-\lfloor a\rfloor\rfloor
\in\{\lfloor b\rfloor,\lfloor b\rfloor+1\},
\]
we have
\[
Nz'_\ell=\lfloor Nx_{\ell}+U\rfloor-\lfloor Nx_{\ell-1}+U\rfloor
=\lfloor Nx_{\ell-1}+U+Nz_\ell\rfloor
 -\lfloor Nx_{\ell-1}+U\rfloor
\in\{\lfloor Nz_\ell\rfloor,\lfloor Nz_\ell\rfloor+1\}.
\]
Together with $\mathbb E[Nz'_\ell]=Nz_\ell$, this gives
\[
\mathbb P\{Nz'_\ell=\lfloor Nz_\ell\rfloor\}=1-\theta_\ell,
\qquad
\mathbb P\{Nz'_\ell=\lfloor Nz_\ell\rfloor+1\}=\theta_\ell.
\]
Hence
\[
\begin{aligned}
\mathbb E|z'_\ell-z_\ell|
&=(1-\theta_\ell)\frac{\theta_\ell}{N}
  +\theta_\ell\frac{1-\theta_\ell}{N}=\frac{2\theta_\ell(1-\theta_\ell)}{N}
\le\frac1{2N},
\end{aligned}
\]
where the last inequality uses $\theta_\ell(1-\theta_\ell)\le1/4$.
The bound in \eqref{eq::bound for x xpim} therefore yields
\[
\begin{aligned}
\mathbb E[\Phi(\mathbf x')]
\ge \Phi(\mathbf x)
  -\frac{m_0}{2}\sum_{\ell=1}^{m+1}
   \mathbb E|z'_\ell-z_\ell|\ge \Phi(\mathbf x)-\frac{m_0(m+1)}{4N}.
\end{aligned}
\]

Let $\{(\lambda_s,\mathbf x^{(s)})\}_{s=1}^{m+1}$ attain \Cref{eq::Sharp bound}.
Round each $\mathbf x^{(s)}$ as above, and define
$
\lambda'_{\mathbf y}
=
\sum_{s=1}^{m+1}\lambda_s
\mathbb P\{\mathbf x'^{(s)}=\mathbf y\},
\,\, \mathbf y\in\Delta_{m,N},
$
the probability here only for the uniform random variable $U$. These weights are nonnegative and satisfy
\[
\begin{aligned}
\sum_{\mathbf y\in\Delta_{m,N}}\lambda'_{\mathbf y}
&=\sum_{s=1}^{m+1}\lambda_s=1,\\
\sum_{\mathbf y\in\Delta_{m,N}}\lambda'_{\mathbf y}y_k
&=\sum_{\mathbf y\in\Delta_{m,N}}(\sum_{s=1}^{m+1}\lambda_s
\mathbb P\{\mathbf x'^{(s)}=\mathbf y\})y_k=\sum_{s=1}^{m+1}\lambda_s(\sum_{\mathbf{y}\in \Delta_{m,N}}y_k \pr\{\mathbf x'^{(s)}=\mathbf y\})\\&=\sum_{s=1}^{m+1}\lambda_s
  \mathbb E[x'^{(s)}_k]
 =\sum_{s=1}^{m+1}\lambda_s x_k^{(s)}
 =\frac{qk}{m},
 \qquad 1\le k\le m.
\end{aligned}
\]
Thus they are feasible in \Cref{eq::BNmm0}, and
\[
\begin{aligned}
B_{m,m_0}^{(N)}(q)
&\ge
\sum_{\mathbf y\in\Delta_{m,N}}\lambda'_{\mathbf y}\Phi(\mathbf y)=\sum_{s=1}^{m+1}\lambda_s(\sum_{\mathbf{y}\in \Delta_{m,N}}\Phi(\mathbf{y}) \pr\{\mathbf x'^{(s)}=\mathbf y\})=
\sum_{s=1}^{m+1}\lambda_s
\mathbb E[\Phi(\mathbf x'^{(s)})]\\
&\ge
\sum_{s=1}^{m+1}\lambda_s\Phi(\mathbf x^{(s)})
-\frac{m_0(m+1)}{4N}\\
&=
B_{m,m_0}(q)-\frac{m_0(m+1)}{4N}.
\end{aligned}
\]
Combining this with the first inequality proves
\[
0\le B_{m,m_0}(q)-B_{m,m_0}^{(N)}(q)
\le\frac{m_0(m+1)}{4N}.
\]
For the second bound, fix $\mathbf x$ and a maximizing $\mathbf b$.
Write $P_{\mathbf b}(\mathbf z)=\Phi_{\mathbf b}(\mathbf x)$ in terms of
the cell probabilities $z_\ell=x_\ell-x_{\ell-1}$. We use a different
mean-preserving rounding. If $N\mathbf z$ is not integral, at least two
coordinates, say $i,j$, are fractional since their sum over all cells is
$N$. Move along $e_i-e_j$ in either direction until one scaled coordinate
first becomes integral. Choose between the two endpoints with probabilities
that give the signed step $\delta$ conditional mean zero. Leave integral
coordinates fixed. After at most $m$ steps the final vector $\mathbf z'$
has mean $\mathbf z$, and each $Nz'_\ell$ is either $\lfloor Nz_\ell\rfloor$
or $\lceil Nz_\ell\rceil$. Thus $\E(z'_\ell-z_\ell)^2\le 1/(4N^2)$.

At a current vector $\mathbf w$ let $g(t)=P_{\mathbf b}(\mathbf w+t(e_i-e_j))$.
For $m_0\ge2$, differentiating the product of the $m_0$ cell probabilities
twice gives $g''(t)=m_0(m_0-1)\E[f_{ii}-f_{ij}-f_{ji}+f_{jj}]$, where
$f_{ab}$ is the FDP with two labels fixed at $a,b$ and the remaining
labels drawn independently at the argument of $g$. Since $0\le f_{ab}\le1$,
$|g''|\le2m_0(m_0-1)$, also valid for $m_0=1$ by linearity. Taylor's
formula and the zero conditional means bound the expected loss by
\[
 m_0(m_0-1)\E\sum_{\rm steps}\delta^2
 =\tfrac12m_0(m_0-1)\E\|\mathbf z'-\mathbf z\|_2^2
 \le\frac{m_0(m_0-1)(m+1)}{8N^2},
\]
since distinct increments are orthogonal in expectation.

For the relative bound, draw $N\ge m_0$ independent labels with law
$\mathbf z$ and use their empirical proportions $\widehat{\mathbf z}$.
Resampling $m_0$ times with replacement gives conditional expected FDP
$P_{\mathbf b}(\widehat{\mathbf z})$. The sampled indices are distinct
with probability $\rho_{N,m_0}$. Given distinct indices, averaging over
the original labels gives $P_{\mathbf b}(\mathbf z)$, and otherwise the
FDP is nonnegative. Hence $\E P_{\mathbf b}(\widehat{\mathbf z})\ge
\rho_{N,m_0}P_{\mathbf b}(\mathbf z)$. Both roundings preserve the mean
of the cumulative probabilities. Applying each to the maximizing mixture
as above and reoptimizing $\mathbf b$ at each grid point proves the bounds.

Finally, the feasible weights in \Cref{eq::BNmm0} form a nonempty closed subset of
the finite-dimensional probability simplex, and the objective is
continuous. Let $\{\lambda_{\mathbf x}\}_{\mathbf x\in\Delta_{m,N}}$
attain its maximum. To realize this value, take
$\mathbb P(S=\mathbf x)=\lambda_{\mathbf x}$ and
$\mathcal D=\sigma(S)$. Given $S=\mathbf x$, draw the null p-values
independently with the density in \eqref{eq::density construction}, namely
\[
f_{\mathbf x}(t)
=
\sum_{\ell=1}^{m}
\frac{m(x_\ell-x_{\ell-1})}{q}\,
\mathbf 1\{t\in I_\ell\}
+
\frac{1-x_m}{1-q}\,
\mathbf 1\{t\in I_{m+1}\}.
\]
Choose a nonnull count vector $\mathbf b$ attaining $\Phi(\mathbf x)$,
and place its p-values at $\ell q/m$ in interval $I_\ell$ for
$\ell\le m$, and at $1$ in $I_{m+1}$.
The mean constraints imply
\[
\sum_{\mathbf x\in\Delta_{m,N}}
\lambda_{\mathbf x}(x_\ell-x_{\ell-1})=\frac qm
\quad (1\le\ell\le m),
\qquad
\sum_{\mathbf x\in\Delta_{m,N}}
\lambda_{\mathbf x}(1-x_m)=1-q.
\]
Consequently,
\[
\sum_{\mathbf x\in\Delta_{m,N}}
\lambda_{\mathbf x}f_{\mathbf x}(t)=1
\quad\text{for almost every }t\in[0,1].
\]
Each null p-value is therefore exactly uniform marginally.
Given $\mathcal D$, the null p-values are i.i.d.\ and the nonnull
p-values are deterministic, so \Cref{assump::conditionally independent} holds. Moreover,
\[
\operatorname{FDR}
=
\sum_{\mathbf x\in\Delta_{m,N}}\lambda_{\mathbf x}\Phi(\mathbf x)
=
B_{m,m_0}^{(N)}(q).
\]

\textbf{Proof of Lemma \ref{lemma::xtoCDF}}.

For simplicity, we denote $\D_{\mathbf{X}}=\D$ through this proof. For any CDF $G$ on $[0,1]$, monotonicity gives
$0 \le G(q/m) \le \cdots \le G(q) \le 1$.
For a fixed $\mathbf x \in \Delta_m$, define
\[
f_{\mathbf x}(t)
=
\sum_{\ell=1}^{m}
\frac{m(x_\ell-x_{\ell-1})}{q}
\mathbf 1\{t\in I_\ell\}
+
\frac{1-x_m}{1-q}
\mathbf 1\{t\in I_{m+1}\},
\qquad
G_{\mathbf x}(t)
=
\int_0^t f_{\mathbf x}(u)\,du.
\]
The density is nonnegative and satisfies
\[
\int_0^1 f_{\mathbf x}(t)\,dt
=
\sum_{\ell=1}^{m}(x_\ell-x_{\ell-1})+1-x_m
=
1,
\qquad
G_{\mathbf x}(qk/m)
=
\sum_{\ell=1}^{k}(x_\ell-x_{\ell-1})
=
x_k.
\]
A density constant on each interval must equal its interval probability
divided by the interval length. The prescribed threshold values fix
these probabilities, proving uniqueness within this class.
The formula also shows that
$\mathbf x\mapsto G_{\mathbf x}(t)$ is continuous for each fixed $t$.

For random $\mathbf X$, take the product of the original
probability space with $(0,1)^{m_0}$ equipped with Lebesgue measure.
Retain
$\mathbf X(\omega,\mathbf u)=\mathbf X(\omega)$
and let the new coordinates $U_i$, $i\in\mathcal H_0$, be independent
uniforms. Thus $\mathbf X$ and its distribution are unchanged, and
the $U_i$ are independent of $\mathbf X$.
Take $Z=\mathbf X$ and $\mathcal D=\sigma(\mathbf X)$.
Define
\[
p_i
=
\inf\{t\in[0,1]:G_{\mathbf X}(t)\ge U_i\},
\qquad i\in\mathcal H_0.
\]
On the null event $\{\mathbf X\notin\Delta_m\}$, set
$G_{\mathbf X}(t)=t$ and $f_{\mathbf X}(t)=1$.
For each null index $i$, the identity
$\{p_i\le t\}=\{U_i\le G_{\mathbf X}(t)\}$
verifies measurability. Independence of the uniforms gives
\[
\mathbb P\bigl(
p_i\le t_i \text{ for all } i\in\mathcal H_0
\mid \mathcal D
\bigr)
=
\prod_{i\in\mathcal H_0}G_{\mathbf X}(t_i),
\qquad t_i\in[0,1].
\]
Thus the null p-values are conditionally i.i.d.\ with common CDF
$G_{\mathcal D}=G_{\mathbf X}$.
The threshold identity follows from the first part.
Any nonnull p-values measurable in $\mathbf X$ are deterministic
given $\mathcal D$, so all p-values are conditionally independent.

Set $X_0=0$. The mean constraints imply
$\mathbb E[X_\ell-X_{\ell-1}]=q/m$ for $1\le\ell\le m$
and $\mathbb E[1-X_m]=1-q$.
Therefore
\[
\mathbb E[f_{\mathbf X}(t)]
=
\sum_{\ell=1}^{m}
\frac{m\,\mathbb E[X_\ell-X_{\ell-1}]}{q}
\mathbf 1\{t\in I_\ell\}
+
\frac{\mathbb E[1-X_m]}{1-q}
\mathbf 1\{t\in I_{m+1}\}
=
1
\]
for almost every $t\in[0,1]$.
Nonnegativity permits interchanging expectation and integration,
so for every null index $i$ and every $t\in[0,1]$,
\[
\mathbb P(p_i\le t)
=
\mathbb E[G_{\mathbf X}(t)]
=
\int_0^t \mathbb E[f_{\mathbf X}(u)]\,du
=
t.
\]
Every null p-value is exactly uniform marginally.
This verifies \Cref{assump::conditionally independent} and completes the construction.
\end{proof}

\subsection{Proof of \texorpdfstring{\Cref{Corollary::m01}}{Corollary \ref*{Corollary::m01}}}
Let $i$ be the only null index, and let $\mathcal{R}$ denote the BH rejection set. If $i\in\mathcal{R}$ and $p_i\in I_k$, then $|\mathcal{R}|\geq k$. For $k=1$, this follows from $i\in\mathcal{R}$. For $k\geq 2$, otherwise 
$$p_i\leq \frac{q|\mathcal{R}|}{m}\leq \frac{q(k-1)}{m}<p_i$$ a contradiction. If $p_i>q$, it cannot be rejected because every BH threshold is at most $q$. Consequently,
$$\frac{\mathbbm{1}\{i\in \mathcal{R}\}}{|\mathcal{R}|\vee 1}\leq \sum_{k=1}^m\frac{\mathbbm{1}\{p_i\in I_k\}}{k}.$$

Since $p_i\sim \text{Unif}(0,1)$ marginally,
$$\text{FDR}\leq \sum_{k=1}^m \frac{\pr(p_i\in I_k)}{k}=\frac{q}{m}\sum_{k=1}^m \frac{1}{k}.$$

To attain this value, let $S$ have probabilities 
$$\pr(S=k)=\frac{q}{m}(1\leq k\leq m),\pr(S=m+1)=1-q,$$
and set $\D=\sigma(S)$. Given $S=k\leq m$, let $p_i$ be uniform on $I_k$, set $k-1$ nonnull $p$-values to zero, and set the remaining $m-k$ nonnull $p$-values to one. Given $S=m+1$, let $p_i$ be uniform on $I_{m+1}$ and set all nonnull $p$-values to one. For every $t\in[0,1]$, $$\pr(p_i\leq t)=\sum_{k=1}^{m+1}\pr(S=k)\frac{|I_k\cap[0,t]|}{|I_k|}=\sum_{k=1}^{m+1}|I_k\cap[0,t]|=t,$$
when $|\cdot|$ denotes interval length. Thus, the null marginal is exactly uniform. All nonnull values are deterministic given $S$, so conditional independence holds. On $\{S=k\}$ for $k\leq m$, precisely $k$ hypotheses are rejected, including the only null; On $\{S=m+1\},$ none is rejected. Therefore,
$$\text{FDR}=\sum_{k=1}^m\frac{q}{m}\frac{1}{k}.$$

\subsection{Proof of \texorpdfstring{\Cref{thm::m02}}{Theorem \ref*{thm::m02}}}
\begin{proof}
 We first prove the upper bound in \Cref{eq::exact bound for m02}. For $0\leq v\leq 1$, define 
    $$\beta_1=2-2v+v^2,\,\,\beta_j=\max\{2/j,v^2\}(2\leq j\leq m),\,\,\beta_{m+1}=v^2.$$

    Through construction, these coefficients satisfy $\beta_1\geq \beta_2=1\geq \cdots\geq \beta_{m+1}\geq0.$
    We will show that, for every conditional null CDF vector $\mathbf{x}$ and nonnull configuration $\mathbf{b},$
    \begin{equation}
    \label{eq:upperboundinm02}
        \Phi_{\mathbf{b}}(\mathbf{x})\leq \sum_{j=1}^{m+1}\beta_j(x_j-x_{j-1}).
    \end{equation}
As before, $x_0=0$ and $x_{m+1}=1.$

Fix the nonnull interval counts and write 
$$A(k)=\sum_{j=1}^{k} b_j,\,\,a=\max\{k\in[m]:1+A(k)\geq k\},b=\max\{k\in[m]:2+A(k)\geq k\}.$$

Here $a$ and $b$ are the rejection counts when one or both null $p$-values are replaced by zero, respectively, and the other null value in the first case is replaced by one, which is similar in the proof of \Cref{thm::Sharp bound for general m m0}, \eqref{eq::another definition of Ki}. Since $A(m)\leq m-2$, we have $a\leq m-1$. Since $A$ is non-decreasing,  $$1+A(a)\geq a \Longrightarrow 2+A(a+1)\geq a+1,\,\,1\leq a<b\leq m.$$

Let $u=x_a$ and $w=x_b$, and write $p_{(1)}^0\leq p_{(2)}^0$ for the two ordered null $p$-values. The rejection count cannot exceed $b$: for $k>b$, the number of $p$-values at most $\frac{kq}{m}$ is at most $2+A(k)<k$. If $p_{(2)}^{0}\leq b\frac{q}{m}$, at least $2+A(b)\geq b$ values are at most $\frac{bq}{m}$, so BH makes exactly $b$ rejections and rejects both nulls. If $p_{(2)}^0>b\frac{q}{m}$, at most one null can be rejected. In that case, a rejection of a null is possible exactly when $p_{(1)}^0\leq a\frac{q}{m}$: this condition gives at least $1+A(a)\geq a$ values at or below $a\frac{q}{m}$, whereas $1+A(k)<k$ for every $k>a$. Thus,

$$\begin{aligned}
    \{|\mathcal{R}\cap\mathcal{H}_0|=2\}&=\{p_{(2)}^0\leq b\frac{q}{m}\}, \,\,|\mathcal{R}|=b \text{ on this event.}\\
    \{|\mathcal{R}\cap\mathcal{H}_0|=1\}&=\{p_{(1)}^0\leq a\frac{q}{m},p_{(2)}^0> b\frac{q}{m}\}, \,\,|\mathcal{R}|=a \text{ on this event.}
\end{aligned}$$

From \Cref{def::PhiB}, conditional independence therefore gives
\begin{equation}
\label{eq::phibforuw}
    \Phi_{\mathbf{b}}(\mathbf{x})=\frac{2u(1-w)}{a}+\frac{2w^2}{b}, \,\,0\leq u\leq w\leq 1.
\end{equation}
On the other hand, the ordering of the $\beta_j$ gives 
\begin{equation}
\label{eq:upperbounduw}
    \begin{aligned}
    \sum_{j=1}^{m+1}\beta_j(x_j-x_{j-1})&\geq \beta_a\sum_{j=1}^a(x_j-x_{j-1})+\beta_b\sum_{j=a+1}^b(x_j-x_{j-1})+v^2\sum_{j=b+1}^{m+1}(x_j-x_{j-1})\\
    &=\beta_a u+\beta_b(w-u)+v^2(1-w).
\end{aligned}
\end{equation}

For fixed $w$, the difference between \eqref{eq::phibforuw} and the last expression in \eqref{eq:upperbounduw} is affine in $u$. It suffices to check $u=0$ and $u=w$. If $u=0$, then $\frac{2w^2}{b}\leq \frac{2w}{b}\leq \beta_bw+v^2(1-w).$ If $u=w$ and $a\geq2$, then
$\frac{2w(1-w)}{a}+\frac{2w^2}{b}\leq\frac{2w}{a}\leq \beta_a w+v^2(1-w).$ Finally, if $u=w$ and $a=1$, then $b\geq2$,
$\frac{2w(1-w)}{a}+\frac{2w^2}{b}\leq 2w-w^2, \beta_1w+v^2(1-w)-(2w-w^2)=(w-v)^2\geq0.$

This proves \Cref{eq:upperboundinm02} for every nonnull configuration. Set $X_j=G_{\D}(j\frac{q}{m})$ for $1\leq j\leq m$, $X_0=0$, and $X_{m+1}=1.$ Averaging over the conditional nonnull counts and then $\D$, and using exact uniformity of the null marginals, yields
\begin{equation}
\label{eq::boundforFDRm02}
    \begin{aligned}
    \text{FDR}&\leq \sum_{j=1}^{m+1}\beta_j\E[X_j-X_{j-1}]= \frac{q}{m}\sum_{j=1}^m \beta_j +(1-q)v^2\\
    &=\frac{q}{m}(3-2v+v^2+\sum_{j=3}^m\max\{2/j,v^2\})+(1-q)v^2:=\Psi(v)
\end{aligned}
\end{equation}

Write $\Psi(v)$ for the last expression above. Each $\max\{2/j,v^2\}$ is convex, and the coefficient of the separate $v^2$ term is $1-q+q/m>0$. Thus $\Psi$ is strictly convex. Moreover,
$$\Psi'_{+}(0)=-\frac{2q}{m}<0, \Psi'_{-}(1)=2(1-q)+\frac{2q(m-2)}{m}>0.$$
Its unique minimizer belongs to $(0,1)$.

We next construct a model attaining $\Psi(v)$ at this minimizer. The inequalities $\Psi'_{-}(v)\leq 0\leq \Psi'_{+}(v)$ are equivalent to
$$1-q+\frac{q}{m}\#\{k\in\{3,\cdots,m\}:2/k<v^2\}\leq \frac{(1-v)q}{vm}\leq 1-q+\frac{q}{m}\#\{k\in\{3,\cdots,m\}:2/k\leq v^2\}.$$

Consequently, we can choose numbers $y_3,\cdots,y_m$ satisfying

\begin{equation}
    y_k =
    \begin{cases}
        \frac{q}{m}, & v^2 > 2/k, \\
        0, & v^2 < 2/k, \\
        \text{a number in } [0,\frac{q}{m}], & v^2 = 2/k,
    \end{cases}
    \qquad
    1 - q + \sum_{k=3}^{m} y_k = \frac{\frac{q}{m}(1-v)}{v}.
\end{equation}

Set $y_{m+1}=1-q$. For each $k\in\{3,\cdots,m+1\}$ with $y_k>0$, use a state $(0,k)$ of probability $y_k/(1-v)$. Given this state, draw the two null $p$-values independently from $$v\text{Unif}(I_1)+(1-v)\text{Unif}(I_k),$$

and set all nonnull $p$-values equal to one. A null value in $I_k$ is larger than $2\frac{q}{m}$ and cannot be rejected, whereas every null value in $I_1$ is rejected. Hence the conditional FDR is
$$
\begin{aligned}
\mathbb E[\operatorname{FDP}\mid S=(0,k)]
&=0\cdot(1-v)^2
  +1\cdot2v(1-v)
  +1\cdot v^2\\
&=1-(1-v)^2=2v-v^2=\beta_1v+v^2(1-v). 
\end{aligned}
$$

For $3\le k\le m$ with $y_k>0$ we have $\beta_k=\max\{2/k,v^2\}=v^2$, and $\beta_{m+1}=v^2$ by definition. In state $(0,k)$,
$$x_j-x_{j-1}=\begin{cases}
    v,&j=1\\1-v,&j=k\\0,& \text{other }j,
\end{cases}$$

so that $\sum_{j=1}^{m+1} \beta_j(x_j-x_{j-1})=\beta_1v+\beta_k(1-v)=2v-v^2.$ Thus state $(0,k)$ attains \eqref{eq:upperboundinm02}.

Add a state $(1,2)$ of probability $\frac{q}{m}$ in which the null values are independent and uniform in $I_2$ and all nonnull values are one. Its FDP is 1, which equals to $\beta_2$. For every $3\leq k\leq m$ with $\frac{q}{m}-y_k>0$, add a state $(1,k)$ of probability $\frac{q}{m}-y_k$ in which both null values are independently uniform in $I_k$, exactly $k-2$ nonnull values are 0, and all other nonnull values are 1. BH then makes exactly $k$ rejections, and $FDP=\frac{2}{k}=\beta_k$, the last equality follows from $\frac{q}{m}-y_k>0$.

The state probabilities sum to $$\sum_{k=3}^{m+1}\frac{y_k}{1-v}+\frac{q}{m}+\sum^{m}_{k=3}(\frac{q}{m}-y_k)=\frac{v}{1-v}\sum_{k=3}^{m+1}y_k+(m-1)\frac{q}{m}+(1-q)=m\frac{q}{m}+1-q=1.$$

The mixed states supply the following marginal interval probabilities for each null $p$-value:
$$\begin{aligned}
    \pr(p_i\in I_1)&=\sum_{k=3}^{m+1}\frac{y_k}{1-v}v=\frac{q}{m},\pr(p_i\in I_2)=\frac{q}{m}\\
    \pr(p_i\in I_k)&= y_k+(\frac{q}{m}-y_k)=\frac{q}{m} (3\leq k\leq m),\pr(p_i\in I_{m+1})=1-q.
\end{aligned}$$

Uniform sampling within each interval therefore gives uniform marginals on $[0,1]$. Given the state, the two nulls are i.i.d.\ and the nonnulls are deterministic. Thus \Cref{assump::conditionally independent} holds. Every state attains equality in \eqref{eq:upperboundinm02}, giving
$$\text{FDR}=\frac{q}{m}\sum_{j=1}^m\beta_j+(1-q)v^2=\min_{0\leq t\leq 1}\Psi(t).$$

Together with \eqref{eq::boundforFDRm02}, this proves \eqref{eq::exact bound for m02}, including attainment.

It remains to evaluate the minimum under \Cref{eq::condition for m02}. For $v^2\leq 2/m$, each term in the sum satisfies $\max\{2/k,v^2\}=2/k$. Hence,
$$\begin{aligned}
    \Psi(v)&=\frac{2q}{m}\sum_{k=1}^m\frac{1}{k}-\frac{2q}{m}v+(1-q+\frac{q}{m})v^2\\
    &=\frac{2q}{m}\sum_{k=1}^m\frac{1}{k}-\frac{q^2}{m(m-(m-1)q)}+\frac{m-(m-1)q}{m}(v-\frac{q}{m-(m-1)q})^2.
\end{aligned}$$

The last square vanishes at $v=q/\{m-(m-1)q\}$, and this point satisfies the required condition exactly when 
$$\frac{q}{m-(m-1)q}\leq \sqrt{\frac{2}{m}} \Longleftrightarrow q\leq\frac{m}{m-1+\sqrt{m/2}}.$$

For all $v\in[0,1]$, replacing $\max\{2/k,v^2\}$ by $2/k$ only decreases $\Psi(v)$. Thus the displayed quadratic is a lower bound for $\Psi$ everywhere, and equality holds at the minimizer, which finishes the proof. Finally,
$$\frac{m}{m-1+\sqrt{m/2}}\geq \frac{8}{9}\Longleftrightarrow m+8-4\sqrt{2m}\geq 0\Longleftrightarrow (\sqrt{m}-\sqrt{8})^2\geq 0.$$
\end{proof}

\subsection{Proof of \texorpdfstring{\Cref{thm::exact bound for all null}}{Theorem \ref*{thm::exact bound for all null}}}
\begin{proof}
We first show that an upper bound of the form
$a_0+\sum_{\ell=1}^{m+1}a_\ell u_\ell$ for the conditional
rejection probability need only be checked when the conditional
distribution assigns positive probability to at most one of
$I_1,\ldots,I_m$, in addition to $I_{m+1}$.
We then construct such a bound and a model attaining it.

Fix conditional interval probabilities
$\mathbf u=(u_1,\ldots,u_{m+1})$, where $u_\ell\ge0,\sum_{\ell=1}^{m+1}u_\ell=1.$
Let $S_m(\mathbf u)$ denote the conditional probability that BH
makes at least one rejection, and put $Q_m(\mathbf u)=1-S_m(\mathbf u).$
If $n_\ell$ of the $m$ values lie in $I_\ell$, then
\[
  \begin{aligned}
    \mathcal R=\varnothing
    &\Longleftrightarrow
    p_{(k)}>\frac{qk}{m}
    \text{ for every }k=1,\ldots,m
    \Longleftrightarrow
    \sum_{\ell=1}^k n_\ell\le k-1
   \text{ for every }k=1,\ldots,m.
  \end{aligned}
\]
Conditional on $\mathcal D$, the $m$ nulls fall independently in the intervals with probabilities $\mathbf u$. Thus
\[
 (n_1,\ldots,n_{m+1})\mid\mathcal D
 \sim \operatorname{Multinomial}(m;u_1,\ldots,u_{m+1}).
\]
It follows that
\[
  Q_m(\mathbf u)
  =
  \sum_{\substack{
      n_1+\cdots+n_{m+1}=m\\
      \sum_{\ell=1}^k n_\ell\le k-1,\ 1\le k\le m
  }}
  \frac{m!}{n_1!\cdots n_{m+1}!}
  \prod_{\ell=1}^{m+1}u_\ell^{n_\ell},
\]
where the sum is over nonnegative integers
$n_1,\ldots,n_{m+1}$.
In particular, $Q_m$ and $S_m$ are continuous functions of
$\mathbf u$.

To compare $Q_m$ at different interval-probability vectors,
we express it as a multiple integral.
Let $U_1,\ldots,U_m$ be independent
$\operatorname{Unif}(0,1)$ variables, and assign label $\ell$
to $U_i$ when
\[
  \sum_{r=1}^{\ell-1}u_r<U_i
  \le\sum_{r=1}^{\ell}u_r, \ell=1,\ldots,m+1.
\]
The labels are independent, and each equals $\ell$ with
probability $u_\ell$. Their counts therefore have the same
distribution as the conditional interval counts above.
For each $k$, the number of generated labels in
$\{1,\ldots,k\}$ ($\sum_{\ell=1}^k n_{\ell}$) is
$\#\left\{i:U_i\le\sum_{\ell=1}^ku_\ell  \right\}$
This number is at most $k-1$ if and only if
\[
  U_{(k)}>\sum_{\ell=1}^k u_\ell,
\]
where $U_{(1)}<\cdots<U_{(m)}$ are the order statistics.

Define the integration region
\[
  \mathcal A(\mathbf u)
  =
  \left\{
    \mathbf t\in[0,1]^m:
    t_1\le\cdots\le t_m,\quad
    t_k\ge\sum_{\ell=1}^k u_\ell
    \text{ for }k=1,\ldots,m
  \right\}.
\]
The joint density of $(U_{(1)},\ldots,U_{(m)})$ is $m!$
on $\{0<t_1<\cdots<t_m<1\}$: the original joint density
is $f_{U_1,\cdots,U_m}(u_1,\cdots,u_m)=\prod_{i=1}^mf_{U_i}(u_i)=1$, and each ordered configuration corresponds to
$m!$ permutations of the original sample.
All boundary equalities have probability zero. Consequently,
\begin{equation}
  \label{eq:thm4-integral}
  \begin{aligned}
    Q_m(\mathbf u)=
    \mathbb P\left(
      U_{(k)}>\sum_{\ell=1}^k u_\ell
      \text{ for every }k=1,\ldots,m
    \right)=
    m!\int_{\mathcal A(\mathbf u)}1\,d\mathbf t,
    \quad
    d\mathbf t=dt_1\cdots dt_m.
  \end{aligned}
\end{equation}
Thus the integral in \eqref{eq:thm4-integral} is simply the
integral of the constant function one over the displayed region.

We use the following inequality for multiple integrals
\citet[Theorem~4.1 and equation~(12)]{Gardner2002}.
Let $A,B,C\subseteq\mathbb R^m$ be nonempty closed and bounded
sets. If, for some $0<\theta<1$,
\[
  (1-\theta)\mathbf x+\theta\mathbf y\in C
  \qquad
  \text{for every }\mathbf x\in A,\ \mathbf y\in B,
\]
then
\[
  \int_C1\,d\mathbf t
  \ge
  \min\left\{
    \int_A1\,d\mathbf t,\,
    \int_B1\,d\mathbf t
  \right\}.
\]
We now verify the condition of this inequality for the regions
in \eqref{eq:thm4-integral}.

Let $\mathbf u$ and $\mathbf u'$ be two interval-probability
vectors. Each of $\mathcal A(\mathbf u)$ and
$\mathcal A(\mathbf u')$ is closed and bounded, and both contain
$(1,\ldots,1)$.
If $\mathbf t\in\mathcal A(\mathbf u)$ and
$\mathbf t'\in\mathcal A(\mathbf u')$, then
\[
  0
  \le(1-\theta)t_1+\theta t_1'
  \le\cdots\le
  (1-\theta)t_m+\theta t_m'
  \le1.
\]
Moreover, for every $k$,
\[
  \begin{aligned}
    (1-\theta)t_k+\theta t_k'
    &\ge
    (1-\theta)\sum_{\ell=1}^k u_\ell
    +\theta\sum_{\ell=1}^k u_\ell'=
    \sum_{\ell=1}^k
    \bigl((1-\theta)u_\ell+\theta u_\ell'\bigr).
  \end{aligned}
\]
Therefore
\[
  (1-\theta)\mathbf t+\theta\mathbf t'
  \in
  \mathcal A\bigl((1-\theta)\mathbf u+\theta\mathbf u'\bigr).
\]
Applying the integral inequality and then
\eqref{eq:thm4-integral} gives
\begin{equation}
  \label{eq:thm4-mixture}
  Q_m\bigl((1-\theta)\mathbf u+\theta\mathbf u'\bigr)
  \ge
  \min\{Q_m(\mathbf u),Q_m(\mathbf u')\}.
\end{equation}
We will use this inequality to reduce the number of positive
interval probabilities at a maximizer.

Let
$L(\mathbf u)=a_0+\sum_{\ell=1}^{m+1}a_\ell u_\ell,$ where $a_0,\ldots,a_{m+1}$ are arbitrary real constants.
Among all maximizers of $S_m-L$ over
$u_\ell\ge0,
  \sum_{\ell=1}^{m+1}u_\ell=1,$ choose one, denoted by $\mathbf u$, with the fewest positive
coordinates. A maximizer exists because the domain is closed
and bounded and $S_m-L$ is continuous.

Suppose that at least three coordinates of $\mathbf u$ are
positive. We can determine a nonzero vector
$\mathbf z=(z_1,\ldots,z_{m+1})$ satisfying
\[
  z_\ell=0\quad\text{whenever }u_\ell=0,
  \qquad
  \sum_{\ell=1}^{m+1}z_\ell=0,
  \qquad
  \sum_{\ell=1}^{m+1}a_\ell z_\ell=0.
\]
Indeed, the last two conditions are two homogeneous linear
equations in at least three unknowns.

Since $\mathbf z\ne0$ and $\sum_\ell z_\ell=0$,
$\mathbf z$ has both positive and negative coordinates.
Set
\[
  t_+
  =
  \min_{\ell:z_\ell<0}\frac{u_\ell}{-z_\ell},
  \qquad
  t_-
  =
  \min_{\ell:z_\ell>0}\frac{u_\ell}{z_\ell},
\]
and define
\[
  \mathbf u^+=\mathbf u+t_+\mathbf z,
  \qquad
  \mathbf u^-=\mathbf u-t_-\mathbf z.
\]
Both $t_+$ and $t_-$ are positive. By their definitions,
$\mathbf u^+$ and $\mathbf u^-$ have nonnegative coordinates
summing to one. Each has fewer positive coordinates than
$\mathbf u$, because at least one originally positive
coordinate becomes zero and no zero coordinate becomes positive.
Also,
\[
  L(\mathbf u^+)=a_0+\sum_{\ell=1}^{m+1}a_{\ell}(u_{\ell}+t_{+}z_{\ell})=a_0+\sum_{\ell=1}^{m+1}a_{\ell}(u_{\ell}-t_{-}z_{\ell})=L(\mathbf u^-)=L(\mathbf u),
\]
and
\[
  \mathbf u
  =
  \frac{t_-}{t_++t_-}\mathbf u^+
  +
  \frac{t_+}{t_++t_-}\mathbf u^-.
\]
Applying \eqref{eq:thm4-mixture} to these two endpoints yields
\[
  Q_m(\mathbf u)
  \ge
  \min\{Q_m(\mathbf u^+),Q_m(\mathbf u^-)\}.
\]
Consequently,
\[
  \begin{aligned}
    \max\bigl\{
      S_m(\mathbf u^+)-L(\mathbf u^+),\,
      S_m(\mathbf u^-)-L(\mathbf u^-)
    \bigr\}&=\max\{1-Q_m(\mathbf{u^+})-L(\mathbf{u}),1-Q_m(\mathbf{u}^-)-L(\mathbf{u})\}\\
    &=
    1-\min\{Q_m(\mathbf u^+),Q_m(\mathbf u^-)\}
    -L(\mathbf u)\\
    &\ge
    1-Q_m(\mathbf u)-L(\mathbf u)
    =
    S_m(\mathbf u)-L(\mathbf u).
  \end{aligned}
\]
The last expression is already the global maximum.
Thus at least one endpoint is also a maximizer, contradicting
the choice of $\mathbf u$ that have fewest positive coordinates.
It follows that a maximizer exists with at most two positive coordinates.

If such a maximizer satisfies $u_{m+1}=0$, then all $m$
$p$-values are at most $q$, so BH rejects and
$S_m(\mathbf u)=1$. In this case,
\[
  S_m(\mathbf u)-L(\mathbf u)
  =
  1-a_0-\sum_{\ell=1}^m a_\ell u_\ell
  \le
  1-a_0-\min_{1\le\ell\le m}a_\ell.
\]
The right side is attained by setting $u_k=1$ for an index
$k$ minimizing $a_k$.
If instead $u_{m+1}>0$, at most one of
$u_1,\ldots,u_m$ is positive, which is contained in the following cases.
Therefore, in all cases, a maximizer can be chosen in the form
\[
  u_k=s,\qquad
  u_{m+1}=1-s,\qquad
  u_\ell=0\quad(\ell\ne k,m+1),
  \qquad 0\le s\le1.
\]

For such a vector, let $N$ be the number of values in $I_k$.
Then $N\sim\operatorname{Binomial}(m,s)$, and
\[
  \sum_{\ell=1}^j n_\ell
  =
  \begin{cases}
    0,&j<k,\\
    N,&k\le j\le m.
  \end{cases}
\]
Thus BH makes a rejection if and only if $N\ge k$, giving
\[
  S_m(\mathbf u)
  =
  \mathbb P\{\operatorname{Binomial}(m,s)\ge k\}
  =
  F_k(s).
\]
We have therefore proved the implication
\begin{equation}
  \label{eq:thm4-linear-reduction}
  \begin{gathered}
    F_k(s)
    \le
    a_0+a_ks+a_{m+1}(1-s)
    \quad
    \text{for all }k=1,\ldots,m,\ s\in[0,1]\\
    \Longrightarrow\qquad
    S_m(\mathbf u)
    \le
    a_0+\sum_{\ell=1}^{m+1}a_\ell u_\ell
    \quad
    \text{for every interval-probability vector }\mathbf u.
  \end{gathered}
\end{equation}

We next construct a bound satisfying the first line of
\eqref{eq:thm4-linear-reduction}.
For $k<m$ and $0<s<1$, differentiation of the binomial
probability gives $F_k(s)=\sum_{j=k}^m\binom{m}{j}s^j(1-s)^{m-j}$, through calculation,
\[
  F_k'(s)
  =
  m\binom{m-1}{k-1}
  s^{k-1}(1-s)^{m-k}>0, s\in(0,1)
\]
and
$$
  F_k''(s)
  =
  F_k'(s)
  \frac{(k-1)-(m-1)s}{s(1-s)}.
$$
Hence
\[
  \frac{d}{ds}\{F_k(s)-sF_k'(s)\}
  =
  -sF_k''(s).
\]
Since
\[
  F_k(0)-0F_k'(0)=0,
  \qquad
  F_k(1)-F_k'(1)=1,
\]
the function $F_k(s)-sF_k'(s)$ is nonpositive on
$[0,(k-1)/(m-1)]$ and strictly increasing on
$((k-1)/(m-1),1)$.
Consequently, for every $c\in(0,1)$, there is exactly one
\[
  s_k(c)\in
  \left(\frac{k-1}{m-1},1\right)
\]
satisfying
\begin{equation}
  \label{eq:thm4-sk}
  F_k(s_k(c))-s_k(c)F_k'(s_k(c))=c.
\end{equation}
Moreover, $s_k(c)$ is continuous and strictly increasing in $c$.
In particular,
\[
  s_1(c)\longrightarrow0
  \quad\text{as }c\downarrow0,
  \qquad
  s_k(c)\longrightarrow1
  \quad\text{as }c\uparrow1.
\]
Together with $s_m(c)=1$, these facts show that function $\frac qm\sum_{k=1}^m\frac1{s_k(c)}$
is continuous and strictly decreasing on $(0,1)$, with
\[
  \lim_{c\downarrow0}
  \frac qm\sum_{k=1}^m\frac1{s_k(c)}
  =+\infty,
  \qquad
  \lim_{c\uparrow1}
  \frac qm\sum_{k=1}^m\frac1{s_k(c)}
  =q<1.
\]
There is therefore a unique $c\in(0,1)$ such that
\begin{equation}
  \label{eq:thm4-c}
  \frac qm\sum_{k=1}^m\frac1{s_k(c)}=1.
\end{equation}

Fix this value of $c$.
The preceding monotonicity argument gives, for $k<m$,
\[
  F_k(s)-sF_k'(s)
  \begin{cases}
    <c,&0\le s<s_k(c),\\
    =c,&s=s_k(c),\\
    >c,&s_k(c)<s\le1.
  \end{cases}
\]
For $s>0$,
\[
  \frac{d}{ds}
  \left\{\frac{F_k(s)-c}{s}\right\}
  =
  \frac{c-\{F_k(s)-sF_k'(s)\}}{s^2}.
\]
Thus the ratio $\frac{F_k(s)-c}{s}$ increases up to $s_k(c)$ and decreases
afterwards. It follows from \eqref{eq:thm4-sk} that
\[
  \frac{F_k(s)-c}{s}
  \le
  \frac{F_k(s_k(c))-c}{s_k(c)}
  =
  F_k'(s_k(c)),
  \qquad 0<s\le1.
\]
Equivalently,
\[
  F_k(s)
  \le
  c+F_k'(s_k(c))s,
  \qquad 0\le s\le1,
\]
where the case $s=0$ follows from $F_k(0)=0\le c$.
For $k=m$, we have $F_m(s)=s^m$, and
\[
  c+(1-c)s-s^m
  =
  c(1-s)+s-s^m
  \ge0\Longleftrightarrow F_m(s)\leq c+(1-c)s,
  \qquad 0\le s\le1.
\]
Applying \eqref{eq:thm4-linear-reduction} therefore yields, $a_k=F_k'(s_k(c)),k=1,\cdots,m-1;a_m=1-c$
\begin{equation}
  \label{eq:thm4-conditional-bound}
  S_m(\mathbf u)
  \le
  c+\sum_{k=1}^{m-1}F_k'(s_k(c))u_k
  +(1-c)u_m.
\end{equation}

We now apply this inequality to the conditional interval
probabilities of the original model. Write
\[
  X_k=G_{\mathcal D}(qk/m),
  \quad k=1,\ldots,m,
  \qquad
  X_0=0,\quad X_{m+1}=1,
\]
so that $u_k=X_k-X_{k-1}, k=1,\ldots,m+1.$
Marginal uniformity gives, for $k\le m$,
$\mathbb E[u_k]=\mathbb P(p_i\in I_k)=\frac qm.
$
Since all $m$ hypotheses are null,
\[
  \operatorname{FDR}
  =
  \mathbb P(\mathcal R\ne\varnothing)
  =
  \mathbb E[S_m(\mathbf u)].
\]
Taking expectations in \eqref{eq:thm4-conditional-bound},
we obtain
\[
  \begin{aligned}
    \operatorname{FDR}
    &\le
    c+\frac qm
    \left\{
      \sum_{k=1}^{m-1}F_k'(s_k(c))+1-c
    \right\}\\
    &=
    c+\frac qm
    \sum_{k=1}^m
    \frac{F_k(s_k(c))-c}{s_k(c)}\\
    &=
    \frac qm
    \sum_{k=1}^m
    \frac{F_k(s_k(c))}{s_k(c)}
    +
    c\left\{
      1-\frac qm\sum_{k=1}^m\frac1{s_k(c)}
    \right\}\\
    &=
    \frac qm
    \sum_{k=1}^m
    \frac{F_k(s_k(c))}{s_k(c)}.
  \end{aligned}
\]
The second line uses \eqref{eq:thm4-sk} for $k<m$ and
$s_m(c)=F_m(s_m(c))=1$ for $k=m$.
The last line uses \eqref{eq:thm4-c}.
This proves the required upper bound.

To attain the bound, let $S$ take values $1,\ldots,m$ with
\[
  \mathbb P(S=k)
  =
  \lambda_k
  =
  \frac{q}{m s_k(c)},
  \qquad
  \mathcal D=\sigma(S).
\]
Equation \eqref{eq:thm4-c} gives
\[
  \lambda_k>0,
  \qquad
  \sum_{k=1}^m\lambda_k=1,
  \qquad
  \lambda_k s_k(c)=\frac qm.
\]
Given $S=k$, draw $p_1,\ldots,p_m$ independently with
common density
\[
  g_k(t)
  =
  \frac{m s_k(c)}q\,
  \mathbf 1\{t\in I_k\}
  +
  \frac{1-s_k(c)}{1-q}\,
  \mathbf 1\{t\in I_{m+1}\}.
\]
Since $I_k$ and $I_{m+1}$ have lengths $q/m$ and $1-q$,
respectively,
\[
  \int_0^1g_k(t)\,dt
  =
  s_k(c)+1-s_k(c)
  =
  1.
\]

We verify marginal uniformity separately on the intervals.
For $t\in I_j$, where $1\le j\le m$,
\[
  \sum_{k=1}^m\lambda_k g_k(t)
  =
  \lambda_j\frac{m s_j(c)}q
  =
  1.
\]
For $t\in I_{m+1}$,
\[
  \begin{aligned}
    \sum_{k=1}^m\lambda_k g_k(t)
    &=
    \frac{\sum_{k=1}^m\lambda_k\{1-s_k(c)\}}{1-q}\\
    &=
    \frac{
      \sum_{k=1}^m\lambda_k
      -
      \sum_{k=1}^m\lambda_k s_k(c)
    }{1-q}\\
    &=
    \frac{1-q}{1-q}
    =
    1.
  \end{aligned}
\]
Thus every null $p$-value is exactly
$\operatorname{Unif}(0,1)$ marginally.
Conditional on $\mathcal D$, the $p$-values are independent
and identically distributed, so \Cref{assump::conditionally independent} holds.

In state $k$, each value lies in $I_k$ with probability
$s_k(c)$ and in $I_{m+1}$ otherwise.
As shown above, the conditional probability of a rejection
is $F_k(s_k(c))$. Hence
\[
  \operatorname{FDR}
  =
  \sum_{k=1}^m\lambda_k F_k(s_k(c))
  =
  \frac qm
  \sum_{k=1}^m
  \frac{F_k(s_k(c))}{s_k(c)}.
\]
This attains the upper bound. Since every $\lambda_k$ is
positive, the construction has exactly $m$ states.
\end{proof}

\subsection{Proof of \texorpdfstring{\Cref{prop:Bmm0}}{Proposition \ref*{prop:Bmm0}}}
In \Cref{thm::Sharp bound for general m m0}, the coefficient $(a_0,\cdots,a_m)$ in \eqref{eq::dual problem} are required to satisfy
\begin{equation}
\label{eq::constarint of a}
    a_0+\sum_{k=1}^m a_kx_k\geq \Phi_{\mathbf{b}}(\mathbf{x}) \quad \text{for every $\mathbf{x}\in \Delta_m$ and every admissible $\mathbf{b}$.}
\end{equation}

This condition does not depend on $q$: for fixed $\mathbf{x}$ and $\mathbf{b}$, the probability $h_k(\mathbf{x},\mathbf{b})$ depend only on the interval probabilities $x_{\ell}-x_{\ell-1}$ and the interval counts $\mathbf{b}$ as showed in \eqref{eq::hkxb}. For $q_1,q_2\in(0,1)$, $0\leq \theta\leq1$, and any coefficients satisfying \eqref{eq::constarint of a}, \Cref{thm::Sharp bound for general m m0} gives
 $$\begin{aligned}
     a_0+\frac{\theta q_1+(1-\theta)q_2}{m}\sum_{k=1}^mk a_k=&\theta(a_0+\frac{q_1}{m}\sum_{k=1}^mka_k)+(1-\theta)(a_0+\frac{q_2}{m}\sum_{k=1}^m ka_k)\\
     &\geq \theta B_{m,m_0}(q_1)+(1-\theta)B_{m,m_0}(q_2).
 \end{aligned}$$

 Taking the minimum over these coefficients proves 
 $$B_{m,m_0}(\theta q_1+(1-\theta)q_2)\geq \theta B_{m,m_0}(q_1)+(1-\theta)B_{m,m_0}(q_2).$$

Any false rejection requires a null $p$-value no larger than $q$. Since every null is marginally uniform, every model satisfies 
$$0\leq \text{FDR}\leq \pr(\min_{i\in\mathcal{H}_0}p_i\leq q)\leq\sum_{i\in\mathcal{H}_0}\pr(p_i\leq q)=m_0q.$$

Taking the supremum, $0\leq B_{m,m_0}(q)\leq m_0q$, which gives  the continuous extension $B_{m,m_0}(0)=0$. Applying concavity to $q_1=(q_1/q_2)q_2+(1-q_1/q_2)0$ yields
$$B_{m,m_0}(q_1)\geq \frac{q_1}{q_2}B_{m,m_0}(q_2)+(1-\frac{q_1}{q_2})B_{m,m_0}(0)=\frac{q_1}{q_2}B_{m,m_0}(q_2),$$
which proves the claimed inequality for the ratios.

We next prove the strict upper bound for $m_0\geq 2$. Let $R=|\mathcal{R}|$ and 
$$N_k=\sum_{i\in \mathcal{H}_0}\mathbbm{1}\{p_i\in I_k\}, k=1,\cdots,m.$$

A null $p$-value in $I_k$ is rejected exactly when $R\geq k$. Consequently,
$$\frac{|\mathcal{R}\cap \mathcal{H}_0|}{R\vee 1}=\sum_{k=1}^m \frac{N_k\mathbbm{1}\{R\geq k\}}{R\vee 1}\leq \sum_{k=1}^m \frac{N_k}{k}.$$
When $N_1\geq 1$, the BH inequality holds at index $N_1$, so $R\geq N_1$. Keeping the difference from the first summand gives
$$\begin{aligned}
\sum_{k=1}^m\frac{N_k}{k}-\frac{|\mathcal{R}\cap \mathcal{H}_0|}{R\vee 1}=\sum_{k=1}^mN_k(\frac{1}{k}-\frac{\mathbbm{1}\{R\geq k\}}{R\vee 1})&\geq N_1-\frac{N_1}{R\vee 1}\\
&\geq N_1-\mathbbm{1}\{N_1\geq 1\}=(N_1-1)_{+}\end{aligned}$$
Here $(u)_+=\max(u,0)$. Given $\D$, $N_1$ is binomial with parameters $m_0$ and $X_1=G_\D(q/m)$. Hence
$$\E[(N_1-1)_{+}\mid\D]=\E[N_1|\D]-\pr(N_1\geq 1|\D)=m_0X_1-1+(1-X_1)^{m_0}.$$

The function $f(x)=m_0x-1+(1-x)^{m_0}$ is convex $\E[f(X)]\geq f(\E[X])$, since its second derivative on $(0,1)$ is $m_0(m_0-1)(1-x)^{m_0-2}\geq 0.$ Using $\E[X_1]=q/m$ and $\E[N_k]=m_0q/m$, we obtain 
$$\text{FDR}\leq \frac{qm_0}{m}\sum_{k=1}^m\frac{1}{k}-\left(\frac{qm_0}{m}-1+(1-\frac{q}{m})^{m_0}\right).$$

The term $\frac{qm_0}{m}-1+(1-\frac{q}{m})^{m_0}$ is strictly positive: the function $f$ just considered vanished at zero and has derivative $m_0[1-(1-x)^{m_0-1}]>0$ for $0<x<1$. Also, conditional independence and convexity of $x\to (1-x)^{m_0}$ give 

$$\text{FDR}\leq \pr(\min_{i\in\mathcal{H}_0}p_i\leq q)=1-\E[(1-G_{\D}(q))^{m_0}]\leq 1-(1-q)^{m_0}<1.$$

The above two upper bound are independent of the model. Each also bounds $B_{m,m_0}(q)$, proving the strict upper inequality in \eqref{eq:area of Bmm0}.

It remains to construct the model in \eqref{eq::constuction of lower bound fdr}.
For this construction,
Fix $0<\varepsilon<\min\{\frac{q}{m},1-\frac{qm_0}{m}\}$, let
$\pr(S=1)=\pr(S=-1)=1/2$, and set $\D=\sigma(S)$.
Set all nonnull $p$-values to one. Given $S=s$, draw the $m_0$ null
$p$-values independently with density
\begin{equation}\label{sec44:eq-two-states}
 f_s(t)=
 \begin{cases}
  1, & 0\le t\le\frac{(m_0-1)q}{m},\\[2pt]
  1+s\varepsilon/ (q/m), & \frac{(m_0-1)q}{m}<t\le \frac{qm_0}{m},\\[2pt]
  1-s\varepsilon/(1-\frac{qm_0}{m}), & \frac{qm_0}{m}<t\le1.
 \end{cases}
\end{equation}
The restriction on $\varepsilon$ makes $f_s$ positive, and
\[
 \int_0^1f_s(t)\,dt
 =(m_0-1)\frac{q}{m}+(\frac{q}{m}+s\varepsilon)+(1-\frac{qm_0}{m}-s\varepsilon)=1.
\]
Moreover, $(f_1(t)+f_{-1}(t))/2=1$ on $[0,1]$, so
\[
 \pr(p_i\le t)
 =\frac12\int_0^t f_1(u)\,du+\frac12\int_0^t f_{-1}(u)\,du=t,
 \qquad i\in \mathcal{H}_0.
\]
Thus the construction satisfies \Cref{assump::conditionally independent}.

To calculate its FDR, the conditional probability in $I_{m_0}$ is $\pr(p_i\in I_{m_0}|S=s)=\frac{q}{m}+s\epsilon\leq 1-\frac{m_0-1}{m}q$, keeping the distribution uniform within
each interval. The conditional probability in $I_1,\ldots,I_{m_0-1}$ remains $\frac{q}{m}$,
and the conditional probability in $(\frac{qm_0}{m},1]$ is $1-\frac{qm_0}{m}-s\epsilon$.
All nonnull values remain one,
so $R\le m_0$ and every rejected hypothesis is null. Hence
\[
 \text{FDR}=\pr(R>0),\qquad
 \{R>0\}=\bigcup_{j=1}^{m_0}\left\{\sum_{\ell=1}^{j}N_\ell\ge j\right\}.
\]
We now calculate the FDR of this construction. Recall that
$
N_\ell=\sum_{i\in\mathcal H_0}\mathbf 1\{p_i\in I_\ell\},
\qquad \ell=1,\ldots,m_0,
$
and $R=|\mathcal R|$. Since all nonnull $p$-values equal one,
$R\le m_0$ and every rejected hypothesis is null. Therefore,
\[
\operatorname{FDR}=\mathbb P(R>0),
\qquad
\{R>0\}
=
\bigcup_{j=1}^{m_0}
\left\{\sum_{\ell=1}^{j}N_\ell\ge j\right\}.
\]

We first consider the first $m_0-1$ inequalities in this union.
For either $s\in\{-1,1\}$, the conditional probability of each
$I_\ell$, $1\le\ell<m_0$, is $q/m$, while the probability of their
complement is $1-(m_0-1)q/m$. Thus, for any nonnegative integers
$c_1,\ldots,c_{m_0-1}$ with
$\sum_{\ell=1}^{m_0-1}c_\ell\le m_0$, conditional independence gives
\begin{align*}
&\mathbb P\bigl(
N_1=c_1,\ldots,N_{m_0-1}=c_{m_0-1}\mid S=s
\bigr)\\
&\qquad=
\frac{m_0!}
{c_1!\cdots c_{m_0-1}!
 \left(m_0-\sum_{\ell=1}^{m_0-1}c_\ell\right)!}
\left(\frac qm\right)^{\sum_{\ell=1}^{m_0-1}c_\ell}
\left(1-\frac{(m_0-1)q}{m}\right)^{
m_0-\sum_{\ell=1}^{m_0-1}c_\ell}.
\end{align*}
The right-hand side depends on neither $s$ nor $\varepsilon$.
Consequently, the probability
\[
A=
\mathbb P\left(
\bigcup_{j=1}^{m_0-1}
\left\{\sum_{\ell=1}^{j}N_\ell\ge j\right\}
\,\middle|\,S=s
\right)
\]
is the same for both states and remains unchanged if
$\varepsilon$ is set to zero.

If none of these first $m_0-1$ inequalities $\sum_{\ell=1}^j N_{\ell}\geq j$ holds, a rejection
occurs exactly when all $m_0$ null $p$-values are at most
$qm_0/m$. Hence the remaining rejection event is
\[
\left\{\sum_{\ell=1}^{m_0}N_\ell=m_0\right\}
\cap
\bigcap_{j=1}^{m_0-1}
\left\{\sum_{\ell=1}^{j}N_\ell\le j-1\right\}.
\]
For any nonnegative integers $c_1,\ldots,c_{m_0}$ with
$\sum_{\ell=1}^{m_0}c_\ell=m_0$, all null values are accounted
for by these intervals. Since
$
\mathbb P(p_i\in I_\ell\mid S=s)=\frac qm
\quad(1\le\ell<m_0),
\qquad
\mathbb P(p_i\in I_{m_0}\mid S=s)=\frac qm+s\varepsilon,
$
we have
\[
\mathbb P\bigl(
N_1=c_1,\ldots,N_{m_0}=c_{m_0}\mid S=s
\bigr)
=
\frac{m_0!}{c_1!\cdots c_{m_0}!}
\left(\frac qm\right)^{m_0-c_{m_0}}
\left(\frac qm+s\varepsilon\right)^{c_{m_0}}.
\]
Averaging over the two equally likely states therefore yields
\begin{equation}\label{eq:two-state-fdr-direct}
\begin{aligned}
\operatorname{FDR}
={}&A+
\sum_{\substack{
c_1,\ldots,c_{m_0}\in\mathbb Z_{\ge0}\\
c_1+\cdots+c_{m_0}=m_0\\
c_1+\cdots+c_j\le j-1,\;1\le j<m_0
}}
\frac{m_0!}{c_1!\cdots c_{m_0}!}
\left(\frac qm\right)^{m_0-c_{m_0}}
\times
\frac{
\left(\frac qm+\varepsilon\right)^{c_{m_0}}
+
\left(\frac qm-\varepsilon\right)^{c_{m_0}}
}{2}.
\end{aligned}
\end{equation}

For comparison, set $\varepsilon=0$ in the construction.
Then $f_1(t)=f_{-1}(t)=1$ on $[0,1]$, so the null $p$-values
are independent uniforms, and the probability $A$ is unchanged.
For a fixed $i\in\mathcal H_0$, the FDR identity preceded in \Cref{prop::decomposition of FDR}  gives
\[
m_0\sum_{k=1}^{m}
\frac{qk/m}{k}\mathbb P(K_i=k)
=
\frac{qm_0}{m}\sum_{k=1}^{m}\mathbb P(K_i=k)
=
\frac{qm_0}{m},
\]
where the probabilities in this display are evaluated under
the construction with $\varepsilon=0$.
Applying \eqref{eq:two-state-fdr-direct} to this case gives
\begin{equation}\label{eq:two-state-fdr-baseline}
A+
\sum_{\substack{
c_1,\ldots,c_{m_0}\in\mathbb Z_{\ge0}\\
c_1+\cdots+c_{m_0}=m_0\\
c_1+\cdots+c_j\le j-1,\;1\le j<m_0
}}
\frac{m_0!}{c_1!\cdots c_{m_0}!}
\left(\frac qm\right)^{m_0}
=
\frac{qm_0}{m}.
\end{equation}

We now compare the summands in
\eqref{eq:two-state-fdr-direct} and
\eqref{eq:two-state-fdr-baseline}.
For every count vector appearing in these sums, the constraint
at $j=m_0-1$ that $c_1+\cdots+c_{m_0-1}\leq m_0-2$ implies
\[
c_{m_0}
=
m_0-\sum_{\ell=1}^{m_0-1}c_\ell
\ge m_0-(m_0-2)=2.
\]
The binomial expansion gives
\begin{align*}
&
\frac{
\left(\frac qm+\varepsilon\right)^{c_{m_0}}
+
\left(\frac qm-\varepsilon\right)^{c_{m_0}}
}{2}
-
\left(\frac qm\right)^{c_{m_0}}
=
\sum_{\ell=1}^{\lfloor c_{m_0}/2\rfloor}
\binom{c_{m_0}}{2\ell}
\left(\frac qm\right)^{c_{m_0}-2\ell}
\varepsilon^{2\ell}
\ge0.
\end{align*}
Thus every summand contributes a nonnegative amount to
the difference between the two expressions.

In particular, consider the count vector
\[
c_\ell=0\quad(1\le\ell\le m_0-2),
\qquad
c_{m_0-1}=m_0-2,
\qquad
c_{m_0}=2.
\]
The first range is empty when $m_0=2$.
This vector satisfies all the summation constraints:
the partial sums are zero for $j\le m_0-2$, equal
$m_0-2$ at $j=m_0-1$, and equal $m_0$ at $j=m_0$.
Its contribution to the difference is
\begin{align*}
&
\frac{m_0!}{(m_0-2)!\,2!}
\left(\frac qm\right)^{m_0-2}
\left[
\frac{
\left(\frac qm+\varepsilon\right)^2
+
\left(\frac qm-\varepsilon\right)^2
}{2}
-
\left(\frac qm\right)^2
\right]=
\binom{m_0}{2}
\left(\frac qm\right)^{m_0-2}\varepsilon^2.
\end{align*}
Subtracting \eqref{eq:two-state-fdr-baseline} from
\eqref{eq:two-state-fdr-direct}, and retaining this contribution,
we obtain
\[
\operatorname{FDR}
\ge
\frac{qm_0}{m}
+
\binom{m_0}{2}
\left(\frac qm\right)^{m_0-2}\varepsilon^2
>
\frac{qm_0}{m}.
\]
This proves the claimed lower bound and, consequently,
$B_{m,m_0}(q)>qm_0/m$.

\subsection{Proof of \texorpdfstring{\Cref{prop:upper bound order q}}{Proposition \ref*{prop:upper bound order q}}}

\begin{proof}
Fix $q\in(0,1)$. Since $m_0\ge 2$, the strict upper bound in
\Cref{prop:Bmm0} gives
\[
    \frac{B_{m,m_0}(q)}{q}
    < \frac{m_0}{m}\sum_{k=1}^{m}\frac{1}{k}.
\]
Suppose first that $m\ge2m_0-2$. To obtain a matching lower bound as $q\downarrow 0$, we construct
a model satisfying \Cref{assump::conditionally independent}.

Let $S$ take values in $\{1,\ldots,m+1\}$ and set
$\mathcal D=\sigma(S)$. Given $S=k$, draw the null $p$-values
independently from the common distribution in the third column below.
\[
\begin{array}{c c l}
    k & \mathbb P(S=k) & \text{Conditional distribution of each null }p_i\\
    \hline
    1\le k<m_0
        & 1/m
        & q\,\mathrm{Unif}(I_k)+(1-q)\,\mathrm{Unif}(I_{m+1})\\
    m_0\le k\le m
        & q/m
        & \mathrm{Unif}(I_k)\\
    m+1
        & (m-m_0+1)(1-q)/m
        & \mathrm{Unif}(I_{m+1})
\end{array}
\]
The probabilities in the second column sum to one, since
\[
    \frac{m_0-1}{m}
    +\frac{(m-m_0+1)q}{m}
    +\frac{(m-m_0+1)(1-q)}{m}
    =1.
\]

Fix an ordering of the $m-m_0$ nonnull hypotheses.
When $S=k$ with $1\le k<m_0$, set the first $k-1$ nonnull
$p$-values to zero and the rest to one. This is feasible because
$k-1\le m_0-2\le m-m_0$.
When $S=k$ with $m_0\le k\le m$, set the first $k-m_0$ nonnull
$p$-values to zero and the rest to one. In this case,
$0\le k-m_0\le m-m_0$. When $S=m+1$, set all nonnull
$p$-values to one.

We first verify that each null $p$-value is marginally uniform.
Fix $i\in \mathcal{H}_0$. For $1\le k\le m$, the value $p_i$ can fall
in $I_k$ only when $S=k$. Hence
\[
    \mathbb P(p_i\in I_k)
    =\mathbb P(S=k)\,\mathbb P(p_i\in I_k\mid S=k)
    =
    \begin{cases}
        (1/m)q=q/m, & 1\le k<m_0,\\
        (q/m)\cdot 1=q/m, & m_0\le k\le m.
    \end{cases}
\]
It follows that $\mathbb P(p_i\in I_{m+1})=1-q$.
Thus, for every $1\le k\le m+1$, the probability that $p_i$
falls in $I_k$ equals the length of $I_k$. Since $p_i$ is uniform
within each interval, it is marginally uniform on $[0,1]$.
Given $\mathcal D$, the null $p$-values are independent with a common
distribution and the nonnull $p$-values are deterministic.
The construction therefore satisfies \Cref{assump::conditionally independent}.

We now bound the FDR from below. First suppose that $S=k$ with
$1\le k<m_0$. Each of the $m_0$ null $p$-values falls in $I_k$
independently with probability $q$. Thus, the conditional probability
that exactly one of them falls in $I_k$ is
\[
    \binom{m_0}{1}q(1-q)^{m_0-1}
    =m_0q(1-q)^{m_0-1}.
\]
On this event, that null $p$-value and the $k-1$ nonnull zeros
are all at most $qk/m$. Every other $p$-value exceeds $q$.
Hence BH rejects exactly these $k$ hypotheses, one of which is null.
The false discovery proportion on this event is therefore $1/k$.

Next suppose that $S=k$ with $m_0\le k\le m$. All $m_0$ null
$p$-values lie in $I_k$ and are at most $qk/m$. Together with the
$k-m_0$ nonnull zeros, this gives exactly $k$ values at most $qk/m$.
Every remaining $p$-value equals one. Hence BH rejects exactly
$k$ hypotheses, of which $m_0$ are null, and the false discovery
proportion is $m_0/k$. Finally, when $S=m+1$, every $p$-value
exceeds $q$, so BH makes no rejections.

Multiplying the false discovery proportions on these events by their
probabilities and using nonnegativity on the remaining events gives
\begin{align*}
    B_{m,m_0}(q)
    \ \ge\ \mathrm{FDR}
    &\ge
    \sum_{k=1}^{m_0-1}
        \frac{1}{m}\,m_0q(1-q)^{m_0-1}\frac{1}{k}
    +\sum_{k=m_0}^{m}\frac{q}{m}\frac{m_0}{k}\\
    &=\frac{qm_0}{m}
    \left[
        (1-q)^{m_0-1}\sum_{k=1}^{m_0-1}\frac{1}{k}
        +\sum_{k=m_0}^{m}\frac{1}{k}
    \right].
\end{align*}
Dividing by $q$ and combining this inequality with the strict upper
bound from \Cref{prop:Bmm0}, we obtain
\[
    0<
    \frac{m_0}{m}\sum_{k=1}^{m}\frac{1}{k}
    -\frac{B_{m,m_0}(q)}{q}
    \le
    \frac{m_0}{m}\bigl[1-(1-q)^{m_0-1}\bigr]
    \sum_{k=1}^{m_0-1}\frac{1}{k}.
\]
The right-hand side is $O(q)$. Before division by $q$, the gap is at
least $m_0q/m-1+(1-q/m)^{m_0}=\binom{m_0}{2}(q/m)^2+O(q^3)$ by
\Cref{prop:Bmm0}. This proves the first case.

Now suppose $m<2m_0-2$. Put $h=m_0$, $k=m-h+2<h$ and $R=|\mathcal R|$.
With $N_j$ as in the proof of \Cref{prop:Bmm0}, let
$T=\sum_{j=1}^m N_j/j-|\mathcal R\cap\mathcal H_0|/(R\vee1)$.
Each null contributes a nonnegative amount to $T$. Given $\D$, write
$x=G_{\D}(qk/m)$ and $u=\pr(p_i\in I_k\mid\D)$ for a null $i$.
If one null falls in $I_k$ and all other nulls exceed $qk/m$, at most
$m-h+1<k$ observations are at most $qk/m$. Hence $R\ne k$ and that
null contributes at least $1/k-1/(k+1)$ to $T$. If all $h$ nulls are
at most $qk/m$, then $T\ge h/k-1$. These disjoint events give
\[
 \E[T\mid\D]\ge \frac{hu(1-x)^{h-1}}{k(k+1)}+(h/k-1)x^h
 \ge 2^{1-h}\min\{h/[k(k+1)],h/k-1\}\,u.
\]
Use the first term for $x\le1/2$ and $x^h\ge 2^{1-h}u$ otherwise.
Since $\E u=q/m$ and $\E T=(qh/m)H_m-\mathrm{FDR}$, the gap is bounded
below by a positive multiple of $q$ and above by $(qh/m)H_m$.
The ratio $B_{m,h}(q)/q$ has a limit at zero by monotonicity and the
harmonic bound.
\end{proof}

\subsection{Proof of \texorpdfstring{\Cref{thm::Di-nonpositive-under-prds}}{Theorem \ref*{thm::Di-nonpositive-under-prds}}}
\begin{proof}
For \(k=0,\ldots,m\), set $a_k=qk/m$ and define
\[
A_k:=\{K_i\le k\},
\]
where \(A_0=\varnothing\) and \(A_m=\Omega\).

Each \(A_k\) is coordinate-wise increasing. Indeed, \(K_i\) does not
depend on the original value of \(p_i\), because \(p_i\) is replaced by
zero in its definition. Moreover, increasing any of the remaining
\(p\)-values cannot increase the number of BH rejections. Hence, if
\(K_i\le k\), then increasing any coordinate of \(P\) preserves the
inequality \(K_i\le k\).

Let
\[
F_i(t):=\mathbb P(p_i\le t)
\]
be the marginal distribution function of the null \(p\)-value \(p_i\).
By the pointwise PRDS assumption, there exists a non-decreasing
Borel-measurable function $\gamma_k:[0,1]\to[0,1]$
such that
\[
\gamma_k(p_i)
=
\mathbb E[\mathbf 1_{A_k}\mid p_i]
\qquad\text{almost surely}.
\]
Equivalently, \(\gamma_k(s)\) is a non-decreasing version of
\(\mathbb P(A_k\mid p_i=s)\).

For every \(t\) such that \(F_i(t)>0\), the tower property gives
\begin{align*}
\mathbb P(A_k,\ p_i\le t)
=\mathbb E\left[
\mathbb E[\mathbf 1\{p_i\le t\}
\mathbf 1_{A_k}\mid p_i]
\right]&=
\mathbb E\left[
\mathbf 1\{p_i\le t\}
\mathbb E[\mathbf 1_{A_k}\mid p_i]
\right]\\
&=
\mathbb E\left[
\mathbf 1\{p_i\le t\}\gamma_k(p_i)
\right]\\
&=
\int_{[0,t]}\gamma_k(s)\,dF_i(s).
\end{align*}
Consequently,
\[
\beta_k(t)
:=
\mathbb P(A_k\mid p_i\le t)
=
\frac{\displaystyle
\int_{[0,t]}\gamma_k(s)\,dF_i(s)}
{F_i(t)}.
\]
If $F_i(t)=0$, set $\beta_k(t)=0$. The identity $\pr(A_k,p_i\le t)=F_i(t)\beta_k(t)$ then holds for every $t$, and this extension preserves monotonicity.

We first observe that \(\beta_k\) is non-decreasing. Indeed, let
\(0\le t_1<t_2\le1\), with \(F_i(t_1)>0\). Since \(\gamma_k\) is
non-decreasing,
\[
\gamma_k(s)\le\gamma_k(u)
\qquad
\text{whenever }s\le t_1<u\le t_2.
\]

Let
\[
\Delta_i:=F_i(t_2)-F_i(t_1).
\]
If \(\Delta_i>0\), define
$
M_1
:=
\frac{1}{F_i(t_1)}
\int_{[0,t_1]}\gamma_k(s)\,dF_i(s)
$
and
$
M_2
:=
\frac{1}{\Delta_i}
\int_{(t_1,t_2]}\gamma_k(s)\,dF_i(s).
$
Since \(\gamma_k\) is non-decreasing, for every
\(s\in[0,t_1]\) and \(u\in(t_1,t_2]\),
\[
\gamma_k(s)\le\gamma_k(t_1)\le\gamma_k(u).
\]
It follows that
\[
M_1\le\gamma_k(t_1)\le M_2,
\]
and hence \(M_2\ge M_1\). Moreover,
\begin{align*}
\beta_k(t_2)
&=
\frac{F_i(t_1)}{F_i(t_2)}M_1
+
\frac{\Delta_i}{F_i(t_2)}M_2\ge
\frac{F_i(t_1)}{F_i(t_2)}M_1
+
\frac{\Delta_i}{F_i(t_2)}M_1=M_1
=\beta_k(t_1).
\end{align*}
If \(\Delta_i=0\), then the measure \(dF_i\) assigns zero mass
to \((t_1,t_2]\), and therefore
\(\beta_k(t_2)=\beta_k(t_1)\). Thus \(\beta_k\) is
non-decreasing.

We can conclude that the pointwise PRDS assumption implies that
\[
t\longmapsto
\beta_k(t)
\]
is non-decreasing.
Since replacing \(p_i\) by zero guaranties \(K_i\ge1\), we may expand
according to the possible values of \(K_i\):
\begin{align*}
\mathbb E\left[
\frac{\mathbf 1\{p_i\le a_{K_i}\}}{K_i}
\right]
&=
\sum_{k=1}^m
\frac1k\,
\mathbb P(p_i\le a_k,\ K_i=k).
\end{align*}

Because
\[
\{K_i=k\}=A_k\setminus A_{k-1},
\]
we have
\begin{align*}
\mathbb P(p_i\le \frac{qk}{m},\ K_i=k)
&=
\mathbb P(p_i\le \frac{qk}{m},\ A_k)
-
\mathbb P(p_i\le \frac{qk}{m},\ A_{k-1})\\
&=
F_i(\frac{qk}{m})
\bigl[
\beta_k(\frac{qk}{m})-\beta_{k-1}(\frac{qk}{m})
\bigr].
\end{align*}
Since \(A_{k-1}\subseteq A_k\),
\[
\beta_k(\frac{qk}{m})-\beta_{k-1}(\frac{qk}{m})
\ge0.
\]
Marginal validity of the null p-values therefore gives
\begin{align*}
\mathbb P(p_i\le \frac{qk}{m},\ K_i=k)
&\le
\frac{qk}{m}
\bigl[
\beta_k(\frac{qk}{m})-\beta_{k-1}(\frac{qk}{m})
\bigr].
\end{align*}

Furthermore, \(\frac{q(k-1)}{m}\le \frac{qk}{m}\), and the monotonicity of
\(\beta_{k-1}\) imply
\[
\beta_{k-1}(\frac{q(k-1)}{m})
\le
\beta_{k-1}(\frac{qk}{m}).
\]
Hence
$
\beta_k(\frac{qk}{m})-\beta_{k-1}(\frac{qk}{m})
\le
\beta_k(\frac{qk}{m})-\beta_{k-1}(\frac{q(k-1)}{m}),
$
so that
\[
\mathbb P(p_i\le \frac{qk}{m},\ K_i=k)
\le
a_k
\bigl[
\beta_k(\frac{qk}{m})-\beta_{k-1}(\frac{q(k-1)}{m})
\bigr].
\]

Substituting this bound into the preceding expansion yields
\begin{align*}
\mathbb E\left[
\frac{\mathbf 1\{p_i\le a_{K_i}\}}{K_i}
\right]
&\le
\sum_{k=1}^m
\frac{\frac{qk}{m}}{k}
\bigl[
\beta_k(\frac{qk}{m})-\beta_{k-1}(\frac{q(k-1)}{m})
\bigr]=
\frac qm
\sum_{k=1}^m
\bigl[
\beta_k(\frac{qk}{m})-\beta_{k-1}(\frac{q(k-1)}{m})
\bigr],
\end{align*}

The final sum telescopes. Since \(A_0=\varnothing\) and
\(A_m=\Omega\),
$
\beta_0(0)=0
\qquad\text{and}\qquad
\beta_m(q)\le 1.
$
It follows that
\begin{align*}
\sum_{k=1}^m
\bigl[
\beta_k(a_k)-\beta_{k-1}(a_{k-1})
\bigr]=
\beta_m(a_m)-\beta_0(a_0)\le 1.
\end{align*}
Therefore,
\[
\mathbb E\left[
\frac{\mathbf 1\{p_i\le qK_i/m\}}{K_i}
\right]
\le
\frac qm.
\]
By the definition of \(D_i\), this proves
\[
D_i\le0.
\]
\end{proof}
\subsection{Proof of \texorpdfstring{\Cref{thm::defect-vanishing}}{Theorem \ref*{thm::defect-vanishing}}}
We first establish convergence of the conditional null distribution.
\begin{lemma}
\label{thm:S-determinization}
Under \Cref{assump::covariate shift} with $0\le w\le M<\infty$, for every
$j\in\mathcal H_0$ and every $t\in[0,1]$,
$$\mathbb E\bigl|S_{j,n}(t)-t\bigr|\longrightarrow0.$$
\end{lemma}

For the proof, take the first $n$ observations of one i.i.d.\ calibration
sequence and use the same independent null test observations and their
randomizers for all $n$. This preserves the joint law of the calibration
sample and the null ranks at each $n$.
Let $G(v)=Q\{V(Z)\le v\}$ and $A_n(v)=n^{-1}\sum_{i=1}^n w(X_i)\mathbf1\{V_i\le v\}$.
For each integer $K\ge2$, apply the strong law at the quantiles of
$G$ of orders $j/K$, $1\le j<K$, for both strict and weak inequalities.
Each open interval between successive distinct quantiles, including
the two tails, has mass at most $1/K$. Since $A_n(\infty)\to1$ almost
surely, monotonicity gives $\limsup_n\|A_n-G\|_\infty\le1/K$ almost
surely for every $K$. This proves uniform convergence, also for left
limits. The test weight contributes at most $M/n$ after division by $n$,
and the denominator divided by $n$ tends uniformly to one. Hence
\[
 \Delta_n:=\sup_{v\in\mathbb R,\,u\in[0,1],\,w_0\in[0,M]}
       |\widehat F_n(v,u,w_0)-F(v,u)|\longrightarrow0
       \quad\text{almost surely}.                     \]
Because $W_j\le M$ almost surely, substituting
$(v,u,w_0)=(V(Z_{n+j}),U_j,W_j)$ yields
\begin{equation}
\label{eq::p_j convergence}
       |p_{j,n}-p_j^\infty|\le\Delta_n\longrightarrow0
       \quad\text{almost surely}.  
\end{equation}

Fix $j\in\mathcal H_0$.  By $H_j$, $Z_{n+j}\sim Q$. By the definition of $F(v,u)$,
\[
       p_j^\infty=Q\{V(Z)<V(Z_{n+j})\}+U_jQ\{V(Z)=V(Z_{n+j})\}.
\]
For the randomized probability integral transform, put $v=V(Z_{n+j})$. Then
$Q\{V(Z)<V(Z_{n+j})\}=G(v-)$ and $Q\{V(Z)=V(Z_{n+j})\}=G(v)-G(v-):=\Delta G(v)$.  Fix $t\in(0,1)$ and let
$v_t=\inf\{v:G(v)\ge t\}$. 

We distinguish the following three cases.

\begin{enumerate}
    \item \(V(Z_{n+j})<v_t\). For every \(v<v_t\), the definition $v_t=\inf\{x\in\mathbb{R}:G(x)\geq t\}$ implies that $G(v)<t.$ Therefore, on the event \(\{V(Z_{n+j})<v_t\}\),
\[
G\bigl(V(Z_{n+j})\bigr)<t.
\]
Since \(0\leq U_j\leq 1\) almost surely and
\(\Delta G(V(Z_{n+j}))\geq 0\), we have
\[
\begin{aligned}
G\bigl(V(Z_{n+j})-\bigr)
&\leq
G\bigl(V(Z_{n+j})-\bigr)
+
U_j\Delta G\bigl(V(Z_{n+j})\bigr)
\\
&\leq
G\bigl(V(Z_{n+j})-\bigr)
+
\Delta G\bigl(V(Z_{n+j})\bigr)
=
G\bigl(V(Z_{n+j})\bigr).
\end{aligned}
\]
Consequently, on \(\{V(Z_{n+j})<v_t\}\),
$
G\bigl(V(Z_{n+j})-\bigr)
+
U_j\Delta G\bigl(V(Z_{n+j})\bigr)
<t.
$
It follows that
\begin{equation}
\label{eq::result <}
    \left\{V(Z_{n+j})<v_t\right\}
\subseteq
\left\{
G\bigl(V(Z_{n+j})-\bigr)
+
U_j\Delta G\bigl(V(Z_{n+j})\bigr)
\leq t
\right\}.
\end{equation}
\item $V(Z_{n+j})=v_t$. Suppose first that
$\Delta G(v_t)
=
G(v_t)-G(v_t-)
>
0.
$
On the event \(\{V(Z_{n+j})=v_t\}\), we have
\[
\begin{aligned}
&G\bigl(V(Z_{n+j})-\bigr)
+
U_j\Delta G\bigl(V(Z_{n+j})\bigr)
=
G(v_t-)
+
U_j\bigl(G(v_t)-G(v_t-)\bigr).
\end{aligned}
\]
It follows that
\[
\begin{aligned}
&G\bigl(V(Z_{n+j})-\bigr)
+
U_j\Delta G\bigl(V(Z_{n+j})\bigr)
\leq t
\\
&\quad\iff
G(v_t-)
+
U_j\bigl(G(v_t)-G(v_t-)\bigr)
\leq t
\\
&\quad\iff
U_j\bigl(G(v_t)-G(v_t-)\bigr)
\leq t-G(v_t-)
\\
&\quad\iff
U_j
\leq
\frac{t-G(v_t-)}
{G(v_t)-G(v_t-)}.
\end{aligned}
\]
Furthermore, by the definition of $v_t$,
$$
G(v_t-)\leq t\leq G(v_t)
$$
and \(G(v_t)-G(v_t-)>0\), we have
$
0
\leq
\frac{t-G(v_t-)}
{G(v_t)-G(v_t-)}
\leq 1.
$
Thus,
\begin{equation}
\label{eq::result =}
\begin{aligned}
&\left\{
V(Z_{n+j})=v_t,\;
G\bigl(V(Z_{n+j})-\bigr)
+
U_j\Delta G\bigl(V(Z_{n+j})\bigr)
\leq t
\right\}
\\
&\qquad\qquad\qquad\qquad=
\left\{
V(Z_{n+j})=v_t,\;
U_j\leq
\frac{t-G(v_t-)}
{G(v_t)-G(v_t-)}
\right\}.
\end{aligned}
\end{equation}

If \(\Delta G(v_t)=
G(v_t)-G(v_t-)=0\), then
\[
Q\bigl(V(Z_{n+j})=v_t\bigr)=0.
\]
Hence, the event corresponding to this case is a \(Q\)-null set.
\item  $V(Z_{n+j})>v_t$. For every \(v>v_t\), monotonicity and right-continuity of \(G\)
imply that
$G(v-)\geq G(v_t)\geq t.$
Therefore, on the event \(\{V(Z_{n+j})>v_t\}\),
\[
G\bigl(V(Z_{n+j})-\bigr)\geq G(v_t)\geq t.
\]
Since $U_j\Delta G\bigl(V(Z_{n+j})\bigr)\geq 0,$
we obtain
\[
\begin{aligned}
&G\bigl(V(Z_{n+j})-\bigr)
+
U_j\Delta G\bigl(V(Z_{n+j})\bigr)
\geq
G\bigl(V(Z_{n+j})-\bigr)
\geq
G(v_t)
\geq t.
\end{aligned}
\]
Thus,
$G\bigl(V(Z_{n+j})-\bigr)+U_j\Delta G\bigl(V(Z_{n+j})\bigr)\leq t$
can hold on \(\{V(Z_{n+j})>v_t\}\) only if
\begin{equation}
\label{eq::asympototic 1}
G\bigl(V(Z_{n+j})-\bigr)=G(v_t)=t,\quad
U_j\Delta G\bigl(V(Z_{n+j})\bigr)=0.
\end{equation}

On $\{V(Z_{n+j})>v_t\}$, the event in \eqref{eq::asympototic 1}
has probability zero under the joint law of $(Z_{n+j},U_j)$. First, on the event
\[
\left\{
V(Z_{n+j})>v_t,\;
\Delta G\bigl(V(Z_{n+j})\bigr)>0
\right\},
\]
condition \(U_j\Delta G\bigl(V(Z_{n+j})\bigr)=0.\) implies \(U_j=0\). Since
\(U_j\sim\operatorname{Unif}(0,1)\),
$
\mathbb P(U_j=0)=0.
$
Hence
$
\begin{aligned}
\mathbb P\Bigl(
&V(Z_{n+j})>v_t,\;
G\bigl(V(Z_{n+j})-\bigr)=t,\;
\Delta G\bigl(V(Z_{n+j})\bigr)>0,\;
U_j=0
\Bigr)
=0.
\end{aligned}
$

It remains to consider the event
\[
\left\{
V(Z_{n+j})>v_t,\;
G\bigl(V(Z_{n+j})-\bigr)=t,\;
\Delta G\bigl(V(Z_{n+j})\bigr)=0
\right\}.
\]
If $G(v_t)>t$ this event is empty. Otherwise $G(v_t)=t$. Define
\[
b_t:=\sup\{v\in\mathbb{R}:G(v)=t\},
\]
with the usual convention if the set is unbounded. Whenever
\(v>v_t\) satisfies \(G(v-)=t\) and \(\Delta G(v)=0\), one has
\(G(v)=t\), and hence \(v\leq b_t\). Moreover, \(G\) is
constant and equal to $t$ on $[v_t,b_t)$, and the endpoint $b_t$ can
belong to the set below only if it has no atom. Consequently,
the probability measure induced by \(G\) assigns zero mass to
the set
\[
\left\{
v>v_t:G(v-)=t,\ \Delta G(v)=0
\right\}.
\]
Therefore,
\[
\mathbb P\left(
V(Z_{n+j})>v_t,\;
G\bigl(V(Z_{n+j})-\bigr)=t,\;
\Delta G\bigl(V(Z_{n+j})\bigr)=0
\right)
=0.
\]
Combining the above results, we obtain
\begin{equation}
\label{eq::result >}
\begin{aligned}
\mathbb P\Bigl(
&V(Z_{n+j})>v_t,\;
G\bigl(V(Z_{n+j})-\bigr)
+
U_j\Delta G\bigl(V(Z_{n+j})\bigr)
\leq t
\Bigr)
=0.
\end{aligned}
\end{equation}
\end{enumerate}

Combining the above three cases and the events
\[
\{V(Z_{n+j})<v_t\}
\qquad\text{and}\qquad
\{V(Z_{n+j})=v_t\}
\]
are disjoint. 
Let
$A_t:=\{G(V(Z_{n+j})-)+U_j\Delta G(V(Z_{n+j}))\le t\}.$
Partitioning according to whether \(V(Z_{n+j})<v_t\), \(V(Z_{n+j})=v_t\), or
\(V(Z_{n+j})>v_t\), we have
\[
A_t
=
\bigl(A_t\cap\{V(Z_{n+j})<v_t\}\bigr)
\mathbin{\cup}
\bigl(A_t\cap\{V(Z_{n+j})=v_t\}\bigr)
\mathbin{\cup}
\bigl(A_t\cap\{V(Z_{n+j})>v_t\}\bigr).
\]
\eqref{eq::result <} together with the reverse inclusion
\(A_t\cap\{V(Z_{n+j})<v_t\}\subseteq\{V(Z_{n+j})<v_t\}\), it gives
\[
A_t\cap\{V(Z_{n+j})<v_t\}=\{V(Z_{n+j})<v_t\}.
\]
When $\Delta G(v_t)>0$, \eqref{eq::result =} gives
\[
A_t\cap\{V(Z_{n+j})=v_t\}
=
\left\{
V(Z_{n+j})=v_t,\;
U_j\le
\frac{t-G(v_t-)}
     {G(v_t)-G(v_t-)}
\right\}.
\]
Finally, \eqref{eq::result >} implies
\[
\mathbb P\bigl(A_t\cap\{V(Z_{n+j})>v_t\}\bigr)=0.
\]
Consequently, modulo null sets,
\[
A_t
=
\{V(Z_{n+j})<v_t\}
\mathbin{\cup}
\left\{
V(Z_{n+j})=v_t,\;
U_j\le
\frac{t-G(v_t-)}
     {G(v_t)-G(v_t-)}
\right\}.
\]

the second event is omitted when $G(v_t)=G(v_t-)$.  In that
zero-jump case, the definition of $v_t$ gives $G(v_t)=t$, and the first
event already has a probability of $t$.  In the positive-jump case,
independence and uniformity of $U_j$ give
\begin{align*}
 &\mathbb P\{G(V(Z_{n+j})-)+U_j\Delta G(V(Z_{n+j}))\le t\}\\
 &\quad=G(v_t-)+[G(v_t)-G(v_t-)]
       \frac{t-G(v_t-)}{G(v_t)-G(v_t-)}=t.
\end{align*}
The endpoint values follow by right continuity at zero and $p_j^\infty\le1$. Hence
\[   p_j^\infty\sim\mathrm{Unif}(0,1),
       \qquad \mathbb P(p_j^\infty\le t)=t.                 
\]

Then, $\mathbb P(p_j^\infty=t)=0$. We now show that the almost-sure convergence of the \(p\)-values
implies the almost-sure convergence of the corresponding indicators.

Fix \(t\in[0,1]\). Since
$
p_{j,n}\longrightarrow p_j^\infty
\,\,\text{almost surely}
$ which is shown in \eqref{eq::p_j convergence} and $\mathbb P\bigl(p_j^\infty=t\bigr)=0,$
the event
\[
\Omega_t
:=
\left\{
\omega:
p_{j,n}(\omega)\longrightarrow p_j^\infty(\omega)
\ \text{and}\
p_j^\infty(\omega)\neq t
\right\}
\]
has probability one.

Fix any $\omega\in\Omega_t$. We consider the following two cases.

\begin{enumerate}
    \item  \(p_j^\infty(\omega)<t\). Set
$\varepsilon(\omega):=\frac{t-p_j^\infty(\omega)}{2}>0.$
Since \(p_{j,n}(\omega)\to p_j^\infty(\omega)\), there exists
\(N(\omega)\in\mathbb N\) such that, for every \(n\geq N(\omega)\),
$$
\left|p_{j,n}(\omega)-p_j^\infty(\omega)\right|
<
\varepsilon(\omega).
$$
Consequently,
\[
p_{j,n}(\omega)
<
p_j^\infty(\omega)+\varepsilon(\omega)
=
\frac{p_j^\infty(\omega)+t}{2}
<t.
\]
Thus, for all sufficiently large \(n\),
\[
\mathbf 1\{p_{j,n}(\omega)\leq t\}
=
1
=
\mathbf 1\{p_j^\infty(\omega)\leq t\}.
\]
\item  \(p_j^\infty(\omega)>t\). Set
$
\varepsilon(\omega)
:=
\frac{p_j^\infty(\omega)-t}{2}>0.
$ Again, there exists \(N(\omega)\in\mathbb N\) such that, for every
\(n\geq N(\omega)\),
$
\left|p_{j,n}(\omega)-p_j^\infty(\omega)\right|
<
\varepsilon(\omega).
$ It follows that
\[
p_{j,n}(\omega)
>
p_j^\infty(\omega)-\varepsilon(\omega)
=
\frac{p_j^\infty(\omega)+t}{2}
>t.
\]
Hence, for all sufficiently large \(n\),
\[
\mathbf 1\{p_{j,n}(\omega)\leq t\}
=
0
=
\mathbf 1\{p_j^\infty(\omega)\leq t\}.
\]
\end{enumerate}

Therefore, for every \(\omega\in\Omega_t\), the indicators are
eventually equal, and hence
$
\mathbf 1\{p_{j,n}(\omega)\leq t\}
\longrightarrow
\mathbf 1\{p_j^\infty(\omega)\leq t\}.
$
Since \(\mathbb P(\Omega_t)=1\), we conclude that
$$
\mathbf 1\{p_{j,n}\leq t\}
\longrightarrow
\mathbf 1\{p_j^\infty\leq t\}
\qquad\text{almost surely}.
$$

Since both indicators are bounded by one, dominated convergence gives
\[
 \mathbb E\left|\mathbf 1\{p_{j,n}\le t\}
       -\mathbf 1\{p_j^\infty\le t\}\right|\longrightarrow0. 
\]
The oracle variable $p_j^\infty$ is a measurable function only of
$(Z_{n+j},U_j)$, which is independent of $\mathcal D_n$ by
Assumption~\ref{assump::covariate shift}.  Consequently,
\[
 \mathbb E[\mathbf 1\{p_j^\infty\le t\}\mid\mathcal D_n]
 =\mathbb P(p_j^\infty\le t)=t.
\]
By the $L^1$ contraction property of conditional expectation,
\begin{align*}
 \mathbb E|S_{j,n}(t)-t|
 &=\mathbb E\left|\mathbb E\left[
   \mathbf 1\{p_{j,n}\le t\}-\mathbf 1\{p_j^\infty\le t\}
   \mid\mathcal D_n\right]\right|\\
 &\le \mathbb E\left|\mathbf 1\{p_{j,n}\le t\}
       -\mathbf 1\{p_j^\infty\le t\}\right|\longrightarrow0.
\end{align*}
This proves the lemma.

Back to our proof,
Set
\[
 h_{j,k,n}(\mathcal D_n)=\mathbb P(K_{j,n}=k\mid\mathcal D_n),
 \qquad k=1,\ldots,m.
\]
Because the test observations and tie breakers are mutually independent
conditional on $\mathcal D_n$, $p_{j,n}$ and $K_{j,n}$ are conditionally
independent given $\mathcal D_n$: the former depends on
$(\mathcal D_n,Z_{n+j},U_j)$, whereas the latter does not use the
$j$th test coordinate.  Thus
\begin{align*}
 \mathbb E\left[
 \frac{\mathbf 1\{p_{j,n}\le qK_{j,n}/m\}}{K_{j,n}}\right]
 &=\sum_{k=1}^m\frac1k
   \mathbb E\left[h_{j,k,n}(\mathcal D_n)
                  S_{j,n}\!\left(\frac{qk}{m}\right)\right],
\end{align*}
which is the same as in the proof of \Cref{prop::decomposition of FDR}.
Since $\sum_{k=1}^mh_{j,k,n}=1$, subtracting $q/m$ from the above equation and adding
and subtracting the products of expectations gives the exact decomposition 
\[
 D_{j,n}=M_{j,n}+C_{j,n},                                           \tag{H}
\]
where
\begin{align*}
 M_{j,n}
 &=\sum_{k=1}^m\frac{\mathbb P(K_{j,n}=k)}{k}
   \left\{\mathbb E S_{j,n}\!\left(\frac{qk}{m}\right)
                         -\frac{qk}{m}\right\},\\
 C_{j,n}
 &=\sum_{k=1}^m\frac1k\operatorname{Cov}\left(
 h_{j,k,n}(\mathcal D_n),
 S_{j,n}\!\left(\frac{qk}{m}\right)-\frac{qk}{m}\right).
\end{align*}

Here $M_{j,n}=0$ for every $n$ by \eqref{eq::marginal validity}.
For $t_k=qk/m$, Lemma~\ref{thm:S-determinization} implies
$\mathbb E|S_{j,n}(t_k)-t_k|\to0$.  As
$\sum_k\mathbb P(K_{j,n}=k)=1$ and $1/k\le1$,
\[
 |M_{j,n}|
 \le\max_{1\le k\le m}\mathbb E|S_{j,n}(t_k)-t_k|
 \longrightarrow0.                                                 \tag{I}
\]
Since $h_{j,k,n}(\mathcal D_n)$ is a conditional probability,
\[
0\leq h_{j,k,n}(\mathcal D_n)\leq 1.
\]
For any integrable random variable \(X\), we have
\begin{align*}
\left|\operatorname{Cov}
\bigl(h_{j,k,n}(\mathcal D_n),X\bigr)\right|
&=
\left|
\mathbb E\bigl[h_{j,k,n}(\mathcal D_n)X\bigr]
-
\mathbb E\bigl[h_{j,k,n}(\mathcal D_n)\bigr]\mathbb E[X]
\right|\\
&\leq
\left|\mathbb E\bigl[h_{j,k,n}(\mathcal D_n)X\bigr]\right|
+
\mathbb E\bigl[h_{j,k,n}(\mathcal D_n)\bigr]
\left|\mathbb E[X]\right|\\
&\leq
\mathbb E\left[
h_{j,k,n}(\mathcal D_n)|X|
\right]
+
\mathbb E|X|\\
&\leq
2\mathbb E|X|.
\end{align*}
Applying this inequality with
\[
X=S_{j,n}(t_k)-t_k
\]
Using the triangle inequality, we obtain
\begin{align*}
|C_{j,n}|
&\leq
\sum_{k=1}^m\frac{1}{k}
\left|
\operatorname{Cov}\left(
h_{j,k,n}(\mathcal D_n),
S_{j,n}(t_k)-t_k
\right)
\right|\\
&\leq
2\sum_{k=1}^m\frac{1}{k}
\mathbb E\left|S_{j,n}(t_k)-t_k\right|\to 0,
\end{align*}
Since \(m\) is fixed, the sum contains only finitely many terms.

Thus $D_{j,n}\to0$.

Finally, the standard BH leave-one-out identity gives
\[
 \operatorname{FDR}_n=q\frac{m_0}{m}
       +\sum_{j\in\mathcal H_0}D_{j,n}.                             \tag{K}
\]
The set $\mathcal H_0$ is fixed and finite, so taking limits in (K)
yields
$\operatorname{FDR}_n\to q m_0/m\le q$.

\bibliographystyle{plainnat}
\bibliography{reference,bh-sun-2026}
\end{document}